\documentclass[11pt,letterpaper]{article}

\usepackage[T1]{fontenc}
\usepackage[utf8]{inputenc}
\usepackage[english]{babel}
\usepackage[tt=false]{libertine}
\usepackage[scaled=0.95]{inconsolata}
\usepackage{microtype}
\usepackage{wrapfig}
\usepackage[letterpaper,margin=1in]{geometry}
\usepackage{amsmath,amssymb,amsthm,mathtools}
\usepackage[libertine]{newtxmath}
\usepackage{thm-restate}
\allowdisplaybreaks[1]
\numberwithin{equation}{section}

\usepackage{graphicx}
\graphicspath{{figures/}}
\usepackage{caption}
\usepackage{subcaption}
\usepackage{booktabs,array,tabularx}
\usepackage{algorithm}
\usepackage{algpseudocode}
\algrenewcommand\algorithmicrequire{\textbf{Input:}}
\algrenewcommand\algorithmicensure{\textbf{Output:}}
\usepackage{tikz}
\usetikzlibrary{arrows.meta,positioning,calc}
\usepackage{pgfplots}
\pgfplotsset{compat=1.18}

\usepackage[
  style=alphabetic,
  backend=bibtex,
  maxbibnames=99,   
  maxcitenames=4    
]{biblatex}
\usepackage{enumitem}
\setlist{topsep=0.5\baselineskip,itemsep=0.2\baselineskip,parsep=0pt}
\usepackage{authblk}

\usepackage{xcolor}
\definecolor{mfLower}{HTML}{FBF1E3}
\definecolor{mfCore}{HTML}{F7EDF2}
\definecolor{mfConsensus}{HTML}{E8F3EE}
\definecolor{mfUpper}{HTML}{EDF0F2}

\usepackage{tcolorbox}
\newtcolorbox{maintheorembox}{
  colback=black!5, colframe=black!5, boxrule=0pt, arc=0pt,
  boxsep=0pt, left=10pt, right=10pt, top=3pt, bottom=3pt,
  before skip=\medskipamount, after skip=\medskipamount
}
\usepackage{xspace}
\usepackage{xurl}
\usepackage[unicode,colorlinks=true,allcolors=red]{hyperref}
\usepackage[capitalise,nameinlink,noabbrev]{cleveref}
\crefalias{subsection}{section}
\crefalias{subsubsection}{section}
\usepackage{thm-restate}

\theoremstyle{plain}
\newtheorem{theorem}{Theorem}[section]
\newtheorem{lemma}[theorem]{Lemma}
\newtheorem{proposition}[theorem]{Proposition}
\newtheorem{corollary}[theorem]{Corollary}
\newtheorem{claim}[theorem]{Claim}

\theoremstyle{definition}

\theoremstyle{remark}

\crefname{assumption}{Assumption}{Assumptions}
\crefname{claim}{Claim}{Claims}
\crefname{conjecture}{Conjecture}{Conjectures}
\crefname{observation}{Observation}{Observations}
\crefname{algorithm}{Algorithm}{Algorithms}

\DeclarePairedDelimiterXPP{\prob}[1]{\Pr}{[}{]}{}{#1}
\DeclarePairedDelimiterXPP{\expect}[1]{\mathbb{E}}{[}{]}{}{#1}
\DeclareMathOperator{\Var}{Var}

\DeclareMathOperator{\Bin}{Bin}

\newcommand{\MIN}{\textnormal{\textsf{MINORITY}}\xspace}

\newcommand{\Lcal}{\mathcal L}
\newcommand{\Ccal}{\mathcal C}
\newcommand{\Ucal}{\mathcal U}

\newcommand{\Hcal}{\mathcal H}
\newcommand{\Hcalp}{\mathcal{H}^{+}}
\newcommand{\Xb}{\bar{\mathcal{X}}}

\newcommand{\Rdiff}{n\cdot\sqrt{\frac{\ln(n)}{k}}}

\newcommand{\pr}[1]{\ensuremath{\mathbf{Pr}\left[#1\right]}}
\newcommand{\E}[1]{\ensuremath{\mathbf{E}\left[#1\right]}}

\newcommand{\1}{\varmathbb{1}}

\newcommand{\papertitle}{Fast Minority Dynamics with Near-Logarithmic
Size Samples}
\title{\papertitle}
\author[1]{Petra Berenbrink}
\author[2]{Dhanush R. Giriyan}
\author[1]{Thorsten G\"otte}
\author[2]{Andr\'ea W. Richa}
\affil[1]{Department of Informatics, Universit\"at Hamburg\\Hamburg, Germany}
\affil[2]{School of Computing and Augmented Intelligence\\Arizona State University, Tempe, Arizona, USA}
\date{}

\hypersetup{
  pdftitle={\papertitle},
  pdfauthor={Petra Berenbrink; Dhanush Giriyan; Thorsten Götte; Andr\'ea Richa},
  pdfsubject={STOC 2027 submission}
}

\begin{document}

\pagenumbering{roman}
\maketitle
\thispagestyle{empty}
\begin{abstract}
We study binary consensus under \MIN-dynamics in a population of $n$
agents. In each synchronous round, every agent independently samples
$k$ agents uniformly with replacement and adopts the minority opinion
present in its sample, or the unique opinion if the sample is unanimous. This problem was originally introduced by Becchetti, Clementi, Pasquale, Trevisan, Vacus and Ziccardi
in \textsc{SODA}'24, where they show that, perhaps surprisingly, such dynamics converge in $O(\ln^2(n))$ steps with high probability if the sample size is large enough, namely $k=\Omega(\sqrt{n\cdot\ln(n)})$.
In this paper, we answer the open question 
whether polylogarithmic-size samples are sufficient to reach consensus in a polylogarithmic number of synchronous steps: We 
show that with a near-logarithmic
sample size $k=\Theta(\ln^{1+\varepsilon}(n))$, for any constant $0<\varepsilon\leq 1$, we still reach consensus from every initial configuration within an expected $O(\ln^2(n)/(\varepsilon\cdot\ln(k)))$ steps,
and $O(\ln^2(n)/\varepsilon)$ steps
with high probability (more precisely, for every constant $\gamma>0$, a
suitable constant in the running-time bound yields failure probability
at most $n^{-\gamma}$). Note that the minority rule using a constant sample size requires polynomial time to reach consensus.
\end{abstract}
\vfill

\clearpage

\thispagestyle{empty}
\tableofcontents

\clearpage

\pagenumbering{arabic}
\section{Introduction}
The problem of \emph{binary consensus} is fundamental to the study of distributed systems. 
It considers the setting where $n$ nodes or processors each carrying an opinion (either $0$ or $1$) are tasked with collectively \emph{agreeing} on one of the two values. 
With this goal in mind, nodes are allowed to share information (via message passing) with their neighbors, which is defined according to an underlying communication graph.
In this work, we only consider communication graphs that are complete, with self-loops at each node. 
However, to maintain reasonable communication costs, each node is often restricted to sample a subset of its neighbors' opinions, instead of all $n$ of them (see \cite{BecchettiCN20}). 
To simplify the analysis, we allow sampling with replacement. 
Each node then updates its own opinion as a function of the collective information it now possesses. 

Clearly, the choice of update function characterizes the resulting \emph{dynamics}. 
An intuitive choice for the update function is the \textsf{MAJORITY} rule \cite{BecchettiCN20}: at each step, each node samples $k$ (an odd number) opinions and updates its own opinion to be the majority among them. 
Although majority dynamics is perhaps the most natural way to approach binary consensus, \cite{BCPTVZ24} studies a much less intuitive update rule: the \textsf{MINORITY} rule. 
Instead of adopting the opinion that appears most often in its sample, each node adopts the opinion that appears least often. In other words, after sampling $k$ opinions,
a node deliberately moves against the local majority it observes.

The algorithm works as follows,  under the synchronous \textsc{Gossip Pull} model~\cite{BoydGPS06,Shah09,ClementiGNPST20}
(\emph{$k$-\textsc{Pull}} for short), where at each round, every agent 
observes the current opinions of $k$ agents chosen independently and
uniformly at random. Each node begins with one of two possible opinions, either 0 or 1. In each round, a node samples a fixed number $k$ of nodes uniformly at random, possibly sampling the same node more than once. It then counts how many sampled opinions are 0 and how many are 1. If 0 appears fewer times, the node updates its opinion to 0; if 1 appears fewer times, it updates its opinion to 1. When the sample size is odd, there is always a unique minority opinion unless all sampled opinions are the same, in which case the node simply adopts that unanimous opinion. This process repeats until every node holds the same opinion.

At first, this seems like a strange choice for a consensus algorithm. If nodes are always trying to oppose the majority of their sample, then one might expect the system to remain divided forever or to oscillate without ever agreeing. However, the surprising result 
is that minority dynamics can still lead  the whole system to consensus, and fast. 
In~\cite{BCPTVZ24}, Becchetti, Clementi, Pasquale, Trevisan, Vacus and Ziccardi
show that 
for a large sample size
$k = \Omega(\sqrt{n\cdot\ln(n)})$, the synchronous execution of \textsf{MINORITY} reaches consensus within $O(\ln(n))$ rounds in expectation and within $O(\ln^2(n))$ rounds with high probability.
\footnote{{\em With high probability (w.h.p.)} stands for with probability at least $1-1/n^c$, for constant $c>0$.}
It is much harder to analyze the minority dynamics compared to 
majority-like processes (see \Cref{fig:mean-field}). This is due to its chaotic behavior. Consider the synchronous $k$-minority dynamics with sample size $k$. 
It is easy to see that 
an agent (incorrectly) adopts the majority opinion in a round only if its
sample is unanimous for the majority, or if, by chance, the minority opinion is the more frequent one in its sample. 
If the size of the minority is at least $3n\cdot\ln(n)/k$, no agent sees a unanimous majority sample w.h.p.\ (see~\cite{BCPTVZ24}). If the size of the minority is relatively large, there will be agents which see more minority than majority opinions w.h.p. Hence, in many cases
\emph{the majority and the minority swap roles}, i.e., the minority opinion becomes the majority opinion in the next round without consensus being reached yet. Here are some more detailed examples assuming the size of the minority opinion is $X_t$.
\begin{itemize}\itemsep0pt
  \item If $3n\cdot\ln(n)/k\leq X_t\leq n/2-n\cdot\sqrt{2\cdot\ln(n)/k}$, then w.h.p.\ every
        agent adopts the current minority opinion, so the former minority wins
        in a single round. 
  \item If $2n/k\leq X_t\leq 3n\cdot\ln(n)/k$, w.h.p only the agents
        with a unanimous majority sample keep the majority opinion. These are  w.h.p. less than half of the agents  so the current minority becomes the
        majority in the next round.
  \item In a balanced configuration, a small random imbalance in one
        round is reversed in the next, so the majority opinion keeps
        alternating while the imbalance grows.
        \item By contrast, if the size of the minority is very small (at most $n/(3k)$), then
w.h.p.\ the majority opinion remains the majority.
\end{itemize}

To make matters harder, in our analysis we will see that the expected evolution of $X_t$ is not monotone, it 
can jump between distant ranges of values in consecutive rounds, and cannot be
analyzed by tracking a single drift, again as illustrated in \Cref{fig:mean-field}.

\subsection{Our Results}
Our main result solves the open question of~\cite{BCPTVZ24} on
whether polylogarithmic sampling would still reach consensus in polylogarithmic time: 
In this paper, we show that, under the synchronous $k$-{\sc Pull} model, a  near-logarithmic
sample size $k=\Theta(\ln^{1+\varepsilon}(n))$, for any constant $0<\varepsilon \leq 1$, still allows the \MIN rule to reach consensus from every initial configuration within $O(\ln^2(n)/(\varepsilon\cdot\ln(k)))=O(\ln^2(n)/\ln(\ln(n)))$ rounds in expectation and $O(\ln^2(n)/\varepsilon)=O(\ln^2(n))$
rounds with high probability, which we characterize more precisely as a failure probability of
at most $n^{-\gamma}$, for any constant $\gamma>0$.
This result is captured in \Cref{thm:main}:
\begin{maintheorembox}
\begin{theorem}\label{thm:main}
Fix constants $0<\alpha\le\beta$ 
and $0<\varepsilon\le1$.
Let $k$ be odd with
$\alpha\cdot\ln^{1+\varepsilon}(n)\le k\le\beta\cdot\ln^{1+\varepsilon}(n)$.
Let $T$ be the time when \MIN achieves consensus. For every fixed
$\gamma>0$, every initial state and all sufficiently large $n$,
\begin{align*}
\E{T}&\le C_1\,\frac{\ln^2(n)}{\varepsilon\cdot\ln(k)},&
\pr{T>C_2\,\frac{\ln^2(n)}{\varepsilon}}&\le n^{-\gamma},
\end{align*}
for constants $C_1,C_2>0$ that depend on $\alpha$, $\beta$
and $\gamma$, but not on $\varepsilon$.
\end{theorem}
\end{maintheorembox}


Our proof tracks the number of agents holding the less common minority opinion over time. 
In a nutshell,
we  bound the probability of returning to each minority size and show that many trips without reaching a good opportunity for consensus become increasingly unlikely. We also bound how long these trips take. At each good opportunity, there is a constant probability that everyone agrees in the next round; if that fails, only a small minority typically remains, allowing for another opportunity soon. After \(O(\ln(n))\) such opportunities, the chance of still failing is tiny. Putting the waiting times and success probabilities together gives consensus within \(O(\ln^2(n)/\varepsilon)\) rounds with high probability, from any starting configuration, using \(k=\Theta(\ln^{1+\varepsilon}(n))\) samples per agent.


\subsection{Related Work}
In this section we present results for opinion processes under the general \textsc{Gossip Pull} (or \emph{$k$-\textsc{Pull}}) communication model~\cite{BoydGPS06,Shah09,ClementiGNPST20}: every agent that is \emph{active} in a
step (or round) observes the current opinions of $k$ agents chosen independently and
uniformly at random. We distinguish two activation schedules:
in the \emph{asynchronous sequential (or simply sequential)} model, a single agent, chosen uniformly at
random, is active in each round, while in the \emph{synchronous or parallel} model,
all agents are active and update simultaneously in each round, as we assume in this paper. 

The \emph{$k$-minority} is introduced by  \textcite{BCPTVZ24}.
The authors recently showed that this simple rule behaves very differently in the parallel (synchronous) and sequential models. In the sequential model, the process drifts back toward the balanced configuration since any imbalance is corrected by agents that adopt
the minority opinion. Hence, the  convergence time is exponentially large whereas in the parallel model the process converges much faster. 
For  $185\cdot\sqrt{n\cdot\ln(n)} \leq k \leq n/2$ the authors show that the  $k$-minority process converges in $O(\ln^2(n))$ parallel steps, w.h.p.


A very simple opinion dynamics is the voter model~\cite{Aldous13,Liggett12,Peleg00}. Initially each agent holds one of $k$ opinions. In each parallel step, each agent adopts the opinion of a randomly chosen neighbor. On $K_n$, its expected convergence time is
$\Theta(n^2)$ steps in the asynchronous sequential model~\cite{Aldous13,Liggett12}
and $\Theta(n)$ rounds in the synchronous parallel model~\cite{HassinP01}.
On general graphs, the coalescence time of $n$ random walks, one started
at each vertex, stochastically dominates the consensus time of the voter
model~\cite{Liggett12,Aldous13}. Indeed, tracing the opinions at time $t$
back to time $0$ gives coalescing random walks. Consensus at time $t$
requires only that the walks end at vertices with the same initial opinion.
If all initial opinions are distinct, the two times have the same distribution.
\Textcite{CooperEOR13} showed that the expected coalescence time is
$O\left(\frac{(\ln(n))^4+n/\nu}{1-\lambda_2}\right)$, where $1-\lambda_2$ is the spectral gap of
the random walk and $\nu$ measures the degree irregularity. \Textcite{BerenbrinkGKM16} proved that the expected consensus time is
$O\bigl(m/(d_{\min}\,\phi)\bigr)$ on any graph with $m$ edges, minimum degree
$d_{\min}$ and conductance $\phi$. Their bound also holds for dynamic graphs and for a biased model.
 Recently, \textcite{RochaAvilaDL26} replaced $\phi$ by a \emph{temporal} conductance
$\Phi$ and showed that the resulting $O\bigl(m/(d_{\min}\,\Phi)\bigr)$ bound is
tight up to constant factors.


There are several models where agents access the opinions of several neighbors at the same time. One of the first results in this area is the one by Doerr, Goldberg, Minder, Sauerwald and Scheideler~\cite{DoerrGMSS11}. The authors  consider the median rule in a synchronous setting. Each agent randomly chooses two other agents and adopts the median of its own opinion and the sampled opinions. They proved that consensus is reached in $O(\ln(n))$ rounds.
In \emph{$h$-majority} dynamics,  an active agent adopts the majority opinion among its $h$ samples. In the 
$h$-choices process, the agents adopt the majority opinion among their choices. If such an opinion does not exist the agent picks one of the sampled opinions randomly
(In some papers the opinion does not change).

There is a long sequence of papers considering $h$-majority in many different models, with and without bias, large values of $h$ or constant $h$. See~\cite{BecchettiCN20} for a survey.
\textcite{BerenbrinkCGHKR22} consider  $h$-majority protocols for the binary case and they show that for every $h>1$ and every initial configuration, $(h+1)$-majority
converges stochastically faster than $h$-majority, in both the gossip and the population model.  \textcite{ShimizuS20}
consider \emph{quasi-majority functional voting} for the binary case (their model contains
$2$-choices (best-of-two) and $3$-majority  as special cases).
They proved $O(\ln(n))$ consensus time on expanders under a sufficient initial
bias.
\textcite{BCEKMN17} showed
that $3$-majority converges in $O(n^{3/4}\cdot\ln^{7/8}(n))$ rounds for any number of
opinions, while $2$-choices may need $\Omega(n/\ln(n))$ rounds when there are
many initial opinions. This separates the two dynamics, whose behavior is
similar on biased configurations. 
%
The latest results are \cite{DBLP:conf/soda/CooperMRSS25} and 
\cite{ShimizuS25}. In \cite{DBLP:conf/soda/CooperMRSS25} the authors consider the asynchronous version of $3$-majority and show that the consensus time is $\widetilde{O}(\min(k n, n^{1.5}))$.
Shimizu and Shiraga~\cite{ShimizuS25} determined the consensus time of $3$-majority in the synchronous setting as
$\widetilde{\Theta}(\min\{k,\sqrt{n}\})$ rounds and that of $2$-choices as
$\widetilde{\Theta}(k)$ rounds w.h.p., for every number of opinions $k$ with $2\leq k\leq n$.


Angluin, Aspnes and Eisenstat~\cite{AAE08} introduced the Undecided State Dynamics (USD) as a simple three-state population protocol (asynchronous setting) for \emph{approximate majority}. Each agent has one of two opinions. In each step a pair of randomly chosen agents interacts. If they have different opinions one of them becomes undecided. If one of them is undecided it adopts the opinion of the other agent.
The authors show that the process reaches 
consensus in $O(n\cdot\ln(n))$ interactions, w.h.p.
If the initial bias is $\omega(\sqrt n\cdot\ln(n))$, the initial majority wins.
Since its introduction, USD has been studied extensively, both in the sequential
population protocol model and in the parallel gossip model, ranging from binary
approximate majority to plurality consensus with many opinions
\cite{AAE08,PVV09,BCNPS15,GP16,BCEKMN17,CGGNPS18,BBBEHKK22,AABBHKL23}.
Cooper, Mallmann-Trenn, Radzik, Shimizu and Shiraga~\cite{CooperMRSS26} very recently showed that for every
$2\leq k\leq n$ and every initial configuration, the USD reaches consensus in
$\widetilde O(\min\{k,\sqrt n\})$ rounds with probability $1-p-n^{-c}$,
where $p$ is the probability that the first round produces the
all-undecided configuration.


In the bit-dissemination problem one agent (the \emph{source}) holds a fixed
correct opinion, and all agents must eventually and permanently adopt it
without knowing which agent is the source. Communication is \emph{passive} if
agents only observe each other's opinions, and a dynamics is \emph{stateless}
if agents keep no state beyond their opinion.
Boczkowski, Korman and Natale~\cite{BKN17} introduced the
self-stabilizing version of the problem and solved it with non-passive
$3$-bit messages, via a self-stabilizing clock synchronization modulo $T$ in
$\widetilde O(\ln(n)\cdot\ln(T))$ rounds w.h.p. Bastide, Giakkoupis and
Saribekyan~\cite{DBastideGS21} reduced the message size to $1$ bit. Korman and Vacus~\cite{KormanV24} gave the first
passive self-stabilizing solution in the synchronous (parallel) model. It uses
$k=\Theta(\ln(n))$ samples and $\ln(\ln(n))+O(1)$ bits of memory, and it
converges in $O(\ln^{5/2}(n))$ rounds w.h.p. In the asynchronous sequential
model, every stateless passive dynamics needs $\Omega(n^2)$ expected time, even
for $k=n$~\cite{BCPTVZ24}. In the synchronous 
model, the
$k$-minority dynamics solves the problem in $O(\ln^2(n))$ rounds w.h.p.\ for
$k\geq 185\cdot\sqrt{n\cdot\ln(n)}$~\cite{BCPTVZ24}, whereas for $k=O(1)$ every
stateless passive protocol needs an almost linear number of
rounds~\cite{DArchivioV25}.

Finally, as complementary parallel work, Giakkoupis, Los, Sauerwald, and Ziccardi~\cite{GLSZ26}
show that when $k\ge(\ln(n))^{2.1}$ and $k=n^{o(1)}$ along with an additional residue condition,
\MIN reaches consensus within $O(\ln^2(n)/\ln(k))$ rounds w.h.p. They also establish that
when $k\ge8\cdot\ln(n)$ and $k=n^{o(1)}$, there exist initial configurations for \MIN for which 
the time to reach consensus
is $\Omega(\ln^2(n)/(\ln(k)\cdot\ln(\ln(n))))$.

\subsection{Paper Organization}
The remainder of this paper is organized as follows: Section~\ref{sec:preliminaries} presents the model and some basic concepts that will be used in the analysis, and Section~\ref{sec:proof} presents an overview of the proof of \Cref{thm:main}. Section~\ref{sec:concl} presents future work and other concluding remarks.  Section~\ref{sec:detailedproofs} contains the deferred detailed proofs,
followed by Section~\ref{sec:AI} with our AI methodology statement.
Appendix~\ref{sec:probability-tools} collects the probability
bounds, including the estimates for sums of binomial probabilities.
Appendix~\ref{sec:auxiliary-results} establishes properties of the process.


\section{Preliminaries}
\label{sec:preliminaries}
Throughout the analysis, $k$ is odd and
$k=\Theta(\ln^{1+\varepsilon}(n))$ for fixed $0<\varepsilon\le1$.
We use the same constants $\alpha,\beta$ as in \cref{thm:main}
in this notation. Unless stated otherwise, the constants in our
bounds are independent of $\varepsilon$, while the threshold on $n$
may depend on it. We use $C$ and $c$ for positive constants
local to each result. In proofs, their values may change from line to
line unless we fix them explicitly. We write $C_\gamma$ when a constant
depends on $\gamma$.
\subsection{The Markov Chain \texorpdfstring{$\mathcal{X}$}{X}}
We denote by $X_t$ the number of
vertices holding the minority opinion (i.e., the size of the minority) after $t$ rounds of updates, which we call the {\em state}, or interchangeably {\em minority size}, at time $t$: each $X_t\in
\{0,1,\ldots,\lfloor n/2\rfloor\}$, and
$0$ is the consensus state. For any two states $i,j \in [0,n/2]$ of our process we define 
$P(i,j) = \pr{X_{t+1}=j \mid X_t=i}$.  
These transition probabilities define a finite Markov chain $\mathcal{X} = (X_t)_{t\ge 0}$ with absorbing
state $0$. The convergence time of $\mathcal{X}$, with $\inf\varnothing=\infty$  is given by
$T=\inf\{t\ge0:X_t=0\}$.
For a minority proportion $0\le p\le1/2$, define
\begin{align*}
Q(p)&=\pr{\Bin(k,p)\ge (k+1)/2} \;\; \mbox{and}\;\; 
r(p)=Q(p)+(1-p)^k-p^k.
\end{align*}
Here $Q(p)$ is the probability that more than half of the entries in an agent's sample carry the current minority opinion. The
quantity $r(p)$ is the probability that an agent  adopts
the current majority opinion in the next step. The two additive  terms in  $r(p)$ account
for unanimous samples: an all-majority sample contributes
$(1-p)^k$, while an all-minority sample (which leads to adopting the minority), already counted by
$Q(p)$, is removed by subtracting $p^k$. This follows from the definition of the process.

Given that $X_t=x$, we bound the number of vertices $Y$ after the update at round $t+1$ that hold the majority opinion from the end of round $t$, also determining $X_{t+1}$:
\begin{align*}
Y&\sim\Bin(n,r(x/n)),\qquad X_{t+1}=\min(Y,n-Y).
\end{align*}
Taking the minimum of $Y$ and $n-Y$ is necessary because the minority opinion at time $t$
may become the majority opinion at time $t+1$. We call taking this minimum
\emph{folding} the count. Either $Y$ or its complement $n-Y$
gives the same folded state. For each state $x$, we write
$f(x)=\E{X_{t+1}\mid X_t=x}=\E{\min(Y,n-Y)}$ for the expected
minority size after one update.

\subsection{Some Intuition}
\label{sec:chaos}
\begin{figure}[htbp]
\centering
\begin{tikzpicture}[
  x=1bp,y=1bp,
  every node/.style={inner sep=0pt,font=\fontsize{6.5}{7.5}\selectfont},
  panel title/.style={font=\fontsize{7.3}{8.3}\selectfont\bfseries},
  region title/.style={font=\fontsize{6.1}{7.1}\selectfont\scshape},
  guide/.style={draw=black!28,line width=.28bp,dash pattern=on 1bp off 2bp},
  divider/.style={draw=black!34,line width=.32bp,dash pattern=on 2.5bp off 2bp},
  axis line/.style={draw=mfInk,line width=.4bp,-{Stealth[length=2.2bp,width=1.8bp]}},
  tick/.style={draw=mfInk,line width=.32bp}
]
\definecolor{mfInk}{HTML}{20252B}
\definecolor{mfBlue}{HTML}{226887}

\node[panel title] at (79.1,99) {(a) $k$-minority, $k\sim\ln^{1+\varepsilon}(n)$ (schematic)};
\fill[mfLower] (0,0) rectangle (23.1,83.49);
\fill[mfCore] (23.1,0) rectangle (69.45,83.49);
\fill[mfConsensus] (69.45,0) rectangle (131.11,83.49);
\fill[mfUpper] (131.11,0) rectangle (165.13,83.49);
\foreach \pos in {23.1,69.45,131.11}
  \draw[divider] (\pos,0)--(\pos,83.49);
\foreach \pos/\name/\symbolname in
  {11.55/Lower/L,46.28/Core/C,100.28/Consensus/H,148.12/Upper/U}{
  \node[region title] at (\pos,82) {\name};
  \node at (\pos,74.6) {$\mathcal{\symbolname}$};
}
\draw[guide] (41.58,0)--(41.58,17.55);
\draw[black!65,line width=.45bp,dash pattern=on .55bp off 1bp] (0,0)--(165.13,69.72);
\node at (96.5,50) {$y=x$};
\draw[mfInk,line width=.77bp,line join=round] (0,0)
  .. controls (7.34,26.51) and (22.94,55.09) .. (30.43,69.72)
  .. controls (33.24,44.93) and (37.46,19.80) .. (46.82,9.12)
  .. controls (53.07,2.93) and (60.09,1.46) .. (69.45,1.03)
  .. controls (97.08,.60) and (117.68,.60) .. (131.11,1.03)
  .. controls (148.12,1.55) and (156.86,21.17) .. (165.13,69.72);
\fill[mfInk] (41.58,17.55) circle[radius=1.34bp];
\foreach \pos/\lab in {23.1/L,41.58/{\bar{x}},69.45/M,131.11/R}{
  \draw[tick] (\pos,-.78)--(\pos,.78);
  \node at (\pos,-5.2) {$\lab$};
}

\begin{scope}[xshift=211.16bp]
\node[panel title] at (79.1,99) {(b) $3$-majority};
\fill[mfBlue!9] (0,0) .. controls (55.04,0) and (110.09,34.86) .. (165.13,69.72)--cycle;
\draw[black!65,line width=.4bp,dash pattern=on 3bp off 2bp] (0,0)--(165.13,69.72);
\node at (92,49) {$y=x$};
\draw[mfBlue,line width=.89bp] (0,0) .. controls (55.04,0) and (110.09,34.86) .. (165.13,69.72);
\draw[tick] (-.94,34.86)--(.94,34.86);
\node[anchor=east] at (-4.5,34.86) {$n/4$};
\end{scope}

\foreach \offset in {0,211.16}{
  \begin{scope}[xshift=\offset bp]
  \draw[guide] (0,69.72)--(165.13,69.72);
  \draw[axis line] (0,0)--(168.5,0);
  \draw[axis line] (0,0)--(0,85.8);
  \draw[tick] (-.94,69.72)--(.94,69.72) (165.13,-.78)--(165.13,.78);
  \fill[mfInk] (0,0) circle[radius=.97bp] (165.13,69.72) circle[radius=.97bp];
  \node[anchor=east] at (-3.7,84) {$f(x)$};
  \node[anchor=east] at (-4.5,69.72) {$n/2$};
  \node at (-3.3,-4) {$0$};
  \node at (165.13,-5.2) {$n/2$};
  \node at (82.57,-12.9) {Minority size $x$};
  \end{scope}
}
\end{tikzpicture}
\caption{Mean-field approximations to the expected minority size after one update for (a) \MIN and (b) $3$-Majority.
The regions in (a) are defined formally in Section~\ref{sec:proof} below.}
\label{fig:mean-field}
\end{figure}
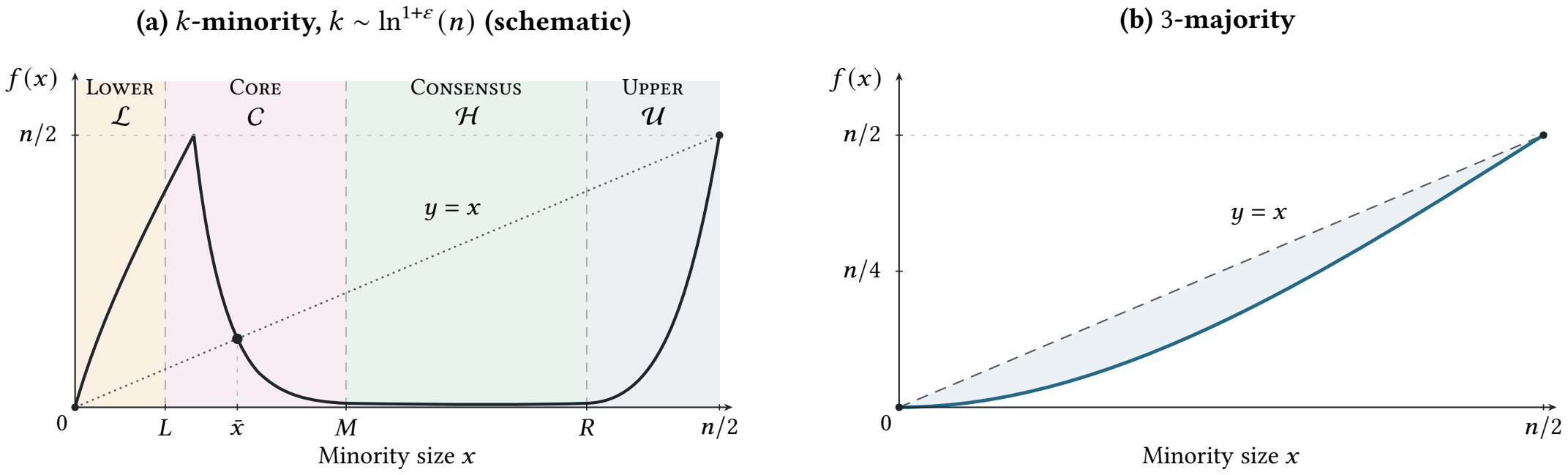

The most notable difference between \MIN dynamics and majority-type protocols is how the
minority count evolves on a large scale. Folding the mean of $Y$ gives
the \emph{mean-field approximation} $f(x)\approx n\cdot\min\{r(x/n),1-r(x/n)\}$.
\Cref{fig:mean-field} compares this approximation with its counterpart
for $3$-majority.

In $3$-majority, once the count of an opinion moves sufficiently far from $n/2$, the deterministic drift drives
it monotonically toward either $0$ or $n$. The convergence argument therefore proceeds in two steps. First,
the variance of the process creates an initial deviation from the fixed point $n/2$ of the mean-field map. The deterministic drift
then amplifies this deviation.

For \MIN, the evolution of the minority count is more complicated. The mean-field map decomposes
into three monotone branches, each spanning essentially the full range of minority counts. Depending
on where the process starts within a branch, the next minority count can lie almost anywhere in the state
space. This property is the source of the chaotic behavior.

When we iterate this map on the continuous interval $[0,n/2]$,
trajectories starting from nearby minority counts can separate
substantially. This sensitivity complicates the analysis of the underlying discrete stochastic process. At the
same time, it suggests that the stochastic process can quickly forget its starting state. Stochastic fluctuations
also give the process a chance to reach consensus, especially when the expected minority count in the next
step is small. Together, these two properties allow us to analyze \MIN for small values of $k$.

\section{{Analysis}}
\label{sec:proof}
In this section, we start with an overview of our proof of \Cref{thm:main}, and then delve into the different components of the proof in the subsections to follow. Some of the detailed proofs may be deferred to \cref{sec:detailedproofs}.
We will rely on the Markov chain $\mathcal{X}=(X_t)_{t\geq 0}$ defined above
to characterize how the minority size evolves over time, where $X_t=0$ denotes consensus.
Let $P(i,j)$ denote the probability of transitioning from state $i$ to state $j$ in one step of $\mathcal{X}$. 

Our main observation is that, although the minority size can fluctuate
sharply, for $k=\Theta(\ln^{1+\varepsilon}(n))$ as in \cref{thm:main}
there exists a set of states $\Hcalp$ that the process hits
often and
from which consensus can  be reached in one step with  at least constant probability. 
To define  $\Hcalp$ we call a state
\emph{good} if the expected minority size after the next update
is at most $b$, and let the set of {\em good} states be
\begin{align}
\Hcal
&=\left\{x>0:f(x)\le b\right\}. \label{eq:H-defn}
\end{align}
 and let $\Hcalp=\Hcal \cup \{0\}$, to also include the consensus state. We show in \Cref{prop:attempt} that
from every good state in $\Hcal$, there is a constant probability of reaching
consensus in the next update, for a sufficiently large constant
$b$ independent of $\varepsilon$. Our proof relies heavily on this result,
which is a departure from the proof  structure in \textcite{BCPTVZ24} that required the "good" states to be the ones from which consensus could be reached w.h.p. 

From any initial configuration, the minority process reaches $\Hcalp$
within $O_\gamma(\ln^2(n)/(\varepsilon\cdot\ln(k)))$ rounds with probability
at least $1-n^{-\gamma}$. At a visit to $\Hcalp$ the next update
typically leaves at most $O_\gamma(\ln(n))$ minority agents.
We use this information to bound the time between subsequent visits
and obtain consensus within $O_\gamma(\ln^2(n)/\varepsilon)$ rounds
with the same confidence.

By \cref{lem:good-state-bounds,lem:good-states-interval}, the good states
form a nonempty interval for sufficiently large $n$. Let $M=\min\Hcal-1$
and $R=\max\Hcal+1$. We partition the positive states
into the following four regions. Each interval contains only integer states.
\begin{align*}
\Lcal=[1,L-1],\qquad
\Ccal=[L,M],\qquad
\Hcal=[M+1,R-1],\qquad
\Ucal=[R,\lfloor n/2\rfloor],\quad
\text{where}\\*[0.6ex]
L=\left\lceil n/(4k)\right\rceil,\qquad
\frac{n\cdot\ln(n)}{2k}\le M\le\frac{n\cdot\ln(n)}{k},\qquad
\frac n2-\Rdiff\le R\le\frac n2-\frac n2\cdot\sqrt{\frac{\ln(n)}{k}}.
\end{align*}

These regions correspond to different behaviors of the process.
From every state in the {\em consensus region} $\Hcal$, the process
reaches consensus in the next round with probability at least $e^{-8b}$
by \cref{prop:attempt}.
In the {\em lower region} $\Lcal$, the minority size increases by a factor
of order $k$ with high probability. In the {\em upper region} $\Ucal$,
the minority size is within 
$O\left(n\cdot\sqrt{(\ln(n))/k}\right)$ of $n/2$; if the minority is very close to $n/2$, the variance  of the process creates an imbalance between minority and majority that subsequent
updates amplify, moving the process away from $n/2$. 
The remaining states form the {\em core region} $\Ccal$.
In particular, the bounds on $M$ and $R$ give
$|\Ccal|=\Theta(n\cdot\ln(n)/k)$ and $|\Ucal|=\Theta(n\cdot\sqrt{\ln(n)/k})$.
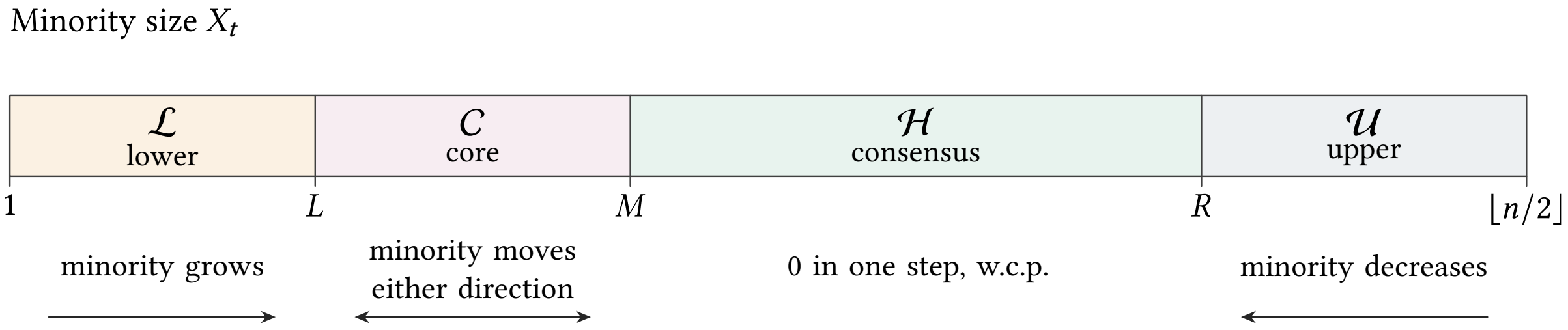
\begin{figure}[t]
\centering
\begin{tikzpicture}[
  x=1cm,
  y=1cm,
  font=\small,
  line cap=round,
  line join=round,
  region rule/.style={
    draw=black!75,
    line width=.45pt
  },
  movement/.style={
    draw=black!85,
    line width=.65pt,
    -{Stealth[length=4.3pt,width=3.5pt]}
  },
  both ways/.style={
    draw=black!85,
    line width=.65pt,
    {Stealth[length=4.3pt,width=3.5pt]}-{Stealth[length=4.3pt,width=3.5pt]}
  },
  region name/.style={font=\normalsize,inner sep=0pt},
  description/.style={font=\footnotesize,inner sep=0pt},
  drift label/.style={font=\footnotesize,align=center,inner sep=0pt},
  tick label/.style={anchor=north,font=\small,inner sep=2pt}
]

\fill[mfLower] (0,0) rectangle (3.1,.82);
\fill[mfCore] (3.1,0) rectangle (6.3,.82);
\fill[mfConsensus] (6.3,0) rectangle (12.1,.82);
\fill[mfUpper] (12.1,0) rectangle (15.4,.82);

\draw[region rule] (0,0) rectangle (15.4,.82);
\foreach \boundary in {3.1,6.3,12.1}
  \draw[region rule] (\boundary,0)--(\boundary,.82);

\node[region name] at (1.55,.55) {$\mathcal L$};
\node[region name] at (4.70,.55) {$\mathcal C$};
\node[region name] at (9.20,.55) {$\mathcal H$};
\node[region name] at (13.75,.55) {$\mathcal U$};

\node[description] at (1.55,.22) {lower};
\node[description] at (4.70,.22) {core};
\node[description] at (9.20,.22) {consensus};
\node[description] at (13.75,.22) {upper};

\node[anchor=west,inner sep=0pt] at (0,1.55)
  {Minority size $X_t$};

\foreach \boundary in {0,3.1,6.3,12.1,15.4}
  \draw[region rule] (\boundary,0)--(\boundary,-.10);

\node[tick label] at (0,-.10) {$1$};
\node[tick label] at (3.1,-.10) {$L$};
\node[tick label] at (6.3,-.10) {$M$};
\node[tick label] at (12.1,-.10) {$R$};
\node[tick label] at (15.4,-.10) {$\lfloor n/2\rfloor$};

\node[drift label,text width=2.7cm] at (1.55,-.94) {minority grows};
\draw[movement] (.40,-1.43)--(2.70,-1.43);

\node[drift label,text width=2.8cm] at (4.70,-.94)
  {minority moves\\either direction};
\draw[both ways] (3.50,-1.43)--(5.90,-1.43);

\node[drift label,text width=5.4cm] at (9.20,-.94)
  {$0$ in one step, w.c.p.};

\node[drift label,text width=2.9cm] at (13.75,-.94) {minority decreases};
\draw[movement] (15.00,-1.43)--(12.50,-1.43);

\end{tikzpicture}
\caption{The four regions of the minority-dynamics process, schematically and not to scale.}
\label{fig:regions-and-drift}
\end{figure}

Following \textcite{BCPTVZ24}, we describe an update by two counts
from the same samples. Given $X_t=x>0$, set $p=x/n$. In a tie,
designate either opinion as the minority before sampling.
Let $U_t$ count the agents who sample only the current majority
opinion, and let $W_t$ count the agents whose samples contain
more than $k/2$ copies of the current minority opinion.
Independence across agents gives
\begin{align*}
U_t&\sim\Bin(n,(1-p)^k),&
W_t&\sim\Bin(n,Q(p)).
\end{align*}
Except on a rare event, one of the two counts determines $X_{t+1}$.
We consider the two ranges
\begin{align*}
1\le x\le n\cdot\ln(n)/k
&\qquad\text{and}\qquad
n/2-\Rdiff\le x\le\lfloor n/2\rfloor.
\end{align*}
These ranges also cover states near the boundaries of $\Hcal$.
\begin{itemize}
\item The first range contains $\Lcal$ and $\Ccal$. We use the
simplified update $\min(U_t,n-U_t)$ and use the fact that the event $W_t>0$
is exceptional. When $W_t=0$, every agent who samples the minority
opinion adopts it. Exactly $U_t$ agents then adopt the current
majority opinion, so the two updates agree.
Since $p\le \ln(n)/k=o(1)$, we have $p\le1/16$ for large $n$.
By the bound on $Q(p)$ in \eqref{eq:majority-tail} of Appendix~\ref{sec:majority-tail},
the exceptional event has probability
at most $n\cdot Q(p)\le n\cdot(4p)^{k/2}\le n2^{-k}$.
\item The second range contains $\Ucal$. We use the simplified
update $\min(W_t,n-W_t)$ and use the fact that any unanimous sample
is exceptional. If no sample is unanimous, the agents counted by $W_t$
are exactly those who adopt the current majority opinion, so the
two updates agree.
Since $2/5\le p\le1/2$ for large $n$, the probability of a
unanimous sample among the $n$ agents is at most
$n\cdot((1-p)^k+p^k)\le2n\cdot(3/5)^k$.
\end{itemize}
Between these two ranges, i.e., within $\Hcal$, we use the original update, with no exceptional event.
Consensus remains absorbing.
Coupling the two updates by using the same samples makes them agree
outside the exceptional event. Uniformly in the current state, its
probability is at most
\begin{align}
\delta_n&=2n\cdot(3/5)^k=n^{-\omega(1)},
\label{eq:exceptional-samples}
\end{align}
since $k/\ln(n)\to\infty$.
Thus, by a union bound, over any polynomial number of rounds, an exceptional event 
only occurs with probability $n^{-\omega(1)}$.

\textbf{The stopped process.}
We stop a path if an exceptional sample occurs or if the minority
size deviates too far from its mean. Fix $\gamma>0$ and choose a
sufficiently large constant $A_\gamma$ depending only on $\gamma$.
At a positive state $\widehat X_t=x$, use the same samples for the
original and simplified updates. If no exceptional event occurs
and the common outcome $y$ lies in the window
\begin{align*}
|y-f(x)|&\le A_\gamma\cdot\bigl(\sqrt{f(x)\cdot\ln(n)}+\ln(n)\bigr),
\end{align*}
set $\widehat X_{t+1}=y$. Otherwise set $\widehat X_{t+1}=\dagger$.
Both $0$ and $\dagger$ are absorbing. By \cref{eq:artificial-stop}
in the proof of \cref{lem:discarded-returns}, the probability of an
artificial stop in the next round is at most $n^{-(\gamma+3)}$ for
every positive state $x$.

Write $\widehat P(x,y)$ for the transition probabilities of
$\widehat{\mathcal X}$. We discard stopped paths without
renormalizing the remaining probabilities. Thus
$\widehat P(x,y)\le P(x,y)$ for every positive source $x$ and
ordinary destination $y$.

\textbf{The return chains.}
Observe $\mathcal X$ at successive visits to $\Ccal\cup\Hcalp$ and
stop at the first visit to $\Hcalp$. This defines the chain
$\mathcal R=(R_t)_{t\ge0}$, as in \cite[Section~2.7.1]{AldousFill}.
One step of $\mathcal R$ may be a direct transition or an entire
excursion outside $\Ccal\cup\Hcalp$. We call the intervening steps
\emph{outside steps}. Treating the excursion as one transition
lets us keep the weight $1/i$ of the starting core state $i$
until the process returns.

Define $\widehat{\mathcal R}$ in the same way
from $\widehat{\mathcal X}$, ending the excursion also if it reaches
$\dagger$. For $i\in\Ccal$ and $j\in\Ccal\cup\Hcalp$, let $K(i,j)$
and $\widehat K(i,j)$ be the respective probabilities that the next
visit is to $j$. A path stopped at $\dagger$ contributes zero to
$\widehat K(i,j)$.

Each transition  of $\mathcal{R}$ is assigned a \emph{cost} 
equal to one plus the corresponding number of steps outside of $\Ccal\cup\Hcalp$ in the transition.
For each integer $\ell \geq 2$, let
$P^\ell(i,j \mid \Lcal \cup \Ucal)$ 
denote the total probability
of all trajectories $X_t,\ldots,X_{t+\ell}$ of length $\ell$ with $X_t=i$ and $X_{t+\ell}=j$ whose
intermediate states $X_{t+1},\ldots,X_{t+\ell-1}$ lie entirely in $\Lcal \cup \Ucal$. 
Thus, for $i\in\Ccal$ and $j\in\Ccal\cup\Hcalp$, the transition probabilities of $\mathcal{R}$
are
\begin{align*}
    \pr{R_{t+1} = j \mid R_{t} = i } = K(i,j)
    = P(i,j)
    + \sum_{\ell=2}^{\infty}
      P^\ell(i,j \mid \Lcal \cup \Ucal).
\end{align*}

In Appendix~\ref{sec:probability-tools} we prove the following general result for the hitting times of a Markov chain.
\begin{restatable}{rlemma}{escape}
\label{prop:escape}
Let $(Z_t)_{t\geq 0}$ be a finite Markov chain with state space
$S=S_1\mathbin{\dot\cup}S_2$, and let $K(i,j)$ denote its transition
probabilities between states $i,j\in S_1$.
Let $T_{S_2}:=\inf\{t\geq 0:Z_t\in S_2\}$ be the first hitting time of $S_2$.
Suppose that positive weights $(w_i)_{i\in S_1}$ and
a constant $0<\lambda<1$ satisfy the following bound for every $j\in S_1$.
\begin{align*}
\sum_{i\in S_1}w_i\cdot K(i,j)
&\leq \lambda w_j.
\end{align*}
Let $p_i=\pr{Z_0=i}$ for $i\in S_1$, and define
$p_{\max}:=\max_{i\in S_1}p_i$ and $W:=\frac{\sum_{i\in S_1}w_i}{\min_{i\in S_1}w_i}$.
Then for every integer $\ell\ge1$, with probability at least
$1-2^{-\ell}$ we have
\begin{align*}
T_{S_2}
&\le\left\lceil\frac{\ln(1+p_{\max}W)+\ell\cdot\ln(2)}{1-\lambda}\right\rceil.
\end{align*}

\end{restatable}

The above lemma reduces the analysis of the  hitting
time of the  Markov chain to a weighted bound on the transition probabilities (for arbitrary weights).
For our analysis we assign each state $i$ of $\mathcal{X}$ with $i>0$, the weight (or mass) $w_i=1/i$.
By bounding the probability of each transition,
we show that, for every $j\in\Ccal$,
\begin{align}
\sum_{i\in\Ccal}w_i\cdot K(i,j)
\le\lambda_\varepsilon\cdot w_j,\qquad \lambda_\varepsilon=\frac{1+\varepsilon/2}{1+\varepsilon}<1. \label{eqn:dramaticweightloss}    
\end{align}
Thus, when the starting states carry masses $w_i$, the total mass
returning to each nonterminal state $j$ before reaching $\Hcalp$
is at most $\lambda_\varepsilon$ times its original mass $w_j$.
Iterating on this bound reduces our analysis 
to bounding the probability  of path segments that 
avoid $\Hcalp$. Together with \cref{prop:escape}, 
\eqref{eqn:dramaticweightloss} implies that $\Hcalp$
is reached within $O_\gamma(\ln(n)/\varepsilon)$ transitions
of $\mathcal R$ with probability at least $1-n^{-\gamma}$. The factor
$1/\varepsilon$ comes from
$1/(1-\lambda_\varepsilon)=2\cdot(1+\varepsilon)/\varepsilon$.

Each transition costs $O_\gamma(\ln(n)/\ln(k))$ rounds of $\mathcal X$
with high probability. Since the success probability at each visit to
$\Hcalp$ is bounded below independently of $\varepsilon$, we obtain
an expected convergence time of $O(\ln^2(n)/(\varepsilon\cdot\ln(k)))$.
For the high-probability bound, we use the distribution of the first
core state after an unsuccessful attempt to control the waiting times
between visits. This gives a total of $O_\gamma(\ln^2(n)/\varepsilon)$
rounds with high probability.


The proof is structured as follows:
\cref{sec:attempts} proves that
each state in $\Hcalp$
reaches consensus within a single transition with constant probability, as we claimed.
\cref{sec:time-in-outside-states} bounds the time our process spends between two steps of $\mathcal{R}$, i.~e., the time spent in outside states. 
In \cref{sec:transition-probabilties}, we bound the sum of (weighted) transition probabilities $K(i,j)$ of $\mathcal{R}$.
 Finally,  in \cref{sec:expected-time}, we combine the earlier results to prove the expected convergence time to reach consensus  and in \cref{sec:whp-time}, we prove the w.h.p.\ $O_\gamma(\ln^2(n)/\varepsilon)$ convergence time by  leveraging the hitting time distribution 
 in $\mathcal{C}$.

\subsection{Reaching Consensus from the Good States \texorpdfstring{$\Hcalp$}{H+}}
 \label{sec:attempts} 
Recall that the set of good states is defined as
$\Hcalp =\left\{x:f(x)\le b\right\}$. We show that the probability of reaching consensus in the next transition step from any good state is at least constant.
\begin{restatable}{rproposition}{attempt}
\label{prop:attempt}
Let $t \geq 0$ and $x \in \Hcalp$ be arbitrary. Then $\pr{X_{t+1} = 0\mid X_t=x}
\ge e^{-8b}.$
\end{restatable}
\begin{proof}
As the process is Markovian and only depends on $X_t$,
the next update follows the usual rule independent of earlier steps. 
Fix $X_t$ to be some 
$x\in \Hcalp$ and omit it from conditional probabilities and expectations below for readability. 
For $a \in \{0,1\}$ let $p_{a}$ be the probability that an agent picks $a$ as its next value.
Further, w.l.o.g.\footnote{Without loss of generality.} let $p_0 \geq \frac{1}{2} \geq p_1$. 
Let $Y_1$ be the number of agents choosing
opinion $1$ and note that $Y_1 \sim\operatorname{Bin}(n,p_1)$.
Further, for every outcome,
\begin{align*}
X_{t+1} = \min(Y_1,n-Y_1)&\ge \frac{\min(Y_1,n-Y_1)\cdot\max(Y_1,n-Y_1)}{n}= \frac{Y_1\cdot(n-Y_1)}n.
\end{align*}
The first inequality follows as $\max(Y_1,n-Y_1) \leq n$ and the last from $\min(Y_1,n-Y_1)\cdot\max(Y_1,n-Y_1) = Y_1\cdot(n-Y_1)$.
Since $X_t$
is good, taking expectations gives
\begin{align*}
b
\ge f(x)
\ge \frac{\E{Y_1\cdot(n-Y_1)}}{n}
=(n-1)\cdot p_1\cdot (1-p_1)
\ge \frac{np_1}{4}.
\end{align*}
The last inequality uses $n\ge 2$ and $p_{1}\le1/2$.
Thus, $p_1 \leq \tfrac{4b}{n}$.
If $Y_1=0$, all nodes choose $0$ and consensus
is reached. Using $\ln(1-p_1)\ge-2p_1$ for $p_1\le1/2$, we obtain
\begin{align*}
\pr{X_{t+1}=0}
&\ge \Pr(Y_1=0)
=(1-p_1)^n
\ge e^{-2np_1}
\ge e^{-2n\cdot(\tfrac{4b}{n})}
= e^{-8b}.
\end{align*}
This proves the proposition.
\end{proof}

\subsection{Drift Towards the Core and Good States}
 \label{sec:time-in-outside-states} 
We now show that, from any starting state, the original chain
$\mathcal X$ visits $\Ccal\cup\Hcalp$ within the next
$O_\gamma(\ln(n)/\ln(k))$ rounds with high probability.
When $\mathcal X$ starts in the core, the number of rounds until this
visit to $\Ccal \cup \Hcalp$ is precisely the cost of one transition of the auxiliary chain
$\mathcal R$. When $\mathcal X$ starts in $\Lcal$ or $\Ucal$, the same
bound applies.
\begin{restatable}{rproposition}{duration}
    \label{prop:return-duration}
Let $k$ be as in \cref{thm:main} and let $c(i)$ be the number of
rounds of the original chain $\mathcal X$ from state $i$
to the next visit to $\Ccal\cup\Hcalp$.
For every fixed $\gamma>0$ there is a constant $C_\gamma>0$
independent of $\varepsilon$ such that, for every $i\in[n/2]$
and sufficiently large $n$,
\begin{align*}
\pr{c(i)>C_\gamma\frac{\ln(n)}{\ln(k)}}&\le n^{-\gamma}.
\end{align*}
\end{restatable}
We use three estimates for excursions outside
$\Ccal\cup\Hcalp$. The first two bound the time spent in the upper
and lower regions. The third shows that a lower excursion
ends in $\Ccal\cup\Hcalp$ with high probability. We prove all three in \cref{sec:outside-proofs}.

\begin{restatable}{lemma}{uppertours}
\label{lemma:uppertours}
Let $\tau_{\mathcal U}=\inf\{t\ge0:X_t<R\}$ be the first exit
time from $\Ucal$.
For every fixed $\gamma>0$ there is a constant $C_\gamma>0$
independent of $\varepsilon$ such that, for every $x\in\Ucal$
and sufficiently large $n$,
\begin{align*}
\pr{\tau_{\mathcal U}>C_\gamma\frac{\ln(n)}{\ln(k)}\mid X_0=x}
&\le n^{-\gamma}.
\end{align*}
\end{restatable}

\begin{restatable}{lemma}{lowertours}
\label{lemma:lowertours}
Let $\tau_L=\inf\{t\ge0:X_t=0\text{ or }X_t\ge L\}$.
For every fixed $\gamma>0$ and sufficiently large $n$,
\begin{align*}
\pr{\tau_L>
\left\lceil\frac{\ln(L)}{\ln(k/2)}\right\rceil}
\le n^{-\gamma}.
\end{align*}
\end{restatable}

\begin{restatable}{lemma}{nolowerupper}
\label{lemma:nolowerupper}
Let $\tau_L=\inf\{t\ge0:X_t\notin\mathcal L\}$ be the first
exit time from the lower region.
For every fixed $\gamma>0$ and sufficiently large $n$,
uniformly over all initial states $x\in\mathcal L$,
\begin{align*}
\pr{X_{\tau_L}\in\Ccal\cup\Hcalp\mid X_0=x}
\ge1-n^{-\gamma}.
\end{align*}
\end{restatable}

\begin{proof}[Proof of \cref{prop:return-duration}]
Fix $\gamma>0$ and apply
\cref{lemma:uppertours,lemma:lowertours,lemma:nolowerupper}
with exponent $\gamma+1$.
Outside $\Ccal\cup\Hcalp$, the process lies in either the
upper or the lower region.
An upper tour ends either in $\Ccal\cup\Hcalp$ or in the
lower region, and \cref{lemma:nolowerupper} ensures that
a lower tour ends in $\Ccal\cup\Hcalp$.
Thus, on the event that all three bounds hold, the process
returns or reaches consensus after at most one upper tour
followed by at most one lower tour.
By \cref{lemma:uppertours,lemma:lowertours}, their total
length is $O_\gamma(\ln(n)/\ln(k))$ with a constant
independent of $\varepsilon$.
A possible initial update from $\Ccal\cup\Hcalp$ adds only one step.
A final union bound shows that this event has probability at least
$
1-3n^{-(\gamma+1)}\ge1-n^{-\gamma}
$
for sufficiently large $n$, proving the proposition.
\end{proof}

\subsection{Transition Probabilities of \texorpdfstring{$\mathcal{R}$}{R}}
\label{sec:transition-probabilties}


Give each core state $i\in\Ccal$ mass $1/i$. We show that the
mass returning to any fixed target $j\in\Ccal$ is at most a
constant fraction of its initial mass $1/j$.

\begin{restatable}{proposition}{contraction}
\label{prop:contraction}
Let $k$ be as in \cref{thm:main}. For a sufficiently large constant
$b$ independent of $\varepsilon$, all sufficiently large $n$ and every
target $j\in\Ccal$, the return probabilities satisfy
\begin{align*}
\sum_{i\in\Ccal}\frac{K(i,j)}i
&\le \frac{1+\varepsilon/2}{1+\varepsilon}\cdot\frac1j.
\end{align*}
\end{restatable}

We first bound the return mass for $\widehat{\mathcal X}$. Starting
in the core, let $\widehat\tau=\inf\{t\ge1:\widehat X_t\notin\Ucal\}$.
For each $z\in\Lcal\cup\Ccal$, we sum over sources $i\in\Ccal$
to define the \emph{entry mass}
\begin{align*}
\widehat P_w(\Ccal,z\mid\Ucal)
&=\sum_{i\in\Ccal}\frac1i\cdot
\pr{\widehat\tau<\infty,\ \widehat X_{\widehat\tau}=z\mid\widehat X_0=i}.
\end{align*}
The subscript $w$ records the weight $1/i$. The bar restricts the
intermediate states to $\Ucal$ without renormalizing probabilities.
We include paths of every positive length.

For states $x,y$, a set of states $S$ and an integer $h\ge1$, define
\begin{align*}
\widehat P^h(x,y\mid S)
&=\pr{\widehat X_h=y,\ \widehat X_t\in S\text{ for all }1\le t<h
       \mid\widehat X_0=x}.
\end{align*}
For $h=1$ there are no intermediate states, so
$\widehat P^1(x,y\mid S)=\widehat P(x,y)$ for every $S$.

Fix $j\in\Ccal$. A path returning to $j$ either reaches $j$ at
$\widehat\tau$ or enters $\Lcal$ at some $z$. In the latter case,
the path stays in $\Lcal$ until the return by \cref{lem:lower-growth}.
By the strong Markov property at $\widehat\tau$, summing over
$i\in\Ccal$, $z\in\Lcal$ and remaining lengths $h\ge1$ gives
\begin{align}
\sum_{i\in\Ccal}\frac{\widehat K(i,j)}i
&=\widehat P_w(\Ccal,j\mid\Ucal)
+\sum_{h\ge1}\sum_{z\in\Lcal}
\widehat P_w(\Ccal,z\mid\Ucal)\cdot\widehat P^h(z,j\mid\Lcal).
\label{eq:lower-return-decomposition}
\end{align}

We need the entry mass at $z=j$ for the first term in
\eqref{eq:lower-return-decomposition} and at every $z\in\Lcal$ for the second.

\begin{restatable}[Entry mass from the core]{lemma}{entrymass}
\label{lem:upper-entries-main-text}
Fix $0<\varepsilon\le1$ and $b>9$. Let $k=\Theta(\ln^{1+\varepsilon}(n))$
be odd and take $n$ sufficiently large. Give each source $i\in\Ccal$
mass $1/i$. For every $z\in\Lcal\cup\Ccal$, the total mass reaching
$z$ in $\widehat{\mathcal X}$ with all intermediate states in $\Ucal$
satisfies
\begin{align*}
\widehat P_w(\Ccal,z\mid\Ucal)
&\le \frac1z\cdot
\begin{cases}
\dfrac{1+C/\ln(\ln(n))}{\ln(n/z)} & \text{if } z>k^2,\\[5pt]
\dfrac{C}{\ln(n)} & \text{if } b/2\le z\le k^2,\\[5pt]
\dfrac{C\cdot e^{-cb}}{\ln(n)} & \text{if } 1\le z<b/2.
\end{cases}
\end{align*}
The constants $C,c>0$ are independent of $b$, $z$ and $\varepsilon$.
\end{restatable}

\begin{proof}[Proof idea]
To illustrate the main idea, we focus on targets $z>k^2$ and omit
tours through $\Ucal$. To bound the mass
$\sum_{i\in\Ccal}\widehat P(i,z)/i$ that reaches $z$ in one step,
we first bound $1/i$ for every core state $i$ with $\widehat P(i,z)>0$.
From $i$, each agent samples only the majority opinion with probability
$q_i=(1-i/n)^k$. The expected number of such agents is $nq_i$.
For a step to $z$ to survive the stopping rule, the mean $f(i)$ of
the next minority size must be close to $z$. The proof of
\cref{lem:core-source-range} shows that $nq_i=f(i)+o(1)$ in this range.
We can therefore estimate $i$ as follows.
\begin{align*}
i&=n\cdot\left(1-\sqrt[k]{q_i}\right)
&&\text{by solving }q_i=(1-i/n)^k\text{ for }i\\
&\approx n\cdot\left(1-\sqrt[k]{z/n}\right)
&&\text{since }nq_i\approx z\\
&=n\cdot\left(1-e^{-\ln(n/z)/k}\right)
&&\text{by writing the root as an exponential}\\
&\approx\frac nk\cdot\ln\left(\frac nz\right)
&&\text{since }1-e^{-x}\approx x\text{ for small }x.
\end{align*}
Taking the reciprocal of the lower bound in \cref{lem:core-source-range} gives the required upper bound on $1/i$.

It remains to bound $\sum_{i\in\Ccal}\widehat P(i,z)$. Write
$b_y(q)=\pr{\Bin(n,q)=y}$ for the probability of exactly $y$ successes
in $n$ independent trials with success probability $q$.
Every core state $i$ satisfies
$nq_i\ge3b/4$ for large $n$, as verified in \cref{sec:one-step-transitions}.
For every integer $b/2\le y<n$, we obtain
\begin{align*}
\sum_{i\in\Ccal}b_y(q_i)
&\le\frac n{ky}+O\!\left(\frac1{\sqrt{\min\{y,n-y\}}}\right)
&&\text{by \cref{lem:core-binomial-sums}.}
\end{align*}
A surviving step from the core has outcome $\min(U_t,n-U_t)$. Thus
\begin{align*}
\sum_{i\in\Ccal}\widehat P(i,z)
&\le\sum_{i\in\Ccal}b_z(q_i)+\sum_{i\in\Ccal}b_{n-z}(q_i)
&&\text{since reaching }z\text{ requires }U_t\in\{z,n-z\}\\
&\le\frac n{kz}+\frac n{k\cdot(n-z)}+O\!\left(\frac1{\sqrt z}\right)
&&\text{by \cref{lem:core-binomial-sums} with }y=z\text{ and }y=n-z\\
&=(1+o(1))\frac n{kz}
&&\text{since }z/n=o(1)\text{ and }k\cdot\sqrt z/n=o(1).
\end{align*}
We now put the weights back into the sum, bounding $1/i$ for each
contributing source $i$.
\begin{align*}
\sum_{i\in\Ccal}\frac{\widehat P(i,z)}i
&\le (1+o(1))\frac{k}{n\cdot\ln(n/z)}\cdot\sum_{i\in\Ccal}\widehat P(i,z)
&&\text{by \cref{lem:core-source-range}}\\
&\le (1+o(1))\frac{k}{n\cdot\ln(n/z)}\cdot\frac n{kz}
&&\text{by the preceding estimate}\\
&=\frac{1+o(1)}{z\cdot\ln(n/z)}
&&\text{after cancelling }k\text{ and }n.\qedhere
\end{align*}
\end{proof}

For the second term in the return decomposition \eqref{eq:lower-return-decomposition}
of \cref{sec:transition-probabilties}, we also need to bound the sum of
$\widehat P^h(z,j\mid\Lcal)$ over lower starting
states $z$ for fixed $h$ and $j$. Restricting the sum to $z\ge s$ lets
us treat the three ranges in \cref{lem:upper-entries-main-text}
separately by taking $s=k^2$, $s=b/2$ and $s=1$, respectively.

\begin{restatable}[Transitions through the lower region]{lemma}{lowertransport}
\label{lem:lower-transport}
Fix $0<\varepsilon\le1$ and let $k=\Theta(\ln^{1+\varepsilon}(n))$
be odd. There is a constant $C>0$ such that, for all sufficiently
large $n$, every integer $h\ge1$, every threshold $s\ge1$ and every
target $j\in\Ccal$,
\begin{align*}
\sum_{\substack{z\in\Lcal\\z\ge s}}\widehat P^h(z,j\mid\Lcal)
&\le\frac1{k^h}\cdot\left(1+C\frac jn+C\cdot\sqrt{\frac{k}{s}}\right).
\end{align*}
\end{restatable}

\begin{proof}[Proof idea]
To illustrate the main idea, we focus on starting states $z>k^2$.
The key step in \cref{lem:lower-one-step} is to bound
$\sum_{x\in\Lcal}\widehat P(x,y)$ for a fixed destination $y$.
By \cref{lem:lower-growth}, each surviving step from $\Lcal$ increases
the state by a factor of at least $k/2$, so every destination on a
contributing path satisfies $k^3/2\le y\le j=o(n)$.
Given $X_t=x\in\Lcal$, the count $U_t$ has distribution $\Bin(n,q_x)$
with $q_x=(1-x/n)^k$. Its mean is $nq_x\ge n-kx>3n/4$, so $U_t=y$
requires a deviation of at least $n/2$. The factor $1/k$ comes from
the other outcome, $U_t=n-y$.
\begin{align*}
\sum_{x\in\Lcal}\widehat P(x,y)
&\le\sum_{x\in\Lcal}b_y(q_x)+\sum_{x\in\Lcal}b_{n-y}(q_x)
&&\text{since reaching }y\text{ requires }\min(U_t,n-U_t)=y\\
&\le e^{-\Omega(n)}+\sum_{x\in\Lcal}b_{n-y}(q_x)
&&\text{by \cref{claim:binomial-deviation} with }t=n/2\\
&\le e^{-\Omega(n)}+\frac{n}{k\cdot(n-y)}+O\!\left(\frac1{\sqrt y}\right)
&&\text{by \cref{lem:core-binomial-sums} with target }n-y\\
&=\frac1k\cdot\left(1+O\!\left(\frac yn\right)+O\!\left(\frac{k}{\sqrt y}\right)\right)
&&\text{since }n/(n-y)=1+O(y/n).
\end{align*}
Consider the contributing paths $x_0=z,\ldots,x_h=j$. If there are
none, the sum is zero. We first sum over $x_0$ with $x_1$ fixed and
bound this sum by its maximum over all possible $x_1$. We repeat
this step for $x_1,\ldots,x_{h-1}$, always taking the maximum over
states $x_r$ that occur at step $r$ on a contributing path.
Since $z>k^2$, \cref{lem:lower-path-growth}
gives $k^2\cdot(k/2)^r\le x_r\le j\cdot(2/k)^{h-r}$ for $1\le r\le h$.
Thus $x_r/n\le (j/n)\cdot(2/k)^{h-r}$ and $k/\sqrt{x_r}\le(2/k)^{r/2}$.
Applying the one-step bound in \cref{lem:lower-one-step} at each $x_r$ and multiplying gives
\begin{align*}
\sum_{\substack{z\in\Lcal\\z>k^2}}\widehat P^h(z,j\mid\Lcal)
&\le\prod_{r=1}^h\left(\max_{x_r}\sum_{x\in\Lcal}\widehat P(x,x_r)\right)
&&\text{by summing over }x_0,\ldots,x_{h-1}\\
&\le\frac1{k^h}\cdot\prod_{r=1}^h
\left(1+O\!\left(\frac jn\cdot(2/k)^{h-r}\right)
+O\!\left((2/k)^{r/2}\right)\right)
&&\text{by \cref{lem:lower-one-step,lem:lower-path-growth}}\\
&\le\frac1{k^h}\cdot\exp\!\left(
O\!\left(\frac jn\cdot\sum_{r=0}^{h-1}(2/k)^r\right)
+O\!\left(\sum_{r=1}^h(2/k)^{r/2}\right)\right)
&&\text{since }1+u\le e^u.
\end{align*}
Both geometric sums are at most twice their first terms, $1$ and
$\sqrt{2/k}$, since both ratios are at most $1/2$ for large $n$. Thus
\begin{align*}
\sum_{\substack{z\in\Lcal\\z>k^2}}\widehat P^h(z,j\mid\Lcal)
&\le\frac1{k^h}\cdot\exp\!\left(O\!\left(\frac jn\right)
+O\!\left(\frac1{\sqrt k}\right)\right)
&&\text{by summing both geometric series}\\
&\le\frac1{k^h}\cdot\left(1+O\!\left(\frac jn\right)
+O\!\left(\frac1{\sqrt k}\right)\right)
&&\text{since }e^u=1+O(u)\text{ for }u=o(1)\\
&=\frac{1+o(1)}{k^h}
&&\text{since }j=o(n)\text{ and }k\to\infty.
\end{align*}

For $z\le k^2$, the first step can contribute a much larger error.
The state grows so quickly that $k/\sqrt{x_r}$ is already bounded by
a constant at the second step. We therefore treat the first step
separately and bound the remaining product as above.
\end{proof}

We combine \cref{lem:upper-entries-main-text,lem:lower-transport} and
sum over $h\ge1$ to bound the total mass returning to $j$ through $\Lcal$.

\begin{restatable}[Returns through the lower region]{lemma}{lowerreturns}
\label{lem:aux-contraction-main-text}
Let $k$ be as in \cref{thm:main} and fix $\gamma>0$. Choose the
window constant $A_\gamma$ and then $b>9$ sufficiently
large, both independently of $\varepsilon$. For all sufficiently
large $n$ and every target $j\in\Ccal$, the mass returning through
$\Lcal$ in $\widehat{\mathcal X}$ satisfies
\begin{align*}
\sum_{h\ge1}\sum_{z\in\Lcal}
\widehat P_w(\Ccal,z\mid\Ucal)\cdot\widehat P^h(z,j\mid\Lcal)
&\le\frac1j\cdot\left(\frac1{1+\varepsilon}
+C\frac{\sqrt k}{\ln(n)}\cdot\left(\frac1{\sqrt b}+e^{-cb}\right)\right)
\le\frac{1+\varepsilon/4}{1+\varepsilon}\cdot\frac1j,
\end{align*}
where $C,c>0$ are independent of $b$ and $\varepsilon$.
\end{restatable}

\begin{proof}[Proof idea]
The proof amounts to a straightforward but cumbersome calculation.
For $z>k^2$, summing over $h$ gives a harmonic sum that yields the
leading term $1/(j\cdot(1+\varepsilon))$. The two remaining ranges of $z$
contribute only to the error term.
\end{proof}

It remains to bound the probability that the stopping rule discards
a return to $j$.

\begin{restatable}[Effect of the stopping rule on return probabilities]{lemma}{discardedreturns}
\label{lem:discarded-returns}
Let $k$ be as in \cref{thm:main} and fix $b>9$ and $\gamma>0$.
Choose the window constant $A_\gamma$
sufficiently large in terms of $\gamma$ alone.
For all sufficiently large $n$, every $i\in\Ccal$ and every
$j\in\Ccal\cup\Hcalp$, we have
\begin{align*}
0\le K(i,j)-\widehat K(i,j)&<n^{-\gamma}.
\end{align*}
\end{restatable}

\begin{proof}[Proof idea]
We use the same samples for both processes until the stopping rule
discards the path. By \cref{prop:return-duration}, the next visit to
$\Ccal\cup\Hcalp$ takes only $O(\ln(n)/\ln(k))$ rounds with high
probability. We bound the probability of stopping in any one round
and take a union bound over these rounds.
\end{proof}

We prove \cref{lem:upper-entries-main-text,lem:lower-transport,lem:aux-contraction-main-text,lem:discarded-returns}
in \cref{sec:contraction-proof}.

\filbreak
\begin{proof}[Proof of \cref{prop:contraction}]
Fix $j\in\Ccal$ and take $\gamma=2$. Choose the window constant
$A_2$ large enough for
\cref{lem:aux-contraction-main-text,lem:discarded-returns} and then
choose $b$ as in \cref{lem:aux-contraction-main-text}.
Both choices are independent of $\varepsilon$.
For large $n$, we have $j\ge L\ge n/(4k)>k^2$ and $j\le M=o(n)$.
We obtain
\begin{align*}
\sum_{i\in\Ccal}\frac{K(i,j)}i
&\le \sum_{i\in\Ccal}\frac{\widehat K(i,j)}i
 +\frac1{n^2}\cdot\sum_{i\in\Ccal}\frac1i
&&\text{by \cref{lem:discarded-returns}}\\
&\le \widehat P_w(\Ccal,j\mid\Ucal)
 +\sum_{h\ge1}\sum_{z\in\Lcal}
 \widehat P_w(\Ccal,z\mid\Ucal)\cdot\widehat P^h(z,j\mid\Lcal)+\frac1n
&&\text{by \eqref{eq:lower-return-decomposition} (\cref{sec:transition-probabilties}) and }\sum_{i\in\Ccal}\frac1i\le n\\
&\le \widehat P_w(\Ccal,j\mid\Ucal)
 +\frac{1+\varepsilon/4}{1+\varepsilon}\cdot\frac1j+\frac1n
&&\text{by \cref{lem:aux-contraction-main-text}}\\
&\le \frac{1+C/\ln(\ln(n))}{j\cdot\ln(n/j)}
 +\frac{1+\varepsilon/4}{1+\varepsilon}\cdot\frac1j+\frac1n
&&\text{by \cref{lem:upper-entries-main-text} with }z=j\\
&\le \frac{1+\varepsilon/4}{1+\varepsilon}\cdot\frac1j
 +\frac{\varepsilon}{4\cdot(1+\varepsilon)}\cdot\frac1j
&&\text{for sufficiently large }n\\
&=\frac{1+\varepsilon/2}{1+\varepsilon}\cdot\frac1j.
\end{align*}
The last inequality uses $\ln(n/j)\ge\ln(n/M)\to\infty$ and
$j/n\le M/n\to0$. Thus the entry mass at $j$ and the error $1/n$
are both $o(1/j)$ uniformly over the core for fixed $\varepsilon>0$.
\end{proof}

\subsection{Bound on the Expected Convergence Time}
\label{sec:expected-time}
We first bound the time to reach $\Hcalp$ from any initial state.
The dependence on $\varepsilon$ comes from the number of transitions
of $\mathcal R$ needed to reach this set. By \cref{prop:contraction},
the return probabilities satisfy the contraction condition
of \cref{prop:escape} with $w_i=1/i$
and contraction factor $\lambda_\varepsilon$, where
\begin{align*}
\frac{1}{1-\lambda_\varepsilon}
&=\frac{2\cdot(1+\varepsilon)}{\varepsilon}\le\frac4{\varepsilon}.
\end{align*}
Fix $\gamma>0$, set $\gamma'=\gamma+3$ and take
$\ell=\lceil\gamma'\cdot\ln(n)/\ln(2)\rceil$.
Start $\mathcal R$ at the first visit to $\Ccal\cup\Hcalp$.
Since $p_{\max}\le1$ and $W\le n\cdot(1+\ln(n))$, \cref{prop:escape}
gives the following bound on the number $\bar\tau$ of transitions
to $\Hcalp$ with probability at least $1-2^{-\ell}\ge1-n^{-\gamma'}$.
\begin{align}
\bar\tau\le m
&:=\left\lceil\frac{\ln(1+n\cdot(1+\ln(n)))+\ell\cdot\ln(2)}
                   {1-\lambda_\varepsilon}\right\rceil
=O_\gamma\!\left(\frac{\ln(n)}{\varepsilon}\right).
\label{eq:first}
\end{align}

By \cref{prop:return-duration}, the initial wait and each subsequent
transition take at most $d=\lceil C_{\gamma'}\cdot\ln(n)/\ln(k)\rceil$
rounds each, except with conditional probability at most $n^{-\gamma'}$.
A union bound over these $m+1$ waits and the event $\bar\tau>m$
in \eqref{eq:first} shows that, with probability at least
$1-(m+2)n^{-\gamma'}$, the number of rounds until $\mathcal X$ reaches
$\Hcalp$ is at most
\begin{align*}
T_{\Hcalp}&=(m+1)d
=O_\gamma\!\left(\frac{\ln^2(n)}{\varepsilon\cdot\ln(k)}\right).
\end{align*}

For the expectation, take $\gamma=1$. The preceding probability
is at least $1/2$ for large $n$. By \cref{prop:attempt}, the next
update after reaching $\Hcalp$ achieves consensus with probability
at least $\delta=e^{-8b}$. The choice of $b$ in
\cref{lem:aux-contraction-main-text} makes $\delta$ independent
of $\varepsilon$. Thus every block of $T_{\Hcalp}+1$ rounds has
conditional success probability at least $\delta/2$, regardless
of the state at its start. By the Markov property,
$\pr{T>r\cdot(T_{\Hcalp}+1)}\le(1-\delta/2)^r$ for every integer $r\ge0$.
Summing over these integers gives
\begin{align*}
\E{T}
&\le (T_{\Hcalp}+1)\cdot\sum_{r\ge0}(1-\delta/2)^r
=\frac{2\cdot(T_{\Hcalp}+1)}{\delta}
=O\!\left(\frac{\ln^2(n)}{\varepsilon\cdot\ln(k)}\right).
\end{align*}

\subsection{High Confidence Bound}
\label{sec:whp-time}
Fix $\gamma>0$ and use $\gamma'$, $m$, $d$ and $T_{\Hcalp}$ from
\cref{sec:expected-time} for this choice of $\gamma$. After the
first visit to $\Hcalp$, the next update typically leaves few
minority agents. This lets us bound each subsequent waiting time
more sharply than the initial wait.

Starting at the first visit to $\Hcalp$, couple $\mathcal X$ to
an auxiliary process $\Xb$ that follows the same
updates but jumps to $0$ in either of two events. The first is that
the next visit to $\Ccal\cup\Hcalp$ takes more than $d$ rounds,
in which case we make the jump at round $d$ of that excursion.
The second is that an update from $\Hcalp$ gives a state larger
than $D\cdot\ln(n)$, for a sufficiently large constant $D$.
Each event has conditional probability at most $n^{-\gamma'}$ at
the start of a visit or excursion. For the first event this follows
from \cref{prop:return-duration}. For the second, apply a Chernoff
bound to the binomial count of mean at most $4b$ from the proof of
\cref{prop:attempt}.

\begin{proposition}
\label{prop:domination}
Let $k$ be as in \cref{thm:main}. At any time $t$ with
$\bar X_t\in\Hcalp$, let
$T^+=\inf\{s\ge1:\bar X_{t+s}\in\Hcalp\}$.
Conditional on the history up to time $t$, the waiting time $T^+$
is stochastically dominated by $C_\gamma Z\cdot\ln(n)/\varepsilon$,
where $Z\sim\operatorname{Geom}(1/2)$ and $C_\gamma$ is independent
of $\varepsilon$.
\end{proposition}
\begin{proof}
Fix the history up to time $t$. For each integer $\ell\ge1$ let
$\tau_\ell$ be the least integer such that $\pr{T^+>\tau_\ell}\le2^{-\ell}$.
We show that $\tau_\ell\le C_\gamma\ell\cdot\ln(n)/\varepsilon$.

Unless the next update achieves consensus, the new state
satisfies $1\le x\le D\cdot\ln(n)$. By \cref{lemma:returnmax}
with this choice of $D$, the
probability that $\mathcal X$ first enters $\Ccal$ at any given
$j\in\Ccal$ is $o(k^2/n)$ uniformly over these starting states.
Requiring entry before the next visit to $\Hcalp$ and before the
time limit only decreases this probability. Averaging over the first
update gives $p_{\max}\le k^2/n$ for large $n$ at the first
subsequent visit to $\Ccal\cup\Hcalp$. Hence
$\ln(1+p_{\max}W)\le\ln(1+k^2\cdot(1+\ln(n)))=O(\ln(k))$
since $W\le n\cdot(1+\ln(n))$ and $k\ge\ln(n)$.

The cutoff at $d$ can only decrease the probabilities of returning
to $\Ccal$. We may therefore apply \cref{prop:escape,prop:contraction}
with weights $w_i=1/i$ and factor $\lambda_\varepsilon$. The first
visit to $\Ccal\cup\Hcalp$ after time $t$ and each subsequent
transition cost at most $d$ rounds. For every integer $\ell\ge1$,
\begin{align*}
\tau_\ell
&=O\!\left(d\cdot\left(1+\frac{\ln(1+p_{\max}W)+\ell}
                                {1-\lambda_\varepsilon}\right)\right)
=O_\gamma\!\left(\frac{\ln(n)}{\ln(k)}
                 \cdot\frac{\ln(k)+\ell}{\varepsilon}\right)
=O_\gamma\!\left(\frac{\ell\cdot\ln(n)}{\varepsilon}\right).
\end{align*}
Since $\pr{Z>\ell}=2^{-\ell}$, this proves the claimed domination.
\end{proof}

Each visit to $\Hcalp$ gives a conditional success probability of
at least $\delta=e^{-8b}$. Thus the probability that more than
$q=\lceil e^{8b}\gamma'\cdot\ln(n)\rceil=O_\gamma(\ln(n))$ attempts
are needed is at most $(1-\delta)^q\le n^{-\gamma'}$.
For integers $1\le i\le q$, let $T_i$ be the successive waiting
times between visits, set to zero after consensus. With $C_\gamma$ as in
\cref{prop:domination}, we may couple these times to independent
$Z_i\sim\operatorname{Geom}(1/2)$ so that
$T_i\le C_\gamma Z_i\cdot\ln(n)/\varepsilon$, using a fresh uniform
variable at each visit. Summing over $1\le i\le q$ and applying
\cref{lem:janson} with $\lambda=4$ gives
\begin{align*}
\pr{\sum_{i=1}^q T_i>\frac{8C_\gamma q\cdot\ln(n)}{\varepsilon}}
&\le \pr{\sum_{i=1}^q Z_i>8q}
\le e^{-q\cdot(3-\ln(4))}\le n^{-\gamma'}.
\end{align*}
Thus, except with probability at most $2n^{-\gamma'}$, the auxiliary
process reaches consensus within
$s=\lceil8C_\gamma q\cdot\ln(n)/\varepsilon\rceil\allowbreak
=O_\gamma(\ln^2(n)/\varepsilon)$ rounds after the first visit.

At most $s$ excursions and $s$ updates from $\Hcalp$ start in
these rounds. A union bound gives probability at most $2s n^{-\gamma'}$
that the coupled processes disagree before consensus in this time.
Including the initial wait from \cref{sec:expected-time}, we obtain
\begin{align*}
\pr{T>T_{\Hcalp}+s}
&\le(m+4+2s)n^{-\gamma'}
=O_\gamma\!\left(\frac{\ln^2(n)}{\varepsilon}\cdot n^{-\gamma'}\right)
\le n^{-\gamma}.
\end{align*}
Here $\gamma'=\gamma+3$ and $\varepsilon>0$ is fixed.
Since $T_{\Hcalp}+s=O_\gamma(\ln^2(n)/\varepsilon)$, this proves
\cref{thm:main}.

\section{Conclusion}
\label{sec:concl}
For every fixed $0<\varepsilon\le1$, we have shown that an odd sample
size $k=\Theta(\ln^{1+\varepsilon}(n))$ suffices for \MIN to reach
consensus from every initial configuration in
$O(\ln^2(n)/\ln(\ln(n)))$ rounds in expectation and $O(\ln^2(n))$
rounds with high probability. The main open question concerns the
case $k=\Theta(\ln(n))$. For every sufficiently large constant $c$
and odd $k\sim c\cdot\ln(n)$, does \MIN reach consensus from every
initial configuration in $O(\ln^a(n))$ rounds for some small constant
$a$, both in expectation and with high probability?

One obstacle to letting $\varepsilon$ tend to zero is the
factor $1/\varepsilon$ in both bounds of \cref{thm:main}. Recall that
we assign weight $w_i=1/i$ to each state $i\in\Ccal$. By
\cref{prop:contraction}, after one transition of $\mathcal R$, the
total mass returning to each $j\in\Ccal$ is at most
$\lambda_\varepsilon\cdot w_j$, where
$\lambda_\varepsilon=(1+\varepsilon/2)/(1+\varepsilon)$.
As $\varepsilon$ tends to zero, $\lambda_\varepsilon$ tends to one.
This introduces a factor of
$1/(1-\lambda_\varepsilon)=2\cdot(1+\varepsilon)/\varepsilon$
in the hitting time bound of \cref{prop:escape}. At $\varepsilon=0$,
the estimate gives no contraction at all.

One possible way forward is to exploit the freedom to choose the
weights in \cref{prop:escape}. Giving a state more weight allows more
mass to return to it, but also increases the mass it sends to other
states. Can we balance these two effects so that, even for
$k\sim c\cdot\ln(n)$, the contraction factor stays bounded away from
one and the ratio of the largest to the smallest weight grows at most
polynomially in $n$? With such weights, \cref{prop:escape} would give
an $O(\ln(n))$ bound on the number of transitions of $\mathcal R$
needed to reach $\Hcalp$ with high probability.

\clearpage

\section{Detailed Proofs}
\label{sec:detailedproofs}
Throughout this section, for integers $0\le a\le n$ and parameters
$0\le q\le1$, we write $b_a(q)=\pr{\Bin(n,q)=a}$ for the binomial
probability of exactly $a$ successes.

\subsection[Detailed Proofs of Section~\getrefnumber{sec:time-in-outside-states}]
  {Detailed Proofs of \cref{sec:time-in-outside-states}}
\label{sec:outside-proofs}

Throughout this subsection, we fix $0<\varepsilon\le1$ and let
$k=\Theta(\ln^{1+\varepsilon}(n))$ be odd.

\uppertours*

\begin{proof}
Let $\Delta_t=n/2-X_t$ be the gap between $n/2$ and the minority size.
We have $X_t<R$ precisely when $\Delta_t>n/2-R$. By \cref{lem:good-state-bounds},
\begin{align*}
0\le\frac n2-R&\le\Rdiff=o(n).
\end{align*}

Let $p_t=X_t/n=1/2-\Delta_t/n$ and let $Y_{t+1}$ count the agents
adopting the current majority opinion. Recall from \cref{sec:preliminaries}
that $r(p_t)$ is the probability that a single node updates to the majority
opinion. Then, conditional on $X_t$ we have
\begin{align}
Y_{t+1}&\sim\Bin(n,r(p_t)),\qquad
\Delta_{t+1}=\left|\frac n2-Y_{t+1}\right|.
\label{eq:recursion}
\end{align}

Fix $\gamma>0$ and set $h=C'_\gamma\cdot\sqrt{n\cdot\ln(n)/k}$, where $C'_\gamma$ is a
sufficiently large constant depending on $\gamma$. We first show that
the gap quickly reaches at least $h$. We then show that it grows by
a factor of $\Omega(\sqrt k)$ in each successful round until it reaches
$n/\sqrt k$ or the process exits.

In the first stage, we consider two consecutive rounds.
Let $0<d<h$ be an intermediate checkpoint for the gap. We want $d$
to be small enough that random fluctuations alone are likely to produce
a gap of at least $d$ in the first round, yet large enough that the
second round is likely to amplify such a gap beyond $h$. We choose $d$
after bounding the two failure probabilities.

We first estimate the conditional mean of $Y_{t+1}$ for both
stages. Suppose $d\le\Delta_t\le n/10$. Since $n/2-R=o(n)$, this range
covers every gap of at least $d$ before exit for large $n$.
Since $Q(1/2)=1/2$, \cref{claim:Q-derivative} and the monotonicity
of $Q$ give, for some constant $c'>0$,
\begin{align}
\frac12-Q(p_t)
&=\int_{p_t}^{1/2}Q'(p)\,dp
\ge c'\cdot\sqrt k\cdot Q(p_t)\frac{\Delta_t}{n}.
\label{eq:integral}
\end{align}
If $Q(p_t)\ge1/4$, the right-hand side of \eqref{eq:integral}
is at least $c'\cdot\sqrt k\,\Delta_t/(4n)$. Otherwise, $1/2-Q(p_t)>1/4$.

In this range, $p_t\in[2/5,1/2]$.
By the definition of $r$,
\begin{align*}
r(p_t)-Q(p_t)
&=(1-p_t)^k-p_t^k\le (3/5)^k.
\end{align*}
Since $k=\omega(\ln(n))$, we have $n\cdot(3/5)^k=o(1)$.
As $X_t$ is an integer, every positive gap is at least $1/2$, so we can
absorb this error into the preceding bounds. Thus there exists a constant $c>0$
depending only on $c'$ such that, for sufficiently large $n$,
\begin{align}
\frac n2-\E{Y_{t+1}\mid X_t}
&=n\cdot\bigl(1/2-r(p_t)\bigr)
\ge n\cdot\bigl(1/2-Q(p_t)-(3/5)^k\bigr)
\ge c\cdot\min\{\sqrt k\,\Delta_t,n\}.
\label{eq:one-step-growth}
\end{align}

\begin{claim}
\label{clm:small-gap}
For every current state with $\Delta_t<h$,
\begin{align*}
\pr{\Delta_{t+1}<h,\;\Delta_{t+2}<h\mid X_t}
&\le k^{-1/4}.
\end{align*}
\end{claim}

\begin{proof}
We use the gap identity \eqref{eq:recursion} and the mean bound
\eqref{eq:one-step-growth} from the proof of \cref{lemma:uppertours}.
We first bound the probability that the gap is smaller than $d$
after one round. By the gap identity, this happens precisely when
\begin{align*}
\frac n2-d<Y_{t+1}<\frac n2+d.
\end{align*}
This interval contains at most $2d+1$ integers. Since $d<h=o(\sqrt n)$,
each such integer $y$ satisfies $\min\{y,n-y\}\ge n/4$ for large $n$.
By \cref{lem:peak}, each has probability at most $C/\sqrt n$ for
some absolute constant $C$. Summing over these integers gives
\begin{align*}
\pr{\Delta_{t+1}<d\mid X_t}
&\le (2d+1)\frac{C}{\sqrt n}.
\end{align*}

Now condition on any state $X_{t+1}$ with $d\le\Delta_{t+1}<h$.
Since $h<n/\sqrt k<n/10$ for large $n$, the mean bound gives
\begin{align*}
\frac n2-\E{Y_{t+2}\mid X_{t+1}}
&\ge c\cdot\sqrt k\,d.
\end{align*}
For $\Delta_{t+2}<h$, we need $Y_{t+2}>n/2-h$. Thus, whenever
$c\cdot\sqrt k\,d>h$, $Y_{t+2}$ must exceed its conditional mean by at least
$c\cdot\sqrt k\,d-h$. Applying Hoeffding's inequality
(\cref{cor:hoeffding-binomial}) in this case and the trivial bound $1$
otherwise, we obtain
\begin{align*}
\pr{\Delta_{t+1}<h,\;\Delta_{t+2}<h\mid X_t}
&\le \frac{C\cdot(2d+1)}{\sqrt n}
+\exp\!\left(-\frac{2}{n}\cdot\max\{c\cdot\sqrt k\,d-h,0\}^2\right).
\end{align*}

The first term increases with $d$. To keep it small while
making the second term at most $k^{-1/2}$, we choose
\begin{align*}
d&=\frac1c\cdot\sqrt{\frac{n\cdot\ln(k)}{k}}.
\end{align*}
Indeed, since $h=o(\sqrt n)$, we have
$c\cdot\sqrt k\,d-h=\sqrt{n\cdot\ln(k)}-h\ge\frac12\cdot\sqrt{n\cdot\ln(k)}$ for large $n$.
Substituting gives
\begin{align*}
\pr{\Delta_{t+1}<h,\;\Delta_{t+2}<h\mid X_t}
&\le \frac{2C}{c}\cdot\sqrt{\frac{\ln(k)}{k}}
+\frac{C}{\sqrt n}+k^{-1/2}\le k^{-1/4}
\end{align*}
for sufficiently large $n$. Finally, this choice of $d$ is valid as it satisfies $d<h$.
\end{proof}

\begin{claim}
\label{clm:large-gap}
Let $c$ be the constant in the mean bound \eqref{eq:one-step-growth}
from the proof of \cref{lemma:uppertours}. For every current state
with $h\le\Delta_t\le n/2-R$,
\begin{align*}
\pr{\Delta_{t+1}\ge\frac{c}2\cdot\min\{\sqrt k\,\Delta_t,n\}\mid X_t}
&\ge1-n^{-(\gamma+2)}.
\end{align*}
\end{claim}

\begin{proof}
For the next gap to be smaller than half the bound in
\eqref{eq:one-step-growth} from the proof of \cref{lemma:uppertours},
$Y_{t+1}$ must exceed its mean by at least
$(c/2)\cdot\sqrt k\,h$, since $\sqrt k\,h<n$ for large $n$.
By Hoeffding's inequality (\cref{cor:hoeffding-binomial}), this has
probability at most
\begin{align*}
\exp\!\left(-\frac{c^2\cdot kh^2}{2n}\right)
&=n^{-c^2\cdot(C'_\gamma)^2/2}\le n^{-(\gamma+2)},
\end{align*}
where the last inequality follows by choosing $C'_\gamma$
sufficiently large.
\end{proof}

We now combine the two claims. By \cref{clm:small-gap}, whenever
$\Delta_t<h$, the conditional probability of staying below $h$ for both
of the next two rounds is at most $k^{-1/4}$. By repeated conditioning
over consecutive pairs of rounds, the probability that the gap stays
below $h$ for the first $2\cdot\lceil4\cdot(\gamma+2)\cdot\ln(n)/\ln(k)\rceil$ rounds
is at most
\begin{align*}
\left(k^{-1/4}\right)^{\lceil4\cdot(\gamma+2)\cdot\ln(n)/\ln(k)\rceil}
&\le n^{-(\gamma+2)}.
\end{align*}

Once the gap reaches at least $h$, \cref{clm:large-gap} gives a growth
factor of at least $(c/2)\cdot\sqrt k\ge k^{1/4}$ in each successful round
until the gap reaches $n/\sqrt k$ or the process exits.
Since $h\ge1$, this takes at most $\lceil4\cdot\ln(n)/\ln(k)\rceil$
successful steps, with each such step satisfying
$\Delta_{t+1}\ge\frac{c}2\cdot\min\{\sqrt k\,\Delta_t,n\}$.
A union bound over the first stage, these steps, and one additional step
if needed shows that the probability of taking longer than the stated
time to reach $X_t<R$ is at most
\begin{align*}
\left(2+\left\lceil4\frac{\ln(n)}{\ln(k)}\right\rceil\right)
n^{-(\gamma+2)}
&\le n^{-\gamma}
\end{align*}
for sufficiently large $n$, uniformly over all initial states in $\Ucal$.
Indeed, if the process has yet to exit when the gap reaches at least
$n/\sqrt k$, one more successful round gives a gap of at least
$cn/2>n/2-R$.

Thus, on the event that both stages succeed, the total number
of rounds is at most
\begin{align*}
2\cdot\left\lceil\frac{4\cdot(\gamma+2)\cdot\ln(n)}{\ln(k)}\right\rceil
+\left\lceil\frac{4\cdot\ln(n)}{\ln(k)}\right\rceil+1
&\le \bigl(8\cdot(\gamma+2)+8\bigr)\frac{\ln(n)}{\ln(k)}.
\end{align*}
Hence we may take $C_\gamma=8\cdot(\gamma+2)+8$, independently of $\varepsilon$.
\end{proof}

\lowertours*

\begin{proof}
Fix $x\in\Lcal$ and condition on $X_t=x$. Let $U_t$ count the
agents who sample only the current majority opinion. Then $n-U_t$ counts
those who sample the current minority opinion at least once. This binomial
count has mean $g(x)=n\cdot[1-(1-x/n)^k]$. 
By Bernoulli's inequality, $g(x) \le kx$, which is less than $n/4$, when $x \in \Lcal$. 
For the lower bound, we use $1-x/n\le e^{-x/n}$ and the second-order
Taylor bound for the exponential function to obtain
\begin{align*}
(1-x/n)^k
&\le e^{-kx/n}\le 1-\frac{kx}{n}+\frac12\cdot\left(\frac{kx}{n}\right)^2.
\end{align*}
Substituting into $g(x)$ and using $kx/n<1/4$ gives
\begin{align*}
\frac78\cdot kx
&\le kx\cdot\left(1-\frac{kx}{2n}\right)\le g(x)\le kx<\frac n4.
\end{align*}

By \cref{lem:mean-comparison} applied to $n-U_t$, we have
$|f(x)-g(x)|\le o(1)$. Hence, for sufficiently large $n$,
\begin{align*}
f(x)&\ge g(x)-o(1)\ge\frac78\cdot kx-o(1)\ge\frac34\cdot kx.
\end{align*}
The number of agents adopting each opinion is binomial.
Since $X_{t+1}$ is the minimum of these two counts, each has mean at
least $f(x)$. The count for the current minority opinion also has mean
at most $g(x)$, since only agents counted by $n-U_t$ can adopt it.
As $kx/2\le 2\cdot f(x)/3$, a Chernoff bound for each count and a union
bound over the two opinions give
\begin{align*}
\pr{X_{t+1}<kx/2\mid X_t=x}
&\le 2\cdot e^{-f(x)/18}\le 2\cdot e^{-kx/24}=n^{-\omega(1)},
\end{align*}
where the last equality follows since $kx\ge k=\omega(\ln(n))$.

Let $h=\lceil\ln(L)/\ln(k/2)\rceil$. If the process stays in
$\Lcal$ for $h$ rounds and each round multiplies the minority size by at
least $k/2$, then $X_h\ge(k/2)^hX_0\ge L$, a contradiction.
A union bound over these $h=O(\ln(n)/\ln(k))$ rounds gives
$\pr{\tau_L>h}\le n^{-\gamma}$ for every fixed $\gamma>0$ and
sufficiently large $n$.
\end{proof}

\nolowerupper*

\begin{proof}
Fix $\gamma>0$ and $X_0=x\in\Lcal$. Put
$h=\lceil\ln(L)/\ln(k/2)\rceil$. Since \cref{lemma:lowertours} holds
for every fixed positive exponent, we apply it with $\gamma+1$ in place
of $\gamma$. For sufficiently large $n$, this gives
\begin{align*}
\pr{\tau_L>h\mid X_0=x}
&\le n^{-(\gamma+1)}.
\end{align*}

Suppose $X_t=y\in\Lcal$. If $X_{t+1}\in\Ucal$, then at least
$R$ agents hold each opinion. In particular, at least $R$ agents must
adopt the current minority opinion in the next round. By the proof of
\cref{lemma:lowertours}, the number of agents adopting this opinion
is binomial with mean at most $ky<n/4$. Since $\ln(n)/k=o(1)$, we have
$R\ge2n/5$ for sufficiently large $n$. Thus this number must exceed its
mean by at least $2n/5-n/4=3n/20$.
By Hoeffding's inequality (\cref{cor:hoeffding-binomial}),
\begin{align*}
\pr{X_{t+1}\in\Ucal\mid X_t=y}
&\le \exp\!\left(-\frac{2\cdot(3n/20)^2}{n}\right)
=e^{-9n/200}.
\end{align*}

Every other exit lies in $\Ccal\cup\Hcalp$, including consensus.
A union bound over the first $h$ rounds gives
\begin{align*}
\pr{\tau_L\le h,\;X_{\tau_L}\in\Ccal\cup\Hcalp}
&\ge 1-\pr{\tau_L>h}
-\sum_{t=0}^{h-1}\pr{t<\tau_L,\;X_{t+1}\in\Ucal}\\
&\ge 1-n^{-(\gamma+1)}-h\cdot e^{-9n/200}
\ge 1-n^{-\gamma},
\end{align*}
where the last inequality follows since $h=O(\ln(n)/\ln(k))$
implies $h\cdot e^{-9n/200}\le n^{-(\gamma+1)}$ for sufficiently large $n$,
and $2n^{-(\gamma+1)}\le n^{-\gamma}$. The bound holds uniformly over
$x\in\Lcal$.
\end{proof}

\subsection[Detailed Proofs of Section~\getrefnumber{sec:transition-probabilties}]
  {Detailed Proofs of \cref{sec:transition-probabilties}}
\label{sec:contraction-proof}
In \cref{sec:one-step-transitions} we bound the one-step transition
probabilities from each region. The next four sections establish the
estimates used in the proof of \cref{prop:contraction}.
\begin{itemize}[leftmargin=*]
\item \cref{sec:entry-mass} bounds the mass reaching a state directly
from the core or through $\Ucal$ (\cref{lem:upper-entries-main-text}).
\item \cref{sec:lower-transport-proof} treats returns from $\Lcal$ to
the core in a fixed number of steps (\cref{lem:lower-transport}).
\item \cref{sec:lower-returns} combines these two bounds to estimate
the total mass returning through $\Lcal$ (\cref{lem:aux-contraction-main-text}).
\item \cref{sec:discarded-returns} bounds the probability that the
stopping rule discards a return (\cref{lem:discarded-returns}).
\end{itemize}

Throughout this subsection, $k=\Theta(\ln^{1+\varepsilon}(n))$ is odd,
$0<\varepsilon\le1$ is fixed, and $b>9$ is independent of $\varepsilon$.
We take $n$ sufficiently large in terms of $\varepsilon$, $b$ and the
window constant $A_\gamma$.

\subsubsection{One-step transition probabilities}
\label{sec:one-step-transitions}

For a fixed destination $y$, we sum the probabilities of reaching
$y$ in one step of $\widehat{\mathcal X}$ over all starting states
in a region $S$. For $S\in\{\Ccal,\Ucal,\Lcal\}$, write
\begin{align*}
\widehat P(S,y)&=\sum_{x\in S}\widehat P(x,y).
\end{align*}

\begin{lemma}[Transition probabilities from the core]\label{lem:core-transitions}
Fix $b>9$ and take $n$ sufficiently large. For every integer
$1\le y\le n/2$,
\begin{align*}
\widehat P(\Ccal,y)
&=\sum_{i\in\Ccal}\widehat P(i,y)
\le\frac{n}{ky}\cdot
\begin{cases}
1+C\dfrac yn+\dfrac{C}{\ln(\ln(n))}
 & \text{if } b/2\le y\le n/2,\\[6pt]
C\cdot e^{-cb} & \text{if } 1\le y<b/2.
\end{cases}
\end{align*}
The constants $C,c>0$ are independent of $b$, $y$ and $\varepsilon$.
\end{lemma}

\begin{lemma}[Transition probabilities from the upper region]
\label{lem:upper-transitions}
Fix $b>9$ and take $n$ sufficiently large. For every integer
$1\le y\le n/2$,
\begin{align*}
\widehat P(\Ucal,y)
&=\sum_{u\in\Ucal}\widehat P(u,y)
\le\frac{Cn}{y\cdot\sqrt{k\cdot\ln(n/y)}}\cdot
\begin{cases}
1 & \text{if } b/2\le y\le n/2,\\[3pt]
e^{-cb} & \text{if } 1\le y<b/2.
\end{cases}
\end{align*}
The constants $C,c>0$ are independent of $b$, $y$ and $\varepsilon$.
\end{lemma}

\begin{lemma}[One-step transition probabilities from the lower region]
\label{lem:lower-one-step}
Fix $0<\varepsilon\le1$ and let $k=\Theta(\ln^{1+\varepsilon}(n))$
be odd. There is a constant $C>0$ such that, for all sufficiently
large $n$ and every integer $k/2\le y\le n\cdot\ln(n)/k$,
\begin{align*}
\widehat P(\Lcal,y)=\sum_{x\in\Lcal}\widehat P(x,y)
&\le\frac1k\cdot\left(1+C\frac yn+C\frac{k}{\sqrt y}\right).
\end{align*}
\end{lemma}

All three proofs use the binomial sums in
Appendix~\ref{sec:auxiliary-binomial-estimates}. We check the index
ranges and the lower bound on the means once for all three regions.
Write $\theta(x)=(1-x/n)^k$ for $x\in\Lcal\cup\Ccal=[1,M]$,
$q_u=Q(u/n)$ for $u\in\Ucal$ and $b_y(q)=\pr{\Bin(n,q)=y}$.
By \cref{lem:good-state-bounds}, we have $M\le n/2$ and $R\ge 2n/5$ for large $n$.
Every $x\in\Lcal\cup\Ccal\cup\Ucal$ lies outside $\Hcalp$, so
$f(x)>b$ by the definition of $\Hcal$ in \eqref{eq:H-defn} of \cref{sec:proof}.
As in \cref{lem:mean-comparison}, write $\eta_n=n\delta_n$.
Applying that lemma to $U_t$ and $W_t$, respectively, gives
\begin{align*}
n\cdot\theta(x)&\ge f(x)-\eta_n\ge3b/4
 &&\text{for }x\in\Lcal\cup\Ccal,&
nq_u&\ge f(u)-\eta_n\ge3b/4
 &&\text{for }u\in\Ucal,
\end{align*}
since $\eta_n=o(1)$. By nonnegativity, we can therefore apply
\cref{lem:core-binomial-sums} to sums over $\Lcal$ and $\Ccal$ and
\cref{lem:upper-binomial-sums} to sums over $\Ucal$.

\begin{proof}[Proof of \cref{lem:core-transitions}]
Fix an integer $1\le y\le n/2$. We bound the sum
\begin{align*}
\widehat P(\Ccal,y)&=\sum_{i=L}^{M}\widehat P(i,y).
\end{align*}
For $i\in\Ccal$, put $\theta(i)=(1-i/n)^k$. Given $X_t=i$,
the count $U_t$ has distribution $\Bin(n,\theta(i))$. A surviving step
to $y$ requires $U_t=y$ or $U_t=n-y$. Applying
\cref{lem:core-binomial-sums} with constants $C'$ and $c$ to both outcomes and restricting the
sums to $\Ccal$ gives
\begin{align*}
\widehat P(\Ccal,y)
&\le\sum_{i=L}^{M}b_y(\theta(i))+\sum_{i=L}^{M}b_{n-y}(\theta(i))
\le
\begin{cases}
\dfrac{n}{ky}+\dfrac{n}{k\cdot(n-y)}+\dfrac{2C'}{\sqrt y}
  & \text{if } b/2\le y\le n/2,\\[6pt]
\dfrac{C'\cdot e^{-cb}n}{ky}+\dfrac{n}{k\cdot(n-y)}+\dfrac{C'}{\sqrt y}
  & \text{if } 1\le y<b/2.
\end{cases}
\end{align*}
For $b/2\le y\le n/2$, we have $y/(n-y)\le 2y/n$ and
$k\cdot\sqrt y/n\le k/\sqrt n=o(1/\ln(\ln(n)))$ since $k=O((\ln(n))^2)$.
Factoring out $n/(ky)$ in the first case gives
\begin{align*}
\widehat P(\Ccal,y)
&\le\frac{n}{ky}\cdot\left(1+\frac{y}{n-y}+\frac{2C'k\cdot\sqrt y}{n}\right)
\le\frac{n}{ky}\cdot\left(1+C\frac yn+\frac{C}{\ln(\ln(n))}\right).
\end{align*}
For $1\le y<b/2$, the last two terms in the second bound sum to
at most $2/k+C'$. Since $b$ is fixed,
$e^{-cb}n/(ky)\ge 2\cdot e^{-cb}n/(kb)\to\infty$ uniformly in this range.
Thus \cref{lem:core-transitions} holds with a constant
$C$ independent of $b$ and the same decay rate $c$.
\end{proof}

\begin{proof}[Proof of \cref{lem:upper-transitions}]
Fix an integer $1\le y\le n/2$. We bound the sum
$\widehat P(\Ucal,y)=\sum_{u\in\Ucal}\widehat P(u,y)$.
For $u\in\Ucal$, put $q_u=Q(u/n)$. Given $X_t=u$, the count
$W_t$ has distribution $\Bin(n,q_u)$.
A surviving step to $y$ requires $W_t=y$ or $W_t=n-y$.
Since $q_u\le1/2$ and $y\le n/2$, the second outcome is at most
as likely as the first. Hence
\begin{align*}
\widehat P(\Ucal,y)
&\le\sum_{u\in\Ucal}\bigl(b_y(q_u)+b_{n-y}(q_u)\bigr)
\le 2\cdot\sum_{u\in\Ucal}b_y(q_u).
\end{align*}
This proves \cref{lem:upper-transitions}
with the same decay rate $c$ and twice the prefactor of \cref{lem:upper-binomial-sums}.
\end{proof}

\begin{proof}[Proof of \cref{lem:lower-one-step}]
Fix an integer $k/2\le y\le n\cdot\ln(n)/k$. We bound the sum
$\widehat P(\Lcal,y)=\sum_{x\in\Lcal}\widehat P(x,y)$.
Put $\theta(x)=(1-x/n)^k$ for $1\le x\le M$. Given $X_t=x\in\Lcal$,
the count $U_t$ has distribution $\Bin(n,\theta(x))$. A surviving
step to $y$ requires $U_t=y$ or $U_t=n-y$, so
\begin{align*}
\widehat P(\Lcal,y)
&\le\sum_{x\in\Lcal}b_y(\theta(x))
+\sum_{x\in\Lcal}b_{n-y}(\theta(x)).
\end{align*}
For the first sum, Bernoulli's inequality and $x<n/(4k)$ give
$n\cdot\theta(x)\ge n-kx>3n/4$. Since $y\le n\cdot\ln(n)/k\le n/4$ for large $n$,
the outcome $U_t=y$ requires a deviation of at least $n/2$.
By \cref{claim:binomial-deviation},
\begin{align*}
\sum_{x\in\Lcal}b_y(\theta(x))
&\le 2n\cdot e^{-n/24}\le\frac1{\sqrt y}.
\end{align*}
For the second sum, we apply \cref{lem:core-binomial-sums} with
target $n-y$. Since $n-y\ge b/2$ and $\min\{n-y,y\}=y$,
\begin{align*}
\sum_{x\in\Lcal}b_{n-y}(\theta(x))
&\le\sum_{\substack{1\le x\le n/2\\ n\cdot\theta(x)\ge3b/4}}b_{n-y}(\theta(x))
\le\frac{n}{k\cdot(n-y)}+\frac{C'}{\sqrt y}.
\end{align*}
Combining the two bounds and using $n/(n-y)\le1+2y/n$ gives
\begin{align*}
\widehat P(\Lcal,y)
&\le\frac{n}{k\cdot(n-y)}+\frac{1+C'}{\sqrt y}
\le\frac1k\cdot\left(1+C\frac yn
+C\frac{k}{\sqrt y}\right),
\end{align*}
where $C=\max\{2,1+C'\}$ and $C'$ is the constant in
\cref{lem:core-binomial-sums}.
\end{proof}

\subsubsection[Entry mass from the core (Lemma~\getrefnumber{lem:upper-entries-main-text})]
  {Entry mass from the core (\cref{lem:upper-entries-main-text})}
\label{sec:entry-mass}

\entrymass*

Fix $z\in\Lcal\cup\Ccal$. The entry mass $\widehat P_w(\Ccal,z\mid\Ucal)$
counts direct steps to $z$ and paths with one or more intermediate
states, all in $\Ucal$. We first bound the contribution of the latter
paths without the weights $1/i$.
For each integer $h\ge1$ and destination $y$, we sum over all core
sources. For the target $z$, we also sum over all lengths. We write
\begin{align*}
\widehat P^h(\Ccal,y\mid\Ucal)&=\sum_{i\in\Ccal}\widehat P^h(i,y\mid\Ucal),&
\widehat P(\Ccal,z\mid\Ucal)&=\sum_{h=1}^\infty\widehat P^h(\Ccal,z\mid\Ucal).
\end{align*}
The term with $h=1$ is $\widehat P(\Ccal,z)$. For the other terms,
we sum over the last upper state $u\in\Ucal$ and the number $r\ge0$
of steps within $\Ucal$. This gives
\begin{align}
\widehat P(\Ccal,z\mid\Ucal)-\widehat P(\Ccal,z)
&=\sum_{r=0}^{\infty}\sum_{u\in\Ucal}
\widehat P^{r+1}(\Ccal,u\mid\Ucal)\cdot\widehat P(u,z).
\label{eq:last-upper-state}
\end{align}

\begin{lemma}[Contribution of visits to the upper region]\label{lem:upper-entries}
Fix $b>9$ and $0<\varepsilon\le1$. For sufficiently large $n$
and every $z\in\Lcal\cup\Ccal$, the contribution of paths that
visit $\Ucal$ satisfies
\begin{align*}
\widehat P(\Ccal,z\mid\Ucal)-\widehat P(\Ccal,z)
&\le\frac{Cn}{kz\cdot\sqrt{k\cdot\ln(n/z)}}\cdot
\begin{cases}
1 & \text{if } b/2\le z\le M,\\[3pt]
e^{-cb} & \text{if } 1\le z<b/2.
\end{cases}
\end{align*}
The constants $C,c>0$ are independent of $b$, $z$
and $\varepsilon$.
\end{lemma}

\begin{proof}
Fix $z\in\Lcal\cup\Ccal$. Expanding the sum over core sources in
\eqref{eq:last-upper-state} gives
\begin{align*}
\widehat P(\Ccal,z\mid\Ucal)-\widehat P(\Ccal,z)
&=\sum_{r=0}^{\infty}\sum_{u\in\Ucal}
\left(\sum_{i=L}^{M}\widehat P^{r+1}(i,u\mid\Ucal)\right)\cdot
\widehat P(u,z).
\end{align*}
Each path takes one step into $\Ucal$, then $r\ge0$ steps within
$\Ucal$, and finally one step to $z$. Choose $C'$ large enough for both
\cref{lem:core-transitions,lem:upper-transitions} and let $c$ be the decay
rate in \cref{lem:upper-transitions}. We use the following three
one-step bounds, with a common constant $C''$ in (i) and (ii).
\begin{enumerate}[label=\textup{(\roman*)},leftmargin=*]
\item For the first step, fix $u\in\Ucal$. Using $2n/5\le u\le n/2$
in \cref{lem:core-transitions} gives
\begin{align*}
\widehat P(\Ccal,u)&=\sum_{i=L}^{M}\widehat P(i,u)
\le\frac{n}{ku}\cdot\left(1+C'\frac un+\frac{C'}{\ln(\ln(n))}\right)
\le\frac{C''}{k}.
\end{align*}
\item For a step within $\Ucal$, fix $v\in\Ucal$.
Since $v\ge 2n/5$ and $\ln(n/v)\ge\ln(2)$,
\cref{lem:upper-transitions} gives
\begin{align*}
\widehat P(\Ucal,v)&=\sum_{u\in\Ucal}\widehat P(u,v)
\le\frac{C'n}{v\cdot\sqrt{k\cdot\ln(n/v)}}
\le\frac{C''}{\sqrt k}\le\frac12.
\end{align*}
\item For the last step, we apply \cref{lem:upper-transitions}
with $y=z$. This step supplies the factor $e^{-cb}$ when $z<b/2$.
\begin{align*}
\widehat P(\Ucal,z)&=\sum_{u\in\Ucal}\widehat P(u,z)
\le\frac{C' n}{z\cdot\sqrt{k\cdot\ln(n/z)}}\cdot
\begin{cases}
1 & \text{if } b/2\le z\le M,\\[3pt]
e^{-cb} & \text{if } 1\le z<b/2.
\end{cases}
\end{align*}
\end{enumerate}

For $r\ge0$, let $a_r=\max_{u\in\Ucal}\widehat P^{r+1}(\Ccal,u\mid\Ucal)$.
By (i), $a_0\le C''/k$. For each $v\in\Ucal$, summing over the
preceding upper state and using (ii) gives
\begin{align*}
\widehat P^{r+2}(\Ccal,v\mid\Ucal)
&=\sum_{u\in\Ucal}\widehat P^{r+1}(\Ccal,u\mid\Ucal)\cdot\widehat P(u,v)
\le a_r\cdot\widehat P(\Ucal,v)\le\frac{a_r}{2}.
\end{align*}
Thus $a_{r+1}\le a_r/2$ and $a_r\le(C''/k)2^{-r}$.
Substituting this bound into \eqref{eq:last-upper-state}, the decomposition
by the last upper state just before \cref{lem:upper-entries}, and summing
the geometric series gives
\begin{align}
\widehat P(\Ccal,z\mid\Ucal)-\widehat P(\Ccal,z)
&\le\sum_{r=0}^{\infty}a_r\cdot\sum_{u\in\Ucal}\widehat P(u,z)
\le\frac{C''}{k}\cdot\widehat P(\Ucal,z)\cdot\sum_{r=0}^{\infty}2^{-r}
=\frac{2C''}{k}\cdot\widehat P(\Ucal,z).
\label{eq:upper-visit-bound}
\end{align}
Applying (iii) in \eqref{eq:upper-visit-bound} proves
\cref{lem:upper-entries} with $C=2C'C''$ and the same $c$.
\end{proof}

We now apply the weights $1/i$. For direct steps we use the lower
bound on $i$ from \cref{lem:core-source-range}. For paths through
$\Ucal$ we use $1/i\le 1/L$ and \cref{lem:upper-entries}.

\begin{proof}[Proof of \cref{lem:upper-entries-main-text}]
Fix $z\in\Lcal\cup\Ccal$. Write $\widehat P_w(\Ccal,z)$ for the
mass reaching $z$ in one step. Separating direct steps from paths
that visit $\Ucal$ gives
\begin{align*}
\widehat P_w(\Ccal,z\mid\Ucal)
&=\sum_{i=L}^{M}\frac1i\cdot\sum_{h=1}^{\infty}\widehat P^h(i,z\mid\Ucal)
=\widehat P_w(\Ccal,z)
+\sum_{i=L}^{M}\frac1i\cdot\sum_{h=2}^{\infty}\widehat P^h(i,z\mid\Ucal).
\end{align*}

For $z<b/2$, let $c$ be the smaller of the two decay rates in
\cref{lem:core-transitions,lem:upper-entries}.

For a direct step to $z$, only sources $i\in\Ccal$ with
$\widehat P(i,z)>0$ contribute. For each such $i$, we take
reciprocals of the lower bounds in \cref{lem:core-source-range} and use
$(1-x)^{-1}\le 1+2x$ for $0\le x\le1/2$ to obtain
\begin{align*}
\frac1i&\le\frac kn\cdot
\begin{cases}
\displaystyle\frac{1+2/\ln(\ln(n))}{\ln(n/z)}
  & \text{if } k^2<z\le M,\\[6pt]
\displaystyle\frac{2}{\ln(n)}
  & \text{if } 1\le z\le k^2.
\end{cases}
\end{align*}
For $z\le k^2$ the weight bound is the same on both sides of $b/2$,
but \cref{lem:core-transitions} gives
the extra factor $e^{-cb}$ when $z<b/2$. Since $z/n\le \ln(n)/k=o(1/\ln(\ln(n)))$,
summing over the core sources using this estimate gives
the following bound for some constant $C'$ independent of $b$.
\begin{align*}
\widehat P_w(\Ccal,z)
&=\sum_{i=L}^{M}\frac{\widehat P(i,z)}i
\le \frac{1}{z}\cdot
\begin{cases}
\dfrac{1+C'/\ln(\ln(n))}{\ln(n/z)}
  & \text{if } k^2<z\le M,\\[5pt]
\dfrac{C'}{\ln(n)}
  & \text{if } b/2\le z\le k^2,\\[5pt]
\dfrac{C'\cdot e^{-cb}}{\ln(n)}
  & \text{if } 1\le z<b/2.
\end{cases}
\end{align*}

For paths that visit $\Ucal$, every source has weight
$1/i\le1/L\le4k/n$. Applying \cref{lem:upper-entries} with prefactor $C''$ gives
\begin{align}
\sum_{i=L}^{M}\frac1i\cdot\sum_{h=2}^{\infty}\widehat P^h(i,z\mid\Ucal)
&\le\frac{4k}{n}\cdot
 \left(\widehat P(\Ccal,z\mid\Ucal)-\widehat P(\Ccal,z)\right)\notag\\
&\le\frac{4C''}{z\cdot\ln(n/z)}\cdot
 \sqrt{\frac{\ln(n/z)}{k}}
\begin{cases}
1 & \text{if } b/2\le z\le M,\\[3pt]
e^{-cb} & \text{if } 1\le z<b/2.
\end{cases}
\label{eq:weighted-upper-visits}
\end{align}
Uniformly in $z$, we have
$\sqrt{\ln(n/z)/k}\le\sqrt{\ln(n)/k}=o(1/\ln(\ln(n)))$
for every fixed $\varepsilon>0$.

For $k^2<z\le M$, adding the two contributions gives
\begin{align*}
\widehat P_w(\Ccal,z\mid\Ucal)
&\le\frac{1}{z\cdot\ln(n/z)}\cdot
\left(1+\frac{C'}{\ln(\ln(n))}
+4C''\cdot\sqrt{\frac{\ln(n/z)}{k}}\right)
\le\frac{1+C/\ln(\ln(n))}{z\cdot\ln(n/z)}.
\end{align*}
For $1\le z\le k^2$, we have $\ln(n/z)\ge\ln(n)-2\cdot\ln(k)\ge(\ln(n))/2$
for large $n$. Using this in \eqref{eq:weighted-upper-visits} and
adding the direct contribution gives
\begin{align*}
\widehat P_w(\Ccal,z\mid\Ucal)
&\le\frac{C'+8C''}{z\cdot\ln(n)}\cdot
\begin{cases}
1 & \text{if } b/2\le z\le k^2,\\[3pt]
e^{-cb} & \text{if } 1\le z<b/2.
\end{cases}
\end{align*}
Thus $C=C'+8C''$ works in all three
ranges, independently of $b$, $z$ and $\varepsilon$.
\end{proof}

\subsubsection[Transitions through the lower region (Lemma~\getrefnumber{lem:lower-transport})]
  {Transitions through the lower region (\cref{lem:lower-transport})}
\label{sec:lower-transport-proof}

\lowertransport*

\begin{proof}[Proof of \cref{lem:lower-transport}]
Fix an integer $h\ge1$, a target $j\in\Ccal$ and a threshold $s\ge1$.
Let $\Lcal_h(j)$ be the set of lower states from which
$\widehat{\mathcal X}$ can reach $j$ in exactly $h$ steps with every
intermediate state in $\Lcal$. Thus
\begin{align*}
\Lcal_h(j)&=\{z\in\Lcal:\widehat P^h(z,j\mid\Lcal)>0\}.
\end{align*}
We bound the sum
\begin{align*}
\sum_{\substack{z\in\Lcal\\z\ge s}}\widehat P^h(z,j\mid\Lcal)
&=\sum_{\substack{z\in\Lcal_h(j)\\z\ge s}}\widehat P^h(z,j\mid\Lcal).
\end{align*}
By \cref{lem:lower-path-growth}, this sum vanishes for
$h>2\cdot\log_k(n)$. For each contributing path $x_0=z,\ldots,x_h=j$
and each integer $1\le r\le h$, we combine
\cref{lem:lower-path-growth}
with $z\ge s$ to obtain
\begin{align*}
s\cdot(k/2)^r\le z\cdot(k/2)^r&\le x_r\le j\cdot(2/k)^{h-r}.
\end{align*}
We sum the path probabilities successively over $x_0,\ldots,x_{h-1}$
in $\Lcal$, subject to $x_0\ge s$ and the bounds above.
For $1\le r\le h$, the sum
of $\widehat P(x_{r-1},x_r)$ over admissible $x_{r-1}$ is at most
$\widehat P(\Lcal,x_r)$. Since $k/2\le x_r\le M$, we can apply
\cref{lem:lower-one-step} with $y=x_r$ and denote its constant by $C'$. We use $x_r\le j\cdot(2/k)^{h-r}$
to bound $x_r/n$ and $x_r\ge s\cdot(k/2)^r$ to bound $1/\sqrt{x_r}$.
Multiplying the resulting bounds over all $h$ steps gives
\begin{align}
\sum_{\substack{z\in\Lcal\\z\ge s}}\widehat P^h(z,j\mid\Lcal)
&\le\frac1{k^h}\cdot\prod_{r=1}^h
\left(1+\frac{C'j}{n}\cdot(2/k)^{h-r}
+\frac{C'k}{\sqrt{s\cdot(k/2)^r}}\right).
\label{eq:lower-transport-product}
\end{align}
If any intermediate interval contains no lower state, the left-hand
side is zero.

Summing the geometric series over $1\le r\le h$ and
$2\le t\le h$, respectively, gives
\begin{align*}
\sum_{r=1}^h\frac{C'j}{n}\cdot(2/k)^{h-r}
&\le\frac{C'j/n}{1-2/k}=O(j/n),&
\sum_{t=2}^h\frac{C'k}{\sqrt{s\cdot(k/2)^t}}
&\le\frac{2C'/\sqrt s}{1-\sqrt{2/k}}=O(1/\sqrt s).
\end{align*}
The second sum is empty when $h=1$.

For $u,v\ge0$, we have $1+u+v\le(1+v)\cdot e^u$. We apply this inequality
to the first factor in \eqref{eq:lower-transport-product} with
$v=C'\cdot\sqrt{2k/s}$ and use $1+u\le e^u$ for the remaining factors.
For a suitable constant $C''$, the sum over $z\in\Lcal$ with $z\ge s$ satisfies
\begin{align*}
\sum_{\substack{z\in\Lcal\\z\ge s}}\widehat P^h(z,j\mid\Lcal)
&\le\frac1{k^h}\cdot\left(1+C''\cdot\sqrt{\frac{k}{s}}\right)\cdot
\exp\!\left(C''\frac jn+\frac{C''}{\sqrt s}\right)
\le\frac1{k^h}\cdot\left(1+C\frac jn+C\cdot\sqrt{\frac{k}{s}}\right).
\end{align*}
For the last inequality, the exponent $u=C''j/n+C''/\sqrt s$ is
uniformly bounded because $j\le M=o(n)$ and $s\ge1$. Hence
$e^u-1=O(u)$ and $e^u\cdot\sqrt{k/s}=O(\sqrt{k/s})$.
Since $1/\sqrt s\le\sqrt{k/s}$, the two errors together are
$O(j/n+\sqrt{k/s})$, uniformly in $h$.
\end{proof}

\subsubsection[Returns through the lower region (Lemma~\getrefnumber{lem:aux-contraction-main-text})]
  {Returns through the lower region (\cref{lem:aux-contraction-main-text})}
\label{sec:lower-returns}

\lowerreturns*

\begin{proof}[Proof of \cref{lem:aux-contraction-main-text}]
Fix $b>9$ and $j\in\Ccal$. We combine the
entry bound of \cref{lem:upper-entries-main-text} with the $h$-step
bound of \cref{lem:lower-transport}.
Choose $C'$ large enough for both bounds and let $c$ be the
decay rate in \cref{lem:upper-entries-main-text}.
For each integer $h\ge1$, only entries
$z\in\Lcal_h(j)$ contribute to the sum. By \cref{lem:lower-path-growth},
this set is empty for $h>2\cdot\log_k(n)$. To bound $1/z$
for the remaining entries, put $q_h=j/(9k^h)$ for each $h\ge1$.

By \cref{lem:lower-path-growth}, every $z\in\Lcal_h(j)$
satisfies $z\ge\max\{1,q_h\}$. Hence
\begin{align}
\frac{1}{k^h z}
&\le\frac1{k^h}\cdot\min\left\{1,\frac1{q_h}\right\}
=\min\left\{\frac1{k^h},\frac9j\right\}
=\frac9j\cdot\min\{1,q_h\}.
\label{eq:entry-length-factor}
\end{align}
We partition $\Lcal_h(j)$ according to the three ranges in
\cref{lem:upper-entries-main-text}.
\begin{itemize}[leftmargin=*]
\item \textbf{\boldmath Case 1 ($z>k^2$).}
For these entries, \cref{lem:lower-path-growth} gives
$j\le z\cdot(k+1)^h$ and hence $1/z\le(k+1)^h/j$.
The lower bound on $j$ in \cref{lem:lower-path-growth} gives
$\ln(n/z)\ge\ln(j/z)\ge h\cdot\ln(k/2)$.
For each integer $1\le h\le2\cdot\log_k(n)$ and every
$z\in\Lcal_h(j)$ with $z>k^2$, we apply these bounds separately to obtain
\begin{align}
\widehat P_w(\Ccal,z\mid\Ucal)
&\le \left(1+\frac{C'}{\ln(\ln(n))}\right)\frac1z\cdot\frac1{\ln(n/z)}
&&\text{by \cref{lem:upper-entries-main-text}} \notag\\
&\le \left(1+\frac{C'}{\ln(\ln(n))}\right)\frac{(k+1)^h}{j}\cdot\frac1{\ln(n/z)}
&&\text{since }j\le z\cdot(k+1)^h \notag\\
&\le \left(1+\frac{C'}{\ln(\ln(n))}\right)\frac{(k+1)^h}{j}\cdot\frac1{h\cdot\ln(k/2)}
&&\text{by \cref{lem:lower-path-growth} and }j<n \notag\\
&=\frac{(1+C'/\ln(\ln(n)))\cdot(k+1)^h}{jh\cdot\ln(k/2)}.
\label{eq:entry-weight-by-length}
\end{align}
For every $j\in\Ccal$ and
every integer $1\le h\le 2\cdot\log_k(n)$,
\begin{align*}
\frac jn+\frac1{\sqrt k}+\frac hk
&\le \frac Mn+\frac1{\sqrt k}+\frac{2\cdot\log_k(n)}{k}
=O\bigl((\ln(n))^{-\varepsilon}\bigr).
\end{align*}
Here we used $M\le n\cdot\ln(n)/k$, $k=\Theta(\ln^{1+\varepsilon}(n))$
and $0<\varepsilon\le1$. In particular, $e^{h/k}=1+O(h/k)$
uniformly in $h$. For each such $j$ and $h$, summing over
$z\in\Lcal_h(j)$ with $z>k^2$ gives
the following bound for some constant $C''$ independent of $b$ and $\varepsilon$.
\begin{align}
&\sum_{\substack{z\in\Lcal_h(j)\\z>k^2}}
\widehat P_w(\Ccal,z\mid\Ucal)\cdot\widehat P^h(z,j\mid\Lcal) \notag\\
&\quad\le\frac{(1+C'/\ln(\ln(n)))\cdot(k+1)^h}{jh\cdot\ln(k/2)}\cdot
\sum_{\substack{z\in\Lcal_h(j)\\z>k^2}}\widehat P^h(z,j\mid\Lcal)
&&\text{by \eqref{eq:entry-weight-by-length}} \notag\\
&\quad\le\frac{(1+C'/\ln(\ln(n)))\cdot(k+1)^h}{jh\cdot\ln(k/2)}\cdot
\sum_{\substack{z\in\Lcal\\z\ge k^2}}\widehat P^h(z,j\mid\Lcal)
&&\text{by nonnegativity} \notag\\
&\quad\le\frac{(1+C'/\ln(\ln(n)))\cdot(k+1)^h}{jh\cdot\ln(k/2)}
\cdot\frac1{k^h}\cdot\left(1+C'\frac jn+\frac{C'}{\sqrt k}\right)
&&\text{by \cref{lem:lower-transport} with $s=k^2$} \notag\\
&\quad=\frac{1+C'/\ln(\ln(n))}{jh\cdot\ln(k/2)}\cdot
\left(1+\frac1k\right)^h\cdot\left(1+C'\frac jn+\frac{C'}{\sqrt k}\right)
&&\text{since }\frac{k+1}{k}=1+\frac1k \notag\\
&\quad\le\frac{1+C'/\ln(\ln(n))}{jh\cdot\ln(k/2)}\cdot
e^{h/k}\cdot\left(1+C'\frac jn+\frac{C'}{\sqrt k}\right)
&&\text{since }1+1/k\le e^{1/k} \notag\\
&\quad=\frac{1+C'/\ln(\ln(n))}{jh\cdot\ln(k/2)}\cdot
\left(1+O\bigl((\ln(n))^{-\varepsilon}\bigr)\right)
&&\text{by the uniform bound above} \notag\\
&\quad\le\frac{1+C''/\ln(\ln(n))}{jh\cdot\ln(k/2)}
&&\text{since }(\ln(n))^\varepsilon\ge\ln(\ln(n)). \label{eq:inbound}
\end{align}
For integers $m\ge1$, we have $\sum_{h=1}^m 1/h\le1+\ln(m)$.
Summing over $h\ge1$ and $z\in\Lcal_h(j)$ with $z>k^2$ gives
\begin{align}
&\sum_{h\ge1}\sum_{\substack{z\in\Lcal_h(j)\\z>k^2}}
\widehat P_w(\Ccal,z\mid\Ucal)\cdot\widehat P^h(z,j\mid\Lcal) \notag\\
&\quad=\sum_{h=1}^{\lfloor 2\cdot\log_k(n)\rfloor}
\sum_{\substack{z\in\Lcal_h(j)\\z>k^2}}
\widehat P_w(\Ccal,z\mid\Ucal)\cdot\widehat P^h(z,j\mid\Lcal)
&&\text{by \cref{lem:lower-path-growth}} \notag\\
&\quad\le\sum_{h=1}^{\lfloor 2\cdot\log_k(n)\rfloor}
\frac{1+C''/\ln(\ln(n))}{jh\cdot\ln(k/2)}
&&\text{by \eqref{eq:inbound}} \notag\\
&\quad=\frac{1+C''/\ln(\ln(n))}{j\cdot\ln(k/2)}\cdot
\sum_{h=1}^{\lfloor 2\cdot\log_k(n)\rfloor}\frac1h
&&\text{since }C''\text{ is independent of }h \notag\\
&\quad\le\frac{1+C''/\ln(\ln(n))}j\cdot
\frac{1+\ln(2\cdot\log_k(n))}{\ln(k/2)}
&&\text{by the harmonic sum bound} \notag\\
&\quad=\frac{1+C''/\ln(\ln(n))}j\cdot
\frac{1+\ln(2)+\ln(\ln(n))-\ln(\ln(k))}{\ln(k)-\ln(2)}
&&\text{since }\log_k(n)=\frac{\ln(n)}{\ln(k)} \notag\\
&\quad=\frac1j\cdot
\frac{\ln(\ln(n))-\ln(\ln(\ln(n)))+O(1)}{(1+\varepsilon)\cdot\ln(\ln(n))+O(1)}
&&\text{since }k=\Theta(\ln^{1+\varepsilon}(n)) \notag\\
&\quad=\frac1{j\cdot(1+\varepsilon)}\cdot
\left(1-\frac{\ln(\ln(\ln(n)))}{\ln(\ln(n))}
+O\!\left(\frac1{\ln(\ln(n))}\right)\right)
&&\text{dividing by }\ln(\ln(n)) \notag\\
&\quad\le\frac1{j\cdot(1+\varepsilon)}
&&\text{since }\ln(\ln(\ln(n)))\to\infty. \label{eq:large-entry-total}
\end{align}

\item \textbf{\boldmath Case 2 ($b/2\le z\le k^2$).}
For $h\ge1$, summing over these $z\in\Lcal_h(j)$ gives
\begin{align}
&\sum_{\substack{z\in\Lcal_h(j)\\b/2\le z\le k^2}}
\widehat P_w(\Ccal,z\mid\Ucal)\cdot\widehat P^h(z,j\mid\Lcal)
\le\frac{C'}{\ln(n)}\cdot
\sum_{\substack{z\in\Lcal_h(j)\\b/2\le z\le k^2}}
\frac1z\cdot\widehat P^h(z,j\mid\Lcal)
&&\text{by \cref{lem:upper-entries-main-text}} \notag\\
&\quad\le\frac{9C'k^h}{j\cdot\ln(n)}\cdot\min\{1,q_h\}\cdot
\sum_{\substack{z\in\Lcal_h(j)\\b/2\le z\le k^2}}
\widehat P^h(z,j\mid\Lcal)
&&\text{by \eqref{eq:entry-length-factor}} \notag\\
&\quad\le\frac{9C'k^h}{j\cdot\ln(n)}\cdot\min\{1,q_h\}\cdot
\sum_{\substack{z\in\Lcal\\z\ge b/2}}\widehat P^h(z,j\mid\Lcal)
&&\text{by nonnegativity} \notag\\
&\quad\le\frac{9C'k^h}{j\cdot\ln(n)}\cdot\min\{1,q_h\}
\cdot\frac1{k^h}\cdot\left(1+C'\frac jn+C'\cdot\sqrt{\frac{2k}{b}}\right)
&&\text{by \cref{lem:lower-transport} with $s=b/2$} \notag\\
&\quad=\frac{9C'}{j\cdot\ln(n)}\cdot
\left(1+C'\frac jn+C'\cdot\sqrt{\frac{2k}{b}}\right)\cdot\min\{1,q_h\}
&&\text{cancelling }k^h \notag\\
&\quad\le\frac{C''\cdot\sqrt{k}}{j\cdot\sqrt b\cdot\ln(n)}\cdot\min\{1,q_h\}
&&\text{since }j\le n\text{ and }b\le k.
\label{eq:medium-entry-by-length}
\end{align}

\item \textbf{\boldmath Case 3 ($1\le z<b/2$).}
For $h\ge1$, summing over these $z\in\Lcal_h(j)$ gives
\begin{align}
&\sum_{\substack{z\in\Lcal_h(j)\\1\le z<b/2}}
\widehat P_w(\Ccal,z\mid\Ucal)\cdot\widehat P^h(z,j\mid\Lcal)
\le\frac{C'\cdot e^{-cb}}{\ln(n)}\cdot
\sum_{\substack{z\in\Lcal_h(j)\\1\le z<b/2}}
\frac1z\cdot\widehat P^h(z,j\mid\Lcal)
&&\text{by \cref{lem:upper-entries-main-text}} \notag\\
&\quad\le\frac{9C'\cdot e^{-cb}k^h}{j\cdot\ln(n)}\cdot\min\{1,q_h\}\cdot
\sum_{\substack{z\in\Lcal_h(j)\\1\le z<b/2}}
\widehat P^h(z,j\mid\Lcal)
&&\text{by \eqref{eq:entry-length-factor}} \notag\\
&\quad\le\frac{9C'\cdot e^{-cb}k^h}{j\cdot\ln(n)}\cdot\min\{1,q_h\}\cdot
\sum_{z\in\Lcal}\widehat P^h(z,j\mid\Lcal)
&&\text{by nonnegativity} \notag\\
&\quad\le\frac{9C'\cdot e^{-cb}k^h}{j\cdot\ln(n)}\cdot\min\{1,q_h\}
\cdot\frac1{k^h}\cdot\left(1+C'\frac jn+C'\cdot\sqrt{k}\right)
&&\text{by \cref{lem:lower-transport} with $s=1$} \notag\\
&\quad=\frac{9C'\cdot e^{-cb}}{j\cdot\ln(n)}\cdot
\left(1+C'\frac jn+C'\cdot\sqrt{k}\right)\cdot\min\{1,q_h\}
&&\text{cancelling }k^h \notag\\
&\quad\le\frac{C''\cdot e^{-cb}\cdot\sqrt{k}}{j\cdot\ln(n)}\cdot\min\{1,q_h\}
&&\text{since }j\le n\text{ and }k\ge1.
\label{eq:tiny-entry-by-length}
\end{align}
\end{itemize}

For fixed $b$, we have $k\ge b$ for all sufficiently large $n$.
Thus the factors in parentheses in \eqref{eq:medium-entry-by-length}
and \eqref{eq:tiny-entry-by-length} are at most
$(1+C'+C'\cdot\sqrt2)\cdot\sqrt{k/b}$ and $(1+2C')\cdot\sqrt k$, respectively.
We can therefore enlarge $C''$ from Case 1, independently of $b$
and $\varepsilon$, so that both bounds hold.

In Cases 2 and 3, only lengths with
$q_h\le k^2$ contribute, since $q_h\le z\le k^2$.
As $q_{h+1}=q_h/k$, at most three lengths satisfy $1\le q_h\le k^2$.
Once $q_h<1$, the factors $\min\{1,q_h\}$ form a geometric series
with first term less than $1$ and ratio $1/k\le1/2$.
Thus the terms with $q_h\ge1$ contribute at most $3$ and the tail at most $2$.

Set $C=5C''$. Summing over integers $h\ge1$ and
lower entries $z\in\Lcal$ gives
\begin{align*}
&\sum_{h\ge1}\sum_{z\in\Lcal}
\widehat P_w(\Ccal,z\mid\Ucal)\cdot\widehat P^h(z,j\mid\Lcal) \notag\\
&\quad=\sum_{h\ge1}\sum_{z\in\Lcal_h(j)}
\widehat P_w(\Ccal,z\mid\Ucal)\cdot\widehat P^h(z,j\mid\Lcal)
&&\text{by the definition of }\Lcal_h(j) \notag\\
&\quad\le\frac1{j\cdot(1+\varepsilon)}
+\left(\frac{C''\cdot\sqrt{k}}{j\cdot\sqrt b\cdot\ln(n)}
+\frac{C''\cdot e^{-cb}\cdot\sqrt{k}}{j\cdot\ln(n)}\right)\cdot
\sum_{\substack{h\ge1\\q_h\le k^2}}\min\{1,q_h\}
&&\text{by \eqref{eq:large-entry-total}, \eqref{eq:medium-entry-by-length} and \eqref{eq:tiny-entry-by-length}} \notag\\
&\quad\le\frac1{j\cdot(1+\varepsilon)}
+\frac{C''\cdot\sqrt{k}}{j\cdot\ln(n)}\cdot\left(\frac1{\sqrt b}+e^{-cb}\right)\cdot
\left(3+\frac1{1-1/k}\right)
&&\text{by the geometric series bound} \notag\\
&\quad\le\frac1j\cdot\left(\frac1{1+\varepsilon}
+C\frac{\sqrt k}{\ln(n)}\cdot\left(\frac1{\sqrt b}+e^{-cb}\right)\right)
&&\text{since }3+\frac1{1-1/k}\le5.
\end{align*}

Let $\beta$ be the upper sample-size multiplier in \cref{thm:main}.
Choose $b>9$ so large that
$C\cdot\sqrt\beta\cdot(b^{-1/2}+e^{-cb})\le1/8$.
For $\varepsilon=1$, we have $\sqrt k/\ln(n)\le\sqrt\beta$.
For each fixed $0<\varepsilon<1$, the ratio
$\sqrt k/\ln(n)\le\sqrt\beta\cdot(\ln(n))^{-(1-\varepsilon)/2}$
tends to zero. Thus in both cases $\sqrt k/\ln(n)\le\sqrt\beta\,\varepsilon$
for sufficiently large $n$. In the first bound of \cref{lem:aux-contraction-main-text},
the error inside the parentheses is at most
$\varepsilon/8\le\varepsilon/[4\cdot(1+\varepsilon)]$.
Consequently, the mass returning through $\Lcal$ is at most
\begin{align*}
\frac1j\cdot\left(\frac1{1+\varepsilon}
+\frac{\varepsilon}{4\cdot(1+\varepsilon)}\right)
&=\frac{1+\varepsilon/4}{1+\varepsilon}\cdot\frac1j.\qedhere
\end{align*}
\end{proof}

\subsubsection[Effect of the stopping rule on return probabilities (Lemma~\getrefnumber{lem:discarded-returns})]
  {Effect of the stopping rule on return probabilities (\cref{lem:discarded-returns})}
\label{sec:discarded-returns}

\discardedreturns*

\begin{proof}[Proof of \cref{lem:discarded-returns}]
Fix $i\in\Ccal$ and $j\in\Ccal\cup\Hcalp$. Start both processes at
$i$ and use the same samples until $\widehat{\mathcal X}$ reaches
$\dagger$. Let $c(i)$ be the number of rounds until the next visit
of $\mathcal X$ to $\Ccal\cup\Hcalp$. Since the processes agree until
an artificial stop and $\dagger$ is absorbing,
\begin{align*}
K(i,j)-\widehat K(i,j)
&=\pr{c(i)<\infty,\ X_{c(i)}=j,\ \widehat X_{c(i)}=\dagger}
\ge 0.
\end{align*}
Set $\gamma'=\gamma+3$ and
$d=\lceil C_{\gamma'}\cdot\ln(n)/\ln(k)\rceil$, where $C_{\gamma'}$ is the constant
in \cref{prop:return-duration}.
If $c(i)\le d$, a discarded return requires an artificial stop in
the first $d$ rounds. Before each update, conditional on no earlier
stop or return, the current state is positive. A union bound and
\cref{prop:return-duration} therefore give
\begin{align*}
K(i,j)-\widehat K(i,j)
&\le \pr{c(i)>d}
 +d\cdot\max_{1\le x\le\lfloor n/2\rfloor}
 \pr{\widehat X_{t+1}=\dagger\mid\widehat X_t=x}\\
&\le n^{-\gamma'}
 +d\cdot\max_{1\le x\le\lfloor n/2\rfloor}
 \pr{\widehat X_{t+1}=\dagger\mid\widehat X_t=x}.
\end{align*}

We now show that for every positive state $x$,
\begin{align}
\pr{\widehat X_{t+1}=\dagger\mid\widehat X_t=x}
&\le n^{-\gamma'}.
\label{eq:artificial-stop}
\end{align}
By the stopping rule and the bound on exceptional samples
\eqref{eq:exceptional-samples} from \cref{sec:proof},
\begin{align*}
\pr{\widehat X_{t+1}=\dagger\mid\widehat X_t=x}
&\le \delta_n+\pr{|X_{t+1}-f(x)|>
 A_\gamma\cdot\bigl(\sqrt{f(x)\cdot\ln(n)}+\ln(n)\bigr)
 \mid X_t=x}.
\end{align*}
To bound the deviation probability, condition on $X_t=x$. Let $Z$ count
the agents adopting the opinion with fewer expected supporters after
the update, breaking ties arbitrarily. Then $Z$ is binomial with
$\E{Z}\le n/2$. As in the proof of \cref{prop:attempt},
\begin{align*}
f(x)=\E{\min(Z,n-Z)}
&\ge\frac{\E{Z\cdot(n-Z)}}{n}
=\left(1-\frac1n\right)\cdot\E{Z}\cdot\left(1-\frac{\E{Z}}n\right)
\ge\frac{\E{Z}}4.
\end{align*}
Since $\E{Z}\le n/2$, folding $Z$ cannot increase its distance
from $\E{Z}$. Thus $|X_{t+1}-\E{Z}|\le |Z-\E{Z}|$. Taking expectations
and using the binomial variance bound gives
\begin{align*}
|f(x)-\E{Z}|&\le\E{|Z-\E{Z}|}\le\sqrt{\E{Z}}.
\end{align*}
It follows that $|X_{t+1}-f(x)|\le |Z-\E{Z}|+\sqrt{\E{Z}}$.
Put $s=(\gamma'+2)\cdot\ln(n)$.
To make the tail bound in \cref{claim:binomial-deviation} at most
$2\cdot e^{-s}$, we choose $r=2\cdot\sqrt{s\cdot\E{Z}}+4s$, which gives
$r^2\ge4s\cdot(\E{Z}+r)$. Since $\E{Z}\le4\cdot f(x)$,
we can choose $A_\gamma$ independently of
$\varepsilon$ so that
\begin{align*}
r+\sqrt{\E{Z}}
&\le 4\cdot\sqrt{s\cdot f(x)}+4s+2\cdot\sqrt{f(x)}
\le A_\gamma\cdot\bigl(\sqrt{f(x)\cdot\ln(n)}+\ln(n)\bigr).
\end{align*}
Leaving the window therefore requires $|Z-\E{Z}|>r$. By
\cref{claim:binomial-deviation} and $\delta_n=n^{-\omega(1)}$,
\begin{align*}
\pr{\widehat X_{t+1}=\dagger\mid\widehat X_t=x}
&\le\delta_n+\pr{|Z-\E{Z}|>r}
\le\delta_n+2\cdot\exp\!\left(-\frac{r^2}{4\cdot(\E{Z}+r)}\right)
\le\delta_n+2\cdot e^{-s}
\le n^{-\gamma'}.
\end{align*}

Substituting \eqref{eq:artificial-stop} into the bound on the
discarded returns and using $d=O_\gamma(\ln(n))$ gives, for
sufficiently large $n$,
\begin{align*}
K(i,j)-\widehat K(i,j)
&\le n^{-\gamma'}+d n^{-\gamma'}
=(d+1)n^{-(\gamma+3)}<n^{-\gamma}.\qedhere
\end{align*}
\end{proof}

\vspace{\baselineskip}

\subsection[Detailed Proofs of Section~\getrefnumber{sec:whp-time}]
  {Detailed Proofs of \cref{sec:whp-time}}

\begin{lemma}[First entry into the core]
\label{lemma:returnmax}
Fix $0<\varepsilon\le1$ and $D>0$, and let
$k=\Theta(\ln^{1+\varepsilon}(n))$ be odd. Let
$\tau_{\Ccal}=\inf\{t\ge0:X_t\in\Ccal\}$. For each starting state
$1\le x\le D\cdot\ln(n)$ and each $j\in\Ccal$, put
$p_j(x)=\pr{\tau_{\Ccal}<\infty,\ X_{\tau_{\Ccal}}=j\mid X_0=x}$.
Uniformly in $x$ and $j$, we have $p_j(x)=o(k^2/n)$.
\end{lemma}

\begin{proof}
\textbf{Entry before a visit to $\Hcalp$.}
Let $\sigma=\inf\{t\ge0:X_t\in\Hcalp\}$. We first bound
$q_j(x)=\pr{\tau_{\Ccal}<\sigma,\ X_{\tau_{\Ccal}}=j\mid X_0=x}$.
Starting at $x$, follow $\widehat{\mathcal X}$ until it reaches
$\Ccal\cup\Hcalp$ or $\dagger$. By \cref{lemma:lowerbadprobability},
the probability of reaching $\dagger$ first is $o(1/n)$.
Otherwise the two processes agree up to the end of this excursion,
and \cref{lem:lower-growth} excludes a visit to $\Ucal$.

For an entry at $j$ after $h\ge1$ steps without an artificial stop,
\cref{lem:lower-path-growth} gives $j\le9xk^h$. Thus
$h\ge h_0=\lceil\log_k(j/(9x))\rceil\ge1$ for large $n$.
Since $x\le D\cdot\ln(n)\le k$, we may apply \cref{lem:lower-transport}
with $s=x$. Summing over integers $h\ge h_0$ and lower states
$z\in\Lcal$ with $z\ge x$ gives
\begin{align}
q_j(x)
&\le o(1/n)+\sum_{h\ge h_0}\widehat P^h(x,j\mid\Lcal)
\le o(1/n)+\sum_{h\ge h_0}
       \sum_{\substack{z\in\Lcal\\z\ge x}}\widehat P^h(z,j\mid\Lcal)\notag\\
&\le o(1/n)+C\cdot\sqrt{\frac{k}{x}}\cdot\sum_{h\ge h_0}k^{-h}
\le o(1/n)+\frac{C'\cdot\sqrt{kx}}{j}=o(k^2/n).
\label{eq:first-entry-before-good}
\end{align}
Indeed, $k^{-h_0}\le9x/j$, $j\ge n/(4k)$ and $x/k=o(1)$
uniformly over the stated range.

\textbf{Entry after a visit to $\Hcalp$.}
Let $p_*$ and $q_*$ be the maxima of $p_j(x)$ and $q_j(x)$
over $1\le x\le D\cdot\ln(n)$ and $j\in\Ccal$.
On $\{\sigma<\tau_{\Ccal}\}$, the probability of consensus in the next
step is at least $\delta=e^{-8b}$ by \cref{prop:attempt}.
The smaller binomial mean in that proof is at most $4b$,
so a Chernoff bound gives
$\pr{X_{\sigma+1}>D\cdot\ln(n)\mid X_\sigma}=o(1/n)$ uniformly on this
event. If $1\le X_{\sigma+1}\le D\cdot\ln(n)<L$, the probability of
first entering the core at $j$ from the new state is at most $p_*$.
By the strong Markov property,
\begin{align*}
p_*&\le q_*+(1-\delta)p_*+o(1/n).
\end{align*}
Since $\delta>0$ is fixed, \eqref{eq:first-entry-before-good}
gives $p_*\le(q_*+o(1/n))/\delta=o(k^2/n)$.
\end{proof}

\begin{restatable}{lemma}{lowerbadprobability}
\label{lemma:lowerbadprobability}
Under the assumptions of \cref{lemma:returnmax}, fix $\gamma>0$ and
set $\gamma'=\gamma+3$. Choose the window constant
$A_\gamma$ large enough for the one-step stopping bound
\eqref{eq:artificial-stop} from the proof of \cref{lem:discarded-returns} to hold.
Start $\widehat{\mathcal X}$ at any $x\in\Lcal$ and let
$T=\inf\{t\ge1:\widehat X_t\in\Ccal\cup\Hcalp\cup\{\dagger\}\}$.
For sufficiently large $n$, we have $T\le2\cdot\log_k(n)$ and
\begin{align*}
\pr{\widehat X_T=\dagger\mid\widehat X_0=x}
&\le (2\cdot\log_k(n))n^{-\gamma'}=o(1/n).
\end{align*}
\end{restatable}

\begin{proof}
By \cref{lem:lower-growth}, a step from $\Lcal$ cannot enter
$\Ucal$. For every integer $0\le t<T$, the process therefore
stays in $\Lcal$ and satisfies $\widehat X_t\ge x\cdot(k/2)^t$.
Since $\widehat X_t<n$, the number of updates, including the
terminal one, is at most $1+\ln(n)/\ln(k/2)\le2\cdot\log_k(n)$
for large $n$. For each $0\le t<T$, the current state is positive.
By the Markov property and \cref{eq:artificial-stop} from the proof
of \cref{lem:discarded-returns}, the probability of an artificial stop
in the next update, conditional on the history
through time $t$, is at most $n^{-\gamma'}$. A union bound over
at most $2\cdot\log_k(n)$ updates proves the claim.
\end{proof}

\section{AI Methodology}
\label{sec:AI}
We used OpenAI's GPT-6 Astra through Codex, 
for writing support in \LaTeX\ and assistance with some mathematical
calculations in general.
More specifically, earlier attempts relied on showing that each state in the core carries
little probability mass after a lower excursion, a claim that is not true in
general. When asked for alternative approaches, the assistant
proposed weighting the states. This idea enabled the argument underlying \Cref{prop:contraction} (which builds upon the general weighting in \Cref{prop:escape}).
The authors verified the correctness and originality of all content, including references.



\printbibliography

@article{AAE08,
  author      = {Dana Angluin and James Aspnes and David Eisenstat},
  title       = {A simple population protocol for fast robust approximate majority},
  journal     = {Distributed Computing},
  volume      = {21},
  number      = {2},
  pages       = {87--102},
  year        = {2008},
  doi         = {10.1007/s00446-008-0059-z}
}

@inproceedings{PVV09,
  author      = {Etienne Perron and Dinkar Vasudevan and Milan Vojnovi{\'c}},
  title       = {Using Three States for Binary Consensus on Complete Graphs},
  booktitle   = {{IEEE} International Conference on Computer Communications ({INFOCOM})},
  year        = {2009},
  doi         = {10.1109/INFCOM.2009.5062181}
}

@inproceedings{BCNPS15,
  author      = {Luca Becchetti and Andrea Clementi and Emanuele Natale and Francesco Pasquale and Riccardo Silvestri},
  title       = {Plurality Consensus in the Gossip Model},
  booktitle   = {{ACM-SIAM} Symposium on Discrete Algorithms ({SODA})},
  year        = {2015},
  doi         = {10.1137/1.9781611973730.27}
}

@inproceedings{GP16,
  author      = {Mohsen Ghaffari and Merav Parter},
  title       = {A Polylogarithmic Gossip Algorithm for Plurality Consensus},
  booktitle   = {{ACM} Symposium on Principles of Distributed Computing ({PODC})},
  year        = {2016},
  doi         = {10.1145/2933057.2933097}
}

@inproceedings{BCEKMN17,
  author      = {Petra Berenbrink and Andrea Clementi and Robert Els{\"a}sser and Peter Kling and Frederik Mallmann-Trenn and Emanuele Natale},
  title       = {Ignore or Comply?: On Breaking Symmetry in Consensus},
  booktitle   = {{ACM} Symposium on Principles of Distributed Computing ({PODC})},
  year        = {2017},
  doi         = {10.1145/3087801.3087817}
}

@inproceedings{CGGNPS18,
  author      = {Andrea Clementi and Mohsen Ghaffari and Luciano Gual{\`a} and Emanuele Natale and Francesco Pasquale and Giacomo Scornavacca},
  title       = {A Tight Analysis of the Parallel Undecided-State Dynamics with Two Colors},
  booktitle   = {International Symposium on Mathematical Foundations of Computer Science ({MFCS})},
  year        = {2018},
  doi         = {10.4230/LIPIcs.MFCS.2018.28}
}

@inproceedings{BBBEHKK22,
  author      = {Gregor Bankhamer and Petra Berenbrink and Felix Biermeier and Robert Els{\"a}sser and Hamed Hosseinpour and Dominik Kaaser and Peter Kling},
  title       = {Fast Consensus via the Unconstrained Undecided State Dynamics},
  booktitle   = {{ACM-SIAM} Symposium on Discrete Algorithms ({SODA})},
  year        = {2022},
  doi         = {10.1137/1.9781611977073.135}
}

@inproceedings{DBastideGS21,
  author      = {Paul Bastide and George Giakkoupis and Hayk Saribekyan},
  title       = {Self-Stabilizing Clock Synchronization with 1-bit Messages},
  booktitle   = {{ACM-SIAM} Symposium on Discrete Algorithms ({SODA})},
  year        = {2021},
  doi         = {10.1137/1.9781611976465.129}
}

@inproceedings{AABBHKL23,
  author      = {Talley Amir and James Aspnes and Petra Berenbrink and Felix Biermeier and Christopher Hahn and Dominik Kaaser and John Lazarsfeld},
  title       = {Fast Convergence of {$k$}-Opinion Undecided State Dynamics in the Population Protocol Model},
  booktitle   = {{ACM} Symposium on Principles of Distributed Computing ({PODC})},
  year        = {2023},
  doi         = {10.1145/3583668.3594589}
}

@article{KormanV24,
  author      = {Amos Korman and Robin Vacus},
  title       = {Early adapting to trends: self-stabilizing information spread using passive communication},
  journal     = {Distributed Computing},
  volume      = {37},
  number      = {4},
  pages       = {335--362},
  year        = {2024},
  doi         = {10.1007/s00446-024-00462-8}
}

@article{DArchivioV25,
  author      = {Niccol{\`o} D'Archivio and Robin Vacus},
  title       = {On the limits of information spread by memory-less agents},
  journal     = {Distributed Computing},
  volume      = {39},
  number      = {1},
  eid         = {3},
  year        = {2026},
  doi         = {10.1007/s00446-025-00500-z}
}

@inproceedings{BCPTVZ24,
  author      = {Luca Becchetti and Andrea Clementi and Francesco Pasquale and Luca Trevisan and Robin Vacus and Isabella Ziccardi},
  title       = {The Minority Dynamics and the Power of Synchronicity},
  booktitle   = {{ACM-SIAM} Symposium on Discrete Algorithms ({SODA})},
  year        = {2024},
  doi         = {10.1137/1.9781611977912.144}
}

@misc{GLSZ26,
  author      = {George Giakkoupis and Dimitrios Los and Thomas Sauerwald and Isabella Ziccardi},
  title       = {Minority Dynamics with Small Samples},
  howpublished= {{arXiv}},
  year        = {2026},
  url         = {https://arxiv.org/abs/2612.07442}
}

@inproceedings{CooperMRSS26,
  author      = {Colin Cooper and Frederik Mallmann-Trenn and Tomasz Radzik and Nobutaka Shimizu and Takeharu Shiraga},
  title       = {Undecided State Dynamics with Many Opinions},
  booktitle   = {{ACM} Symposium on Principles of Distributed Computing ({PODC})},
  year        = {2026},
  doi         = {10.1145/3796701.3815920}
}

@inproceedings{DoerrGMSS11,
  author      = {Benjamin Doerr and Leslie Ann Goldberg and Lorenz Minder and Thomas Sauerwald and Christian Scheideler},
  title       = {Stabilizing consensus with the power of two choices},
  booktitle   = {{ACM} Symposium on Parallelism in Algorithms and Architectures ({SPAA})},
  year        = {2011},
  doi         = {10.1145/1989493.1989516}
}

@article{BecchettiCN20,
  author      = {Luca Becchetti and Andrea Clementi and Emanuele Natale},
  title       = {Consensus Dynamics: An Overview},
  journal     = {ACM SIGACT News},
  volume      = {51},
  number      = {1},
  pages       = {58--104},
  year        = {2020},
  doi         = {10.1145/3388392.3388403}
}

@article{HassinP01,
  author      = {Yehuda Hassin and David Peleg},
  title       = {Distributed Probabilistic Polling and Applications to Proportionate Agreement},
  journal     = {Information and Computation},
  volume      = {171},
  number      = {2},
  pages       = {248--268},
  year        = {2001},
  doi         = {10.1006/inco.2001.3088}
}

@article{Aldous13,
  author      = {David Aldous},
  title       = {Interacting particle systems as stochastic social dynamics},
  journal     = {Bernoulli},
  volume      = {19},
  number      = {4},
  pages       = {1122--1149},
  year        = {2013},
  doi         = {10.3150/12-BEJSP04}
}

@book{Liggett12,
  author      = {Thomas M. Liggett},
  title       = {Interacting Particle Systems},
  publisher   = {Springer},
  year        = {1985},
  doi         = {10.1007/978-1-4613-8542-4}
}

@book{Peleg00,
  author      = {David Peleg},
  title       = {Distributed Computing: A Locality-Sensitive Approach},
  publisher   = {Society for Industrial and Applied Mathematics},
  year        = {2000},
  doi         = {10.1137/1.9780898719772}
}

@article{BoydGPS06,
  author      = {Stephen P. Boyd and Arpita Ghosh and Balaji Prabhakar and Devavrat Shah},
  title       = {Randomized gossip algorithms},
  journal     = {IEEE Transactions on Information Theory},
  volume      = {52},
  number      = {6},
  pages       = {2508--2530},
  year        = {2006},
  doi         = {10.1109/TIT.2006.874516}
}

@article{Shah09,
  author      = {Devavrat Shah},
  title       = {Gossip Algorithms},
  journal     = {Foundations and Trends in Networking},
  volume      = {3},
  number      = {1},
  pages       = {1--125},
  year        = {2009},
  doi         = {10.1561/1300000014}
}

@inproceedings{ClementiGNPST20,
  author      = {Andrea Clementi and Luciano Gual{\`a} and Emanuele Natale and Francesco Pasquale and Giacomo Scornavacca and Luca Trevisan},
  title       = {Consensus vs Broadcast, with and Without Noise (Extended Abstract)},
  booktitle   = {Innovations in Theoretical Computer Science Conference ({ITCS})},
  year        = {2020},
  doi         = {10.4230/LIPIcs.ITCS.2020.42}
}

@inproceedings{DBLP:conf/soda/CooperMRSS25,
  author      = {Colin Cooper and Frederik Mallmann-Trenn and Tomasz Radzik and Nobutaka Shimizu and Takeharu Shiraga},
  title       = {Asynchronous 3-Majority Dynamics with Many Opinions},
  booktitle   = {{ACM-SIAM} Symposium on Discrete Algorithms ({SODA})},
  year        = {2025},
  doi         = {10.1137/1.9781611978322.140}
}

@inproceedings{ShimizuS25,
  author      = {Nobutaka Shimizu and Takeharu Shiraga},
  title       = {3-Majority and 2-Choices with Many Opinions},
  booktitle   = {{ACM} Symposium on Principles of Distributed Computing ({PODC})},
  year        = {2025},
  doi         = {10.1145/3732772.3733511}
}

@inproceedings{BerenbrinkCGHKR22,
  author      = {Petra Berenbrink and Amin Coja-Oghlan and Oliver Gebhard and Max Hahn-Klimroth and Dominik Kaaser and Malin Rau},
  title       = {On the Hierarchy of Distributed Majority Protocols},
  booktitle   = {International Conference on Principles of Distributed Systems ({OPODIS} 2022)},
  year        = {2023},
  doi         = {10.4230/LIPIcs.OPODIS.2022.23}
}

@inproceedings{ShimizuS20,
  author      = {Nobutaka Shimizu and Takeharu Shiraga},
  title       = {Quasi-Majority Functional Voting on Expander Graphs},
  booktitle   = {International Colloquium on Automata, Languages, and Programming ({ICALP})},
  year        = {2020},
  doi         = {10.4230/LIPIcs.ICALP.2020.97}
}

@article{CooperEOR13,
  author      = {Colin Cooper and Robert Els{\"a}sser and Hirotaka Ono and Tomasz Radzik},
  title       = {Coalescing Random Walks and Voting on Connected Graphs},
  journal     = {SIAM Journal on Discrete Mathematics},
  volume      = {27},
  number      = {4},
  pages       = {1748--1758},
  year        = {2013},
  doi         = {10.1137/120900368}
}

@misc{RochaAvilaDL26,
  author      = {Tatiana Rocha Avila and Holger Dell and John Lapinskas},
  title       = {Temporal Conductance and Bounds on the Voter Model for Dynamic Networks},
  howpublished= {{arXiv}},
  year        = {2026},
  url         = {https://arxiv.org/abs/2606.13374}
}

@inproceedings{BerenbrinkGKM16,
  author      = {Petra Berenbrink and George Giakkoupis and Anne-Marie Kermarrec and Frederik Mallmann-Trenn},
  title       = {Bounds on the Voter Model in Dynamic Networks},
  booktitle   = {International Colloquium on Automata, Languages, and Programming ({ICALP})},
  year        = {2016},
  doi         = {10.4230/LIPIcs.ICALP.2016.146}
}

@misc{janson-geometric,
  author      = {Svante Janson},
  title       = {Tail bounds for sums of geometric and exponential variables},
  howpublished= {{arXiv}},
  year        = {2017},
  url         = {https://arxiv.org/abs/1709.08157}
}

@inproceedings{BKN17,
  author      = {Lucas Boczkowski and Amos Korman and Emanuele Natale},
  title       = {Minimizing Message Size in Stochastic Communication Patterns: Fast Self-Stabilizing Protocols with 3 bits},
  booktitle   = {{ACM-SIAM} Symposium on Discrete Algorithms ({SODA})},
  year        = {2017},
  doi         = {10.1137/1.9781611974782.168}
}

@article{Hoeffding1963,
  author      = {Hoeffding, Wassily},
  title       = {Probability Inequalities for Sums of Bounded Random Variables},
  journal     = {Journal of the American Statistical Association},
  volume      = {58},
  number      = {301},
  pages       = {13--30},
  year        = {1963},
  doi         = {10.1080/01621459.1963.10500830}
}

@article{Chernoff1952,
  author      = {Chernoff, Herman},
  title       = {A Measure of Asymptotic Efficiency for Tests of a Hypothesis Based on the Sum of Observations},
  journal     = {The Annals of Mathematical Statistics},
  volume      = {23},
  number      = {4},
  pages       = {493--507},
  year        = {1952},
  doi         = {10.1214/aoms/1177729330}
}

@misc{AldousFill,
  author = {David Aldous and James Allen Fill},
  title  = {Reversible Markov Chains and Random Walks on Graphs},
  year   = {2002},
  note   = {Unfinished monograph, recompiled 2014},
  url    = {https://www.stat.berkeley.edu/users/aldous/RWG/book.html}
}

\appendix
\clearpage

\section{Tools from Probability Theory}\label{sec:probability-tools}

This appendix gives estimates for binomial probabilities and their
sums, a hitting-time bound for finite Markov chains, and standard
concentration and anti-concentration bounds.

\textbf{Notation.}
All logarithms are natural unless a different base is indicated. Indices in sums are integers, and an empty
sum is zero. We write $\pr{E}$ for the probability of an event $E$,
$\E{X}$ for the expectation of a random variable $X$ and $\Var(X)$
for its variance. We use $\mu$ and $\sigma^2$ for a mean and a variance,
respectively.
The constants $C$ and $c$ in the binomial estimates are absolute
and may differ from one result to another.

For a positive integer $n$ and $0\le q\le1$, $\Bin(n,q)$ counts
successes in $n$ independent trials with success probability $q$.
Its mean is $nq$ and its variance is $nq\cdot(1-q)$. For $0\le y\le n$
we write
\begin{align*}
b_y(q)&=\pr{\Bin(n,q)=y}=\binom ny q^y\cdot(1-q)^{n-y}.
\end{align*}
For an odd positive integer $k$, let $Q(p)$ be the probability of a
strict majority of successes in $k$ trials. For $0\le p\le1$ and
integers $0\le u,x\le n$, we use
\begin{align*}
Q(p)&=\pr{\Bin(k,p)\ge(k+1)/2},&
q_u&=Q(u/n),&
\theta(x)&=(1-x/n)^k.
\end{align*}
In the majority-tail argument, $m=(k+1)/2$ and
$B_j=\pr{\Bin(k,u/n)=j}$ for $0\le j\le k$.
For sums over $0<q_1<\cdots<q_m<1$, we use $\delta>0$ as a lower
bound on $\ln(q_{i+1})-\ln(q_i)$ for $1\le i<m$.
The two applications in \cref{sec:auxiliary-binomial-estimates}
fix $b>9$ and sum only over parameters $q$ for which $nq\ge3b/4$.
There $n$ tends to infinity and $k$ is odd with
$k=\Theta(\ln^{1+\varepsilon}(n))$ for fixed $0<\varepsilon\le1$.

For the hitting-time bound, $(Z_t)_{t\ge0}$ is a finite Markov chain
on the disjoint union $S=S_1\mathbin{\dot\cup}S_2$.
We write $K(i,j)$ for the transition probability from $i$ to $j$,
$p_i=\pr{Z_0=i}$ for the initial probability of $i$, and
$T_{S_2}=\inf\{t\ge0:Z_t\in S_2\}$ for the first visit to $S_2$.
The states $i\in S_1$ have positive weights $w_i$ and
$0<\lambda<1$ is the contraction factor. We use
\begin{align*}
p_{\max}&=\max_{i\in S_1}p_i,&
W&=\frac{\sum_{i\in S_1}w_i}{\min_{i\in S_1}w_i},&
p^{(t)}(j)&=\pr{T_{S_2}>t,\ Z_t=j}\quad(j\in S_1).
\end{align*}
For each integer $\ell\ge1$, the hitting-time bound gives a time
$t_\ell$ such that $\pr{T_{S_2}>t_\ell}\le2^{-\ell}$.

In the concentration bounds, $X=\sum_{i=1}^m X_i$ is a sum of
independent random variables. In Hoeffding's inequality, $a_i$ and
$b_i$ bound $X_i$ from below and above, and $\delta$ is an absolute
deviation. In the Chernoff bounds for $X$, $\delta$ is a relative
deviation from $\mu=\E{X}$.
In the geometric tail bound, a geometric variable with success
probability $p$ counts the trials up to and including the first
success, so its mean is $1/p$. For $q$ independent such variables
with success probabilities $p_1,\ldots,p_q$, we write
$m=\sum_{i=1}^q1/p_i$ for the mean of their sum,
$p_*=\min_{1\le i\le q}p_i$ for the smallest success probability
and $\lambda m$ for the threshold, where $\lambda\ge1$.

\subsection{Binomial masses and sums}
\label{sec:binomial-masses}

For $0\le y\le n$, write $b_y(q)=\binom ny q^y\cdot(1-q)^{n-y}$.
The first identity below holds for all such integers $y$ and the
second for $1\le y\le n$ and $0<a<1$.
\begin{align}
\int_0^1 b_y(q)\,dq&=\frac1{n+1},
&
\int_a^1\frac{b_y(q)}q\,dq&=\frac1y\cdot\pr{\Bin(n,a)<y}.
\label{eq:binomial-integrals}
\end{align}
The first identity follows by integrating by parts. For the second,
put $J_y(a)=y\cdot\int_a^1 \frac{b_y(q)}q\,dq$. We have $J_1(a)=(1-a)^n=b_0(a)$.
For $2\le y\le n$, integration by parts gives
$J_y(a)=b_{y-1}(a)+J_{y-1}(a)$. Iterating yields
$J_y(a)=\sum_{s=0}^{y-1}b_s(a)$.

\begin{lemma}\label{lem:peak}
There is an absolute constant $C>0$ such that, for every $1\le y\le n-1$,
\begin{align*}
\max_q b_y(q)&\le
 \frac{C}{\sqrt{\min(y,n-y)}}.
\end{align*}
\end{lemma}

\begin{proof}
Differentiation gives
\begin{align*}
\frac{d}{dq}\ln(b_y(q))&=\frac{y-nq}{q\cdot(1-q)}.
\end{align*}
Thus the maximum is at $q=y/n$. Stirling's bounds say that
$m!$ lies between constant multiples of
$\sqrt m\cdot(m/e)^m$. Substituting these bounds into the binomial
coefficient gives
\begin{align*}
b_y(y/n)&\le C'\cdot\sqrt{\frac{n}{y\cdot(n-y)}}.
\end{align*}
If $y\le n/2$, then $n/(n-y)\le2$, so this is at most
$C/\sqrt y$ with $C=\sqrt2\,C'$. The case $y>n/2$ follows by symmetry.
\end{proof}

\begin{lemma}
\label{lem:sum-integral}
For a nonnegative integrable unimodal function $f$ on a bounded
interval $I$,
\begin{align*}
\sum_{x\in I\cap\mathbb Z}f(x)
 &\le \int_I f(x)\,dx+\sup_I f.
\end{align*}
\end{lemma}

\begin{proof}
If $I$ contains no integer, the assertion is immediate.
Otherwise choose an integer $m\in I$ at which the sampled value
$f(m)$ is largest.

For an integer $x<m$, we have $f(m)\ge f(x)$.
Unimodality therefore gives $f(t)\ge f(x)$ throughout
$[x,m]$. In particular,
\begin{align*}
f(x)&\le\int_x^{x+1}f(t)\,dt.
\end{align*}
For an integer $x>m$, the same argument on the interval from $m$
to $x$ gives
\begin{align*}
f(x)&\le\int_{x-1}^{x}f(t)\,dt.
\end{align*}
These unit intervals lie in $I$ and have disjoint interiors.
Summing their integrals bounds every sampled value except $f(m)$
by $\int_I f$. The remaining value is at most $\sup_I f$.
\end{proof}

\subsection{Binomial tail estimates}

\begin{claim}\label{claim:binomial-deviation}
If $Y\sim\Bin(n,p)$ has mean $\mu=np$, then for every $t>0$,
\begin{align*}
\Pr(|Y-\mu|\ge t)
 &\le 2\cdot\exp\!\left(-\frac{t^2}{4\cdot(\mu+t)}\right).
\end{align*}
\end{claim}

\begin{proof}
For every real $s$ with $|s|\le1$, independence of the
$n$ trials and $1+u\le e^u$ give
\begin{align*}
\mathbb E e^{s\cdot(Y-\mu)}
 &=e^{-s\mu}\cdot(1+p\cdot(e^s-1))^n
 \le \exp\!\bigl(\mu\cdot(e^s-1-s)\bigr)
 \le e^{\mu s^2}.
\end{align*}
The last inequality follows from the exponential series:
$e^s-1-s\le s^2$ for $|s|\le1$.

Choose $s=t/[2\cdot(\mu+t)]$. Then $0<s\le1/2$, and
$\mu s\le t/2$, so $\mu s^2\le st/2$.
Bounding this positive term first, Markov's inequality gives
\begin{align*}
\Pr(Y-\mu\ge t)
 &\le e^{-st}\cdot\mathbb E e^{s\cdot(Y-\mu)}
 \le e^{-st+\mu s^2}
\le e^{-st/2}
 =\exp\!\left(-\frac{t^2}{4\cdot(\mu+t)}\right).
\end{align*}
Using $-s$ in the exponential moment gives the same bound for
$\Pr(\mu-Y\ge t)$.
Adding the two tail probabilities proves the claim.
\end{proof}

For $Y\sim\Bin(n,p)$ with mean $\mu=np\le n/2$, we also have
\begin{align*}
\Pr(Y=0)&=(1-\mu/n)^n
 \ge e^{-\mu-\mu^2/n}\ge e^{-2\mu}.
\end{align*}
Indeed, for $0\le v\le1/2$, the inequality
$1/(1-u)\le1+2u$ on $0\le u\le v$ gives
\begin{align*}
-\ln(1-v)&=\int_0^v\frac{du}{1-u}\le v+v^2.
\end{align*}
Apply this with $v=\mu/n$ and exponentiate.

\subsection{The binomial majority tail}
\label{sec:majority-tail}

Recall that $Q(p)=\pr{\Bin(k,p)\ge(k+1)/2}$ for odd $k$.
For $0<p\le1/2$, the exponential Markov inequality gives
\begin{align}
Q(p)&\le[4p\cdot(1-p)]^{k/2}
       \le e^{-2k\cdot(1/2-p)^2}. \label{eq:majority-tail}
\end{align}
For the first inequality, apply Markov's inequality to
$e^{s\cdot\Bin(k,p)}$ at threshold $k/2$, with
$e^s=(1-p)/p$. For the second, use $1-u\le e^{-u}$.
The bound also holds at $p=0$, where $Q(0)=0$.

In the proof of \cref{lem:upper-binomial-sums}, we use the following
bound on the increase in $\ln(Q(u/n))$ between consecutive integers.

\begin{lemma}[Growth of the binomial majority tail]\label{lem:majority-comparison}
Let $k$ be a sufficiently large odd integer with $2k\le n$.
For each integer $0\le u\le n$, put
$q_u=Q(u/n)=\pr{\Bin(k,u/n)\ge(k+1)/2}$.
There is an absolute constant $c>0$ such that for every pair of
consecutive integers $2n/5\le u<u+1\le n/2$,
\begin{align*}
\ln\left(\frac{q_{u+1}}{q_u}\right)
&\ge\frac{c}{n}\cdot\sqrt{k\cdot\ln(1/q_u)}.
\end{align*}
\end{lemma}

\begin{proof}
Put $m=(k+1)/2$ and write $B_j=\pr{\Bin(k,u/n)=j}$ for $0\le j\le k$.
Draw $k$ times independently and uniformly with replacement from
$n$ objects, of which $u$ are marked. Mark one additional object and
use the same draws. The difference $q_{u+1}-q_u$ is the probability
that the number of draws of marked objects reaches $m$ only after
this change.

Suppose that exactly $m-1$ draws selected one of the original $u$
marked objects. It suffices that at least one of the remaining $m$
draws selected the newly marked object. Each of these draws does so
independently with probability $1/(n-u)$. Counting only this event gives
\begin{align*}
q_{u+1}-q_u
&\ge B_{m-1}\cdot\left[1-\left(1-\frac1{n-u}\right)^m\right]
\ge B_{m-1}\frac{m}{2\cdot(n-u)}
\ge \frac{k}{4n}\cdot B_m.
\end{align*}
The second step uses $1-(1-x)^m\ge 1-e^{-mx}\ge mx/2$ for
$0\le mx\le1$. Here $x=1/(n-u)$ and $m\le k\le n/2\le n-u$.
The last step uses $B_{m-1}=(n-u)B_m/u\ge B_m$ and $m\ge k/2$.

To bound the relative increase in $q_u$, we estimate the fraction
$B_m/q_u$ of majorities with exactly $m$ successes. For $m\le j<k$,
the binomial formula gives $B_{j+1}\le B_j\,u/(n-u)$. Since $u<n/2$,
we can sum the geometric series to obtain
\begin{align*}
q_u=\sum_{j=m}^k B_j
&\le B_m\cdot\sum_{j=0}^\infty\left(\frac{u}{n-u}\right)^j
=B_m\frac{n-u}{n-2u}.
\end{align*}
Thus $B_m/q_u\ge(n-2u)/(n-u)\ge1-2u/n$.

We use this bound to relate $B_m/q_u$ to $\ln(1/q_u)$.
By Stirling's bound on $\binom{k}{m}$ and $u\ge2n/5$,
\begin{align*}
\sqrt k\,B_m
&\ge c''\cdot\sqrt{\frac{u}{n-u}}\cdot
     \left[1-(1-2u/n)^2\right]^{k/2}
\ge c'\cdot e^{-k\cdot(1-2u/n)^2}
\ge c'\cdot e^{-k\cdot(B_m/q_u)^2}.
\end{align*}
Here we used $4u\cdot(n-u)/n^2=1-(1-2u/n)^2$ and
$\ln(1-x)\ge-2x$ for $0\le x\le1/2$.
Taking logarithms and using $\ln(t)\le t^2$ for $t>0$ gives
\begin{align*}
\ln\left(\frac1{q_u}\right)
&\le k\cdot\left(\frac{B_m}{q_u}\right)^2
    +\ln\left(\frac{\sqrt k\,B_m}{c'q_u}\right)
\le \left(1+(c')^{-2}\right)
    k\cdot\left(\frac{B_m}{q_u}\right)^2.
\end{align*}
Thus $B_m/q_u\ge 8c\cdot\sqrt{\ln(1/q_u)/k}$
with $c=
(8\cdot\sqrt{1+(c')^{-2}})^{-1}$.

We divide our bound on $q_{u+1}-q_u$ by $q_u$. Since $B_m\le q_u$
and $2k\le n$, we can use $\ln(1+t)\ge t/2$ for $0\le t\le1$ to obtain
\begin{align*}
\ln\left(\frac{q_{u+1}}{q_u}\right)
&\ge\ln\left(1+\frac{k}{4n}\cdot\frac{B_m}{q_u}\right)
\ge\frac{k}{8n}\cdot\frac{B_m}{q_u}
\ge\frac{c}{n}\cdot\sqrt{k\cdot\ln(1/q_u)}.\qedhere
\end{align*}
\end{proof}

\subsection{Sums of binomial probabilities}
\label{sec:auxiliary-binomial-estimates}

We first bound the sum of the probabilities of exactly $y$ successes
as the success probability varies over a finite increasing sequence.
We then apply the bound to the probabilities $(1-x/n)^k$ and $Q(u/n)$.

\begin{lemma}[Sums of binomial probabilities]\label{lem:binomial-sum}
Let $0<q_1<\cdots<q_m<1$ and suppose that
$\ln(q_{i+1}/q_i)\ge\delta$ for some $\delta>0$ and all $1\le i<m$.
For each integer $1\le y<n$, put $b_y(q)=\pr{\Bin(n,q)=y}$. Then
\begin{align*}
\sum_{i=1}^m b_y(q_i)
&\le \frac1\delta\cdot\int_{q_1}^{q_m}\frac{b_y(q)}q\,dq
  +\max_{1\le i\le m} b_y(q_i).
\end{align*}
\end{lemma}

\begin{proof}
Since $b_y$ is unimodal, its value throughout each interval
$[q_i,q_{i+1}]$ is at least the smaller of its two endpoint values.
Thus for $1\le i<m$,
\begin{align*}
\int_{q_i}^{q_{i+1}}\frac{b_y(q)}q\,dq
&\ge \min\{b_y(q_i),b_y(q_{i+1})\}\cdot\int_{q_i}^{q_{i+1}}\frac{dq}{q}\\
&=\min\{b_y(q_i),b_y(q_{i+1})\}\cdot\ln\left(\frac{q_{i+1}}{q_i}\right)
\ge\delta\cdot\min\{b_y(q_i),b_y(q_{i+1})\}.
\end{align*}
Choose $j$ so that $b_y(q_j)$ is maximal. For $i<j$, the minimum is
$b_y(q_i)$, and for $i\ge j$, it is $b_y(q_{i+1})$. Thus the minima
count each term with index other than $j$ exactly once. Summing over
$1\le i<m$, dividing by $\delta$ and adding $b_y(q_j)$ gives the bound.
\end{proof}

We use the following consequence of \cref{lem:binomial-sum} twice.
Fix $b>9$ and take $n$ sufficiently large. Suppose that the increasing
sequence $q_1,\ldots,q_m$ satisfies the hypotheses of
\cref{lem:binomial-sum} and that $nq_i\ge3b/4$ for every $1\le i\le m$.
Put $a=3b/(4n)$. For every integer $1\le y<n$, extending the integral
to $[a,1]$ and applying the second identity in \eqref{eq:binomial-integrals}
of Appendix~\ref{sec:binomial-masses} gives
\begin{align}
\sum_{i=1}^m b_y(q_i)
&\le \frac1\delta\cdot\int_a^1\frac{b_y(q)}q\,dq
  +\max_{a\le q\le1}b_y(q)
=\frac1{y\delta}\cdot\pr{\Bin(n,a)<y}
  +\max_{a\le q\le1}b_y(q)\notag\\
&\le
\begin{cases}
\displaystyle\frac1{y\delta}+
  \frac{C'}{\sqrt{\min\{y,n-y\}}}
  & \text{if } b/2\le y<n,\\[6pt]
\displaystyle 2\cdot e^{-b/64}\cdot\left(\frac1{y\delta}+1\right)
  & \text{if } 1\le y<b/2.
\end{cases}
\label{eq:binomial-sum-minimum-mean}
\end{align}
In the first case we bound the probability by one and the maximum
by \cref{lem:peak}, whose constant we denote by $C'$. In the second case, $y\le 2nq/3$ for all
$a\le q\le1$. By \cref{claim:binomial-deviation} with deviation
$nq/3$, we have $\pr{\Bin(n,q)\le y}\le 2\cdot e^{-nq/48}\le 2\cdot e^{-b/64}$.
This bounds both the probability and the maximum.

\begin{lemma}[Binomial sums for powers of $1-x/n$]\label{lem:core-binomial-sums}
Fix $b>9$ and $0<\varepsilon\le1$. Let $k=\Theta(\ln^{1+\varepsilon}(n))$
be odd and take $n$ sufficiently large. Put $\theta(x)=(1-x/n)^k$
for integers $1\le x\le n/2$ and $b_y(q)=\pr{\Bin(n,q)=y}$.
For every integer $1\le y<n$,
\begin{align*}
\sum_{\substack{1\le x\le n/2\\n\cdot\theta(x)\ge3b/4}} b_y(\theta(x))
&\le
\begin{cases}
\dfrac{n}{ky}+\dfrac{C}{\sqrt{\min\{y,n-y\}}}
 & \text{if } b/2\le y<n,\\[6pt]
\dfrac{C\cdot e^{-cb}n}{ky}
 & \text{if } 1\le y<b/2.
\end{cases}
\end{align*}
The constants $C,c>0$
are independent of $b$, $y$ and $\varepsilon$.
By nonnegativity, the same bounds hold for any subset of the indicated indices.
\end{lemma}

\begin{proof}
Fix an integer $1\le y<n$. To bound the sum in \cref{lem:core-binomial-sums}
by \eqref{eq:binomial-sum-minimum-mean}, we read the values $\theta(x)$
in order of decreasing $x$. For consecutive integers $1\le x<x+1\le n/2$,
the inequality $-\ln(1-t)\ge t$ for $0\le t<1$ gives
\begin{align*}
\ln\left(\frac{\theta(x)}{\theta(x+1)}\right)
&=-k\cdot\ln\left(1-\frac1{n-x}\right)
\ge\frac{k}{n-x}\ge\frac kn.
\end{align*}
We can therefore take $\delta=k/n$. For $b/2\le y<n$, the first
case of \eqref{eq:binomial-sum-minimum-mean} gives the claimed bound.
For $1\le y<b/2$, the second case gives
\begin{align*}
\sum_{\substack{1\le x\le n/2\\n\cdot\theta(x)\ge3b/4}} b_y(\theta(x))
&\le 2\cdot e^{-b/64}\cdot\left(\frac{n}{ky}+1\right)
\le \frac{4\cdot e^{-b/64}n}{ky},
\end{align*}
since $ky/n\le kb/(2n)=o(1)$ for fixed $b$. Thus we may take
$C=\max\{4,C'\}$
and $c=1/64$.
\end{proof}

\begin{lemma}[Binomial sums for the majority probability]\label{lem:upper-binomial-sums}
Fix $b>9$ and $0<\varepsilon\le1$. Let $k=\Theta(\ln^{1+\varepsilon}(n))$
be odd and take $n$ sufficiently large. For $0\le p\le1$, recall that
$Q(p)=\pr{\Bin(k,p)\ge(k+1)/2}$. Put $q_u=Q(u/n)$ for integers
$2n/5\le u\le n/2$ and $b_y(q)=\pr{\Bin(n,q)=y}$.
For every integer $1\le y\le n/2$,
\begin{align*}
\sum_{\substack{2n/5\le u\le n/2\\nq_u\ge3b/4}} b_y(q_u)
&\le\frac{Cn}{y\cdot\sqrt{k\cdot\ln(n/y)}}\cdot
\begin{cases}
1 & \text{if } b/2\le y\le n/2,\\[3pt]
e^{-cb} & \text{if } 1\le y<b/2.
\end{cases}
\end{align*}
The constants $C,c>0$
are independent of $b$, $y$ and $\varepsilon$.
By nonnegativity, the same bounds hold for any subset of the indicated indices.
\end{lemma}

\begin{proof}
Fix an integer $1\le y\le n/2$. Let $I$ be the set of integers
$2n/5\le u\le n/2$ with $nq_u\ge3b/4$. We split the sum according to $q_u$.
\begin{align*}
\sum_{u\in I}b_y(q_u)
&=\sum_{\substack{u\in I\\q_u\le\sqrt{y/n}}}b_y(q_u)
 +\sum_{\substack{u\in I\\q_u>\sqrt{y/n}}}b_y(q_u).
\end{align*}
In the second sum, $nq_u>\sqrt{ny}\ge\sqrt n$ and
$y<nq_u^2\le nq_u/2$ since $q_u\le1/2$. Thus the outcome $y$
requires a deviation of at least half the mean. By
\cref{claim:binomial-deviation},
\begin{align*}
\sum_{\substack{u\in I\\q_u>\sqrt{y/n}}}b_y(q_u)
&\le\sum_{\substack{u\in I\\q_u>\sqrt{y/n}}}2\cdot e^{-nq_u/24}
\le 2n\cdot e^{-\sqrt n/24}.
\end{align*}

The estimate \eqref{eq:binomial-sum-minimum-mean} derived from \cref{lem:binomial-sum}
applies to the first sum once we bound the gaps between consecutive
values of $\ln(q_u)$.
Since $q_u$ increases with $u$, the indices in the first sum form
an interval of integers. For consecutive indices $u,u+1$ in this
interval, $2k\le n$ for large $n$, so \cref{lem:majority-comparison}
with constant $c'$ and $q_u\le\sqrt{y/n}$ give
\begin{align*}
\ln\left(\frac{q_{u+1}}{q_u}\right)
&\ge\frac{c'}n\cdot\sqrt{k\cdot\ln(1/q_u)}
\ge\frac{c'}n\cdot
  \sqrt{\frac k2\cdot\ln(n/y)}.
\end{align*}
With this choice of $\delta$, the bound \eqref{eq:binomial-sum-minimum-mean}
following \cref{lem:binomial-sum} gives
\begin{align*}
\sum_{\substack{u\in I\\q_u\le\sqrt{y/n}}}b_y(q_u)
&\le
\begin{cases}
\displaystyle\frac1{y\delta}+\frac{C'}{\sqrt y}
  \le\frac2{y\delta} & \text{if } b/2\le y\le n/2,\\[6pt]
\displaystyle 2\cdot e^{-b/64}\cdot\left(\frac1{y\delta}+1\right)
  \le\frac{4\cdot e^{-b/64}}{y\delta} & \text{if } 1\le y<b/2.
\end{cases}
\end{align*}
The first case uses $y\cdot\ln(n/y)\le n$, which gives
$\delta\cdot\sqrt y=O(\sqrt{k/n})=o(1)$. The second uses $y\delta=o(1)$
for fixed $b$. Both bounds also hold if the first sum is empty.

Since $y\delta=O(\sqrt k)$ uniformly in $y$, the second sum is at most
$2n\cdot e^{-\sqrt n/24}\le e^{-b/64}/(y\delta)$ for fixed $b$ and
sufficiently large $n$. Adding the two sums and substituting $\delta$
proves \cref{lem:upper-binomial-sums} with
$C=5\cdot\sqrt2/c'$
and $c=1/64$.
\end{proof}

\subsection{The general hitting-time bound}\label{sec:escape-proof}

\escape*

\begin{proof}
Divide each weight by the minimum weight. This preserves
the weighted inequality in \cref{prop:escape} and $W$, so we may assume that the
minimum weight is $1$ and the weights sum to $W$.
For integers $t\ge0$ and states $j\in S_1$, define
$p^{(t)}(j)=\pr{T_{S_2}>t,\ Z_t=j}$. We claim that
\begin{align}
p^{(t)}(j)&\le p_{\max}\lambda^t w_j.
\label{eqn:induction}
\end{align}
At time zero this follows from $p_j\le p_{\max}$ and $w_j\ge1$.
For the induction step, fix $j\in S_1$ and sum over $i\in S_1$.
The Markov property, the induction hypothesis and
the weight condition in \cref{prop:escape} give
\begin{align*}
p^{(t+1)}(j)
&=\sum_{i\in S_1}p^{(t)}(i)\cdot K(i,j)
\le p_{\max}\lambda^t\cdot\sum_{i\in S_1}w_i\cdot K(i,j)
\le p_{\max}\lambda^{t+1}w_j.
\end{align*}
Summing \eqref{eqn:induction} over $j\in S_1$ and using
$\lambda^t\le e^{-(1-\lambda)t}$ gives, for every integer $t\ge0$,
\begin{align*}
\pr{T_{S_2}>t}
&=\sum_{j\in S_1}p^{(t)}(j)
\le p_{\max}W\cdot e^{-(1-\lambda)t}.
\end{align*}
For each integer $\ell\ge1$, take
\begin{align*}
t_\ell
&=\left\lceil\frac{\ln(1+p_{\max}W)+\ell\cdot\ln(2)}{1-\lambda}\right\rceil.
\end{align*}
Then $\pr{T_{S_2}>t_\ell}\le2^{-\ell}$, with all dependence on
$\lambda$ explicit.
\end{proof}

\subsection{Standard concentration and anti-concentration bounds}
\begin{theorem}[Hoeffding's inequality~{\cite{Hoeffding1963}}]
\label{thm:hoeffding}
Let $X_1,\ldots,X_m$ be independent real-valued random
variables satisfying $a_i\le X_i\le b_i$ almost surely,
where $a_i<b_i$. Put $X=\sum_{i=1}^m X_i$.
For every $\delta\ge0$,
\begin{align*}
\pr{X-\E{X}\ge\delta}
&\le
\exp\left(-\frac{2\delta^2}
{\sum_{i=1}^m(b_i-a_i)^2}\right),&
\pr{X-\E{X}\le-\delta}
&\le
\exp\left(-\frac{2\delta^2}
{\sum_{i=1}^m(b_i-a_i)^2}\right).
\end{align*}
Consequently,
\begin{align*}
\pr{|X-\E{X}|\ge\delta}
&\le
2\cdot\exp\left(-\frac{2\delta^2}
{\sum_{i=1}^m(b_i-a_i)^2}\right).
\end{align*}
\end{theorem}

\begin{corollary}
\label{cor:hoeffding-binomial}
Let $X\sim\Bin(n,p)$. For every $\delta\ge0$,
\begin{align*}
\pr{X-np\ge\delta}&\le e^{-2\delta^2/n},&
\pr{X-np\le-\delta}&\le e^{-2\delta^2/n},&
\pr{|X-np|\ge\delta}&\le 2\cdot e^{-2\delta^2/n}.
\end{align*}
\end{corollary}

\begin{theorem}[Chernoff bounds~{\cite{Chernoff1952,Hoeffding1963}}]
\label{thm:chernoff}
Let $X_1,\ldots,X_m$ be independent random variables
taking values in $[0,1]$. Put
\begin{align*}
X&=\sum_{i=1}^m X_i,
&
\mu&=\E{X}.
\end{align*}
For every $\delta\ge0$,
\begin{align*}
\pr{X\ge(1+\delta)\mu}
&\le
\left(\frac{e^\delta}{(1+\delta)^{1+\delta}}\right)^\mu
\le
\exp\left(-\frac{\delta^2\cdot\mu}{2+\delta}\right).
\end{align*}
In particular, if $\mu>0$, then for every $t\ge\mu$,
\begin{align*}
\pr{X\ge t}
&\le \left(\frac{e\mu}{t}\right)^t.
\end{align*}
For every $0\le\delta\le1$,
\begin{align*}
\pr{X\le(1-\delta)\mu}
&\le
\exp\left(-\frac{\delta^2\cdot\mu}{2}\right).
\end{align*}
Consequently, for every $0\le\delta\le1$,
\begin{align*}
\pr{|X-\mu|\ge\delta\mu}
&\le
2\cdot\exp\left(-\frac{\delta^2\cdot\mu}{3}\right).
\end{align*}
\end{theorem}

\begin{corollary}
\label{cor:chernoff-binomial}
Let $X\sim\Bin(n,p)$. For every $\delta\ge0$,
\begin{align*}
\pr{X\ge(1+\delta)np}
&\le
\exp\left(-\frac{\delta^2\cdot np}{2+\delta}\right).
\end{align*}
For every $0\le\delta\le1$,
\begin{align*}
\pr{X\le(1-\delta)np}
&\le \exp\left(-\frac{\delta^2\cdot np}{2}\right),&
\pr{|X-np|\ge\delta np}
&\le 2\cdot\exp\left(-\frac{\delta^2\cdot np}{3}\right).
\end{align*}
\end{corollary}

\begin{lemma}[Geometric Chernoff Bounds~\cite{janson-geometric}]\label{lem:janson}
Let $Z_1,\ldots,Z_q$ be independent geometric variables
on $\{1,2,\ldots\}$ with
success probabilities $p_1,\ldots,p_q\in(0,1]$. Put
$m=\sum_{i=1}^q1/p_i$ and $p_* =\min_i p_i$.
For every $\lambda\ge1$,
\begin{align*}
\pr{\sum_{i=1}^qZ_i\ge\lambda m}
 &\le\exp\!\left[-p_*m\cdot(\lambda-1-\ln(\lambda))\right].
\end{align*}
\end{lemma}

For the proof of \cref{lemma:uppertours}, we use the following lower bound on the derivative of the binomial majority tail $Q(p)=\pr{\Bin(k,p)\ge(k+1)/2}$ for odd $k$.

\begin{claim}\label{claim:Q-derivative}
There is an absolute constant $c>0$ such that, for every $0<p\le1/2$,
\begin{align*}
Q'(p)&\ge {c}\cdot\sqrt k\cdot Q(p).
\end{align*}
\end{claim}

\begin{proof}
Write $k=2a+1$. For every $j\ge a+1$,
\begin{align*}
p^j\cdot(1-p)^{k-j}
 &=[p\cdot(1-p)]^a p\cdot\left(\frac p{1-p}\right)^{j-a-1}
 \le[p\cdot(1-p)]^a,
\end{align*}
because $p\le1/2$. The binomial coefficients sum to $2^k$,
so this immediately gives
\begin{align*}
Q(p)&\le 2^k\cdot[p\cdot(1-p)]^a=2\cdot4^a\cdot[p\cdot(1-p)]^a.
\end{align*}
Differentiating the binomial tail cancels adjacent terms and gives
\begin{align*}
Q'(p)&=k\cdot\binom{2a}{a}\cdot[p\cdot(1-p)]^a.
\end{align*}
Stirling's bounds imply $\binom{2a}{a}\ge
{2c\,}4^a/\sqrt k$.
Thus the last expression is at least
${2c}\cdot\sqrt k\,4^a\cdot[p\cdot(1-p)]^a$.
Comparing it with the upper
bound for $Q(p)$ proves the claim.
\end{proof}

\clearpage
\section{Properties of the process}
\label{sec:auxiliary-results}
\label{sec:lower-growth-proof}

We use the assumptions of \cref{sec:contraction-proof}. We first
locate the smallest and largest good states. We then use the coupling
from \cref{sec:proof} to show that every state between them is good.

\begin{lemma}[Bounds on $M$ and $R$]\label{lem:good-state-bounds}
Fix $b>9$. For sufficiently large $n$, every integer $x$ satisfying
\begin{align*}
\frac{n\cdot\ln(n)}{k}\le x\le\frac n2-n\cdot\sqrt{\frac{\ln(n)}{2k}}
\end{align*}
belongs to $\Hcal$. In particular, $\Hcal$ is nonempty.
Let $M=\min\Hcal-1$ and $R=\max\Hcal+1$. Then
\begin{align*}
\frac{n\cdot\ln(n)}{2k}\le M\le\frac{n\cdot\ln(n)}{k},
\qquad
\frac n2-\Rdiff\le R\le\frac n2-\frac n2\cdot\sqrt{\frac{\ln(n)}{k}}.
\end{align*}
More precisely,
\begin{align*}
M&=n\cdot\left(1-\left(\frac bn\right)^{1/k}\right)+O(1)
\sim\frac nk\cdot\ln\left(\frac nb\right),
&
\frac n2-R&\sim n\cdot\sqrt{\frac{\ln(n/b)}{2k}}.
\end{align*}
\end{lemma}

\begin{proof}
Put $p=x/n$. In the stated range, $(1-p)^k\le e^{-kp}\le 1/n$
and the bound on $Q(p)$ in \eqref{eq:majority-tail} of
Appendix~\ref{sec:majority-tail} gives $Q(p)\le 1/n$. Thus
$f(x)\le n\cdot r(p)\le 2<b$. Since $\ln(n)/k=o(1)$, this range contains
integers for large $n$. Its first and last integers give
$M\le n\cdot\ln(n)/k$ and $n/2-R\le n\cdot\sqrt{\ln(n)/(2k)}$, respectively.

We next bound $r(p)$ for any $x\in\Hcal$. As in the proof of
\cref{prop:attempt},
\begin{align*}
b\ge f(x)\ge (n-1)\cdot r(p)\cdot(1-r(p))
\ge\frac n4\cdot\min\{r(p),1-r(p)\}.
\end{align*}
For $1/n\le p\le1/4$, the exponential bound in \eqref{eq:majority-tail}
of Appendix~\ref{sec:majority-tail} gives
$1-r(p)\ge 1-e^{-k/n}-e^{-k/8}\sim k/n$.
For $1/4<p\le1/2$, we have $1-r(p)\ge1/2-(3/4)^k$.
Thus $n\cdot(1-r(p))>4b$ in both cases for large $n$, so $n\cdot r(p)\le4b$.
Substituting this bound into $(n-1)\cdot r(p)\cdot(1-r(p))\le b$ gives
$n\cdot r(p)\le b+O(1/n)$.

\textbf{The left endpoint.}
Since $(1-p)^k\le r(p)$, applying the last bound at $M+1$ gives
\begin{align*}
n\cdot\left(1-\frac{M+1}{n}\right)^k&\le b+O(1/n).
\end{align*}
In particular, $M\ge1$ for large $n$. Since $M\notin\Hcal$ and
$M/n\le\ln(n)/k=o(1)$, the first inequality in \eqref{eq:majority-tail}
of Appendix~\ref{sec:majority-tail} gives
$n\cdot Q(M/n)\le n2^{-k}=o(1/n)$. Hence
\begin{align*}
b<f(M)&\le n\cdot\left(1-\frac Mn\right)^k+o(1/n).
\end{align*}
Taking $k$-th roots in the two bounds and using
$(1+O(1/n))^{1/k}=1+O(1/(nk))$, we obtain
\begin{align*}
M&=n\cdot\left(1-e^{-\ln(n/b)/k}\right)+O(1)
\sim \frac nk\cdot\ln\left(\frac nb\right).
\end{align*}
Since $b$ is fixed, this gives $M\ge n\cdot\ln(n)/(2k)$ for large $n$.

\textbf{The right endpoint.}
Take $p=(R-1)/n$. The first part of the proof gives $p\ge2/5$
for large $n$. Since $R-1\in\Hcal$, keeping just the term with
$(k+1)/2$ successes in $Q(p)$ gives
\begin{align*}
\frac{4b}{n}\ge r(p)\ge Q(p)
&\ge \binom{k}{(k+1)/2}\cdot[p\cdot(1-p)]^{k/2}\cdot\sqrt{\frac p{1-p}}
\ge \frac{[4p\cdot(1-p)]^{k/2}}{2\cdot(k+1)}.
\end{align*}
Here we used $\binom{k}{(k+1)/2}\ge 2^k/(k+1)$ and $p\ge2/5$.
Since $4p\cdot(1-p)=1-4\cdot(1/2-p)^2$, we obtain
\begin{align*}
\frac12-p
&\ge\frac12\cdot\sqrt{1-\left(\frac{8b\cdot(k+1)}n\right)^{2/k}}
\sim\sqrt{\frac{\ln(n/b)}{2k}},
\end{align*}
where we used $\ln(k)=o(\ln(n))$ and $\ln(n)/k=o(1)$.
As $n\cdot(1/2-p)=n/2-R+1$, combining this with the upper bound on
$n/2-R$ proves the claimed asymptotic estimate. In particular,
$n/2-R\ge(n/2)\cdot\sqrt{\ln(n)/k}$ for sufficiently large $n$.
\end{proof}

We now compare the means of the original and simplified updates.

\begin{lemma}[Comparison of the means]\label{lem:mean-comparison}
Fix a state $x$ and condition on $X_t=x$. For $1\le x\le n\cdot\ln(n)/k$, take
$Y=U_t$ or $Y=n-U_t$. For $n/2-\Rdiff\le x\le\lfloor n/2\rfloor$, take $Y=W_t$.
In either range, write $Y\sim\Bin(n,q)$ and put
$\eta_n=n\delta_n$, where $\delta_n$ is the bound on the probability
of an exceptional sample in \eqref{eq:exceptional-samples} of \cref{sec:proof}. Then
\begin{align*}
\left|f(x)-\E{\min(Y,n-Y)}\right|&\le\eta_n=n^{-\omega(1)}.
\end{align*}
If $x\notin\Hcalp$, then $nq\ge f(x)-\eta_n>b-\eta_n$.
If $nq\le n/4$, then
\begin{align*}
|f(x)-nq|&\le\eta_n+n\cdot e^{-n/8}=o(1/n).
\end{align*}
These bounds hold uniformly over the indicated states.
\end{lemma}

\begin{proof}
Folding $U_t$ or $n-U_t$ gives the same minimum. By the coupling in
\cref{sec:proof}, $X_{t+1}=\min(Y,n-Y)$ unless an exceptional sample
occurs. The two outcomes differ by at most $n$, so the probability
bound \eqref{eq:exceptional-samples} in that section gives the first bound in \cref{lem:mean-comparison}.
Since $\E{\min(Y,n-Y)}\le nq$, we obtain $nq\ge f(x)-\eta_n$.
For $x\notin\Hcalp$, the definition of $\Hcal$ in \eqref{eq:H-defn}
of \cref{sec:proof} gives $f(x)>b$.

If $nq\le n/4$, folding changes $Y$ only when $Y>n/2$.
Hoeffding's inequality gives
\begin{align*}
0\le nq-\E{\min(Y,n-Y)}&\le n\cdot\pr{Y>n/2}\le n\cdot e^{-n/8}.
\end{align*}
Combining this with the lemma's first bound proves the last bound.
\end{proof}

\begin{lemma}[Structure of the good states]\label{lem:good-states-interval}
For sufficiently large $n$, the good states form the interval
$\Hcal=[M+1,R-1]$, where $M$ and $R$ are as in \cref{lem:good-state-bounds}.
\end{lemma}

\begin{proof}
By \cref{lem:good-state-bounds}, every integer between $n\cdot\ln(n)/k$
and $n/2-\Rdiff$ is good. It remains to show that we can reach this
interval from either $M+1$ or $R-1$ by moving one state at a time
without leaving $\Hcal$.

\textbf{From the left.}
For $n\cdot\ln(n)/(2k)\le x\le n\cdot\ln(n)/k$, we have
$n\cdot(1-x/n)^k\le n\cdot e^{-kx/n}\le\sqrt n$. Thus \cref{lem:mean-comparison}
applied to $U_t$ gives
\begin{align*}
f(x)&=n\cdot(1-x/n)^k+o(1/n)
\end{align*}
uniformly in this range. If $x$ and $x+1$ are both in the range, then
\begin{align*}
\left(1-\frac{x+1}{n}\right)^k
&=\left(1-\frac xn\right)^k\cdot\left(1-\frac1{n-x}\right)^k
\le\left(1-\frac xn\right)^k\cdot\left(1-\frac1n\right).
\end{align*}
Hence, if $x$ is good,
\begin{align*}
f(x+1)&\le\left(1-\frac1n\right)\cdot f(x)+o(1/n)
\le b-\frac bn+o(1/n)<b.
\end{align*}

\textbf{From the right.}
For $n/2-\Rdiff\le x\le n/2-(n/2)\cdot\sqrt{\ln(n)/k}$,
the bound on the majority tail in \eqref{eq:majority-tail} of
Appendix~\ref{sec:majority-tail} gives $n\cdot Q(x/n)\le\sqrt n$.
Applying \cref{lem:mean-comparison} to $W_t$ now gives
\begin{align*}
f(x)&=n\cdot Q(x/n)+o(1/n)
\end{align*}
uniformly in this range. To compare consecutive states, note that
for each $(k+1)/2\le j\le k$,
\begin{align*}
\frac{p^j\cdot(1-p)^{k-j}}p
&=p^{2j-k-1}\cdot[p\cdot(1-p)]^{k-j}.
\end{align*}
Both exponents are nonnegative, so each term in $Q(p)/p$ is
nondecreasing on $(0,1/2]$. Thus, if $x$ and $x-1$ are both in the range,
\begin{align*}
Q\left(\frac{x-1}{n}\right)
&\le\frac{x-1}{x}\cdot Q(x/n)\le\left(1-\frac1n\right)\cdot Q(x/n).
\end{align*}
As before, if $x$ is good, then
$f(x-1)\le b-b/n+o(1/n)<b$.

By \cref{lem:good-state-bounds}, $M+1$ and $R-1$ lie in the respective
ranges or already in the middle interval. Since both states are good,
iterating these two implications shows that every integer from $M+1$
to $R-1$ is good.
\end{proof}

We next use the stopping rule from \cref{sec:proof} to bound single
steps from $\Lcal$ and $\Ccal$ and then paths through $\Lcal$.

\begin{lemma}[Growth in the lower region]\label{lem:lower-growth}
Fix $0<\varepsilon\le1$ and let $k=\Theta(\ln^{1+\varepsilon}(n))$
be odd. Take $n$ sufficiently large. Suppose that $\widehat X_t=x\in\Lcal$ and
$\widehat X_{t+1}\ne\dagger$. Then $\widehat X_{t+1}\notin\Ucal$
and the state grows by a factor of at least $k/2$.
\begin{align*}
\widehat X_{t+1}&\ge\frac{k}{2}\cdot x.
\end{align*}
The next state also satisfies
\begin{align*}
\widehat X_{t+1}&\le
\begin{cases}
2kx & \text{if } 1\le x\le k^2,\\[4pt]
(k+1)x & \text{if } x>k^2.
\end{cases}
\end{align*}
\end{lemma}

\begin{proof}
Fix $x\in\Lcal$. Given $X_t=x$, the mean of $n-U_t$ lies between
$7kx/8$ and $kx<n/4$ by the proof of \cref{lemma:lowertours}.
Applying \cref{lem:mean-comparison} to $n-U_t$ gives
$f(x)\ge 7kx/8-o(1)\ge 3kx/4$ for large $n$.
Since $X_{t+1}\le n-U_t$ even on an exceptional sample, we also
have $f(x)\le kx$.
If $y=\widehat X_{t+1}\ne\dagger$, the stopping rule gives
\begin{align*}
|y-f(x)|&\le A_\gamma\cdot\bigl(\sqrt{f(x)\cdot\ln(n)}+\ln(n)\bigr)
\le C_\gamma\cdot\sqrt{kx\cdot\ln(n)}=o(kx),
\end{align*}
uniformly for $x\in\Lcal$ since $kx\ge k$ and $k/\ln(n)\to\infty$.
For sufficiently large $n$, the deviation is therefore at most
$kx/4$. Using $x<n/(4k)$, we obtain
\begin{align*}
\frac{kx}{2}\le f(x)-\frac{kx}{4}
&\le y\le f(x)+\frac{kx}{4}\le\frac{5kx}{4}<\frac n3.
\end{align*}
This proves the lower bound in \cref{lem:lower-growth} and $y\le2kx$. Also $y\notin\Ucal$, since
$R>n/3$ for large $n$.

For $x>k^2$, we have
\begin{align*}
C_\gamma\cdot\sqrt{kx\cdot\ln(n)}
&\le C_\gamma x\cdot\sqrt{\frac{\ln(n)}{k}}=o(x).
\end{align*}
Hence $y\le f(x)+x\le(k+1)x$ for sufficiently large $n$.
\end{proof}

To bound the weight $1/i$ of a core state that can reach $y$ in
one step, we need a lower bound on $i$.

\begin{lemma}[Core states that can reach $y$ in one step]\label{lem:core-source-range}
Fix $b>9$ and take $n$ sufficiently large. For every integer
$1\le y\le n\cdot\ln(n)/k$, each $i\in\Ccal$ with $\widehat P(i,y)>0$ satisfies
\begin{align*}
i&\ge\frac nk\cdot
\begin{cases}
\displaystyle\left(1-\frac{1}{\ln(\ln(n))}\right)\cdot\ln\left(\frac ny\right)
  & \text{if } k^2<y\le n\cdot\ln(n)/k,\\[6pt]
\displaystyle\frac{\ln(n)}{2}
  & \text{if } 1\le y\le k^2.
\end{cases}
\end{align*}
\end{lemma}

\begin{proof}
Fix $i\in\Ccal$ and $1\le y\le n\cdot\ln(n)/k$ with $\widehat P(i,y)>0$.
Put $\mu=\E{U_t\mid X_t=i}=n\cdot(1-i/n)^k$. Taking the $k$-th root gives
\begin{align*}
i&=n\cdot\left(1-\sqrt[k]{\frac{\mu}{n}}\right).
\end{align*}
The right-hand side decreases with $\mu$, so an upper bound on
$\mu$ suffices.

By the lower bound on $k$ in \cref{thm:main}, the stopping rule
from \cref{sec:proof} implies
\begin{align*}
f(i)&\le y+A_\gamma\cdot\bigl(\sqrt{k\cdot f(i)}+k\bigr)
\le y+\frac{f(i)}{2}+O_\gamma(k).
\end{align*}
Hence $f(i)=O_\gamma(y+k)=o(n)$. Since $i\ge L\ge n/(4k)$,
we have $\mu\le n\cdot e^{-1/4}<4n/5$. If $\mu\ge n/4$, then both $U_t$
and $n-U_t$ would have mean at least $n/5$. Binomial concentration
and \cref{lem:mean-comparison} would then give $f(i)=\Omega(n)$.
Thus $\mu<n/4$, so \cref{lem:mean-comparison} gives $\mu=f(i)+o(1)$.

Put $y_*=\max\{y,k^2\}$ so that $\sqrt{k y_*}\le y_*/\sqrt k$.
Substituting $f(i)=O_\gamma(y_*)$ into the window estimate gives
\begin{align*}
\mu&\le y_*+O_\gamma\bigl(\sqrt{k y_*}+k\bigr)
\le y_*\cdot\left(1+\frac{C_\gamma}{\sqrt k}\right).
\end{align*}
Using Bernoulli's inequality $(1+x)^{1/k}\le 1+x/k$ for $x\ge0$
and $y_*\le n$, we obtain
\begin{align*}
i&\ge n\cdot\left(1-\sqrt[k]{\frac{y_*}{n}}\cdot
  \left(1+\frac{C_\gamma}{\sqrt k}\right)^{1/k}\right)
\ge n\cdot\left(1-\sqrt[k]{\frac{y_*}{n}}\right)
  -\frac{C_\gamma n}{k\cdot\sqrt k}.
\end{align*}

To see where the logarithm in the first case of \cref{lem:core-source-range} comes
from, write the $k$-th root as an exponential. Since
$0\le \ln(n/y_*)/k\le\ln(n)/k=o(1)$,
the linear approximation $1-e^{-x}\approx x$ near $x=0$ gives
\begin{align*}
1-\sqrt[k]{\frac{y_*}{n}}
&=1-e^{-\frac1k\cdot\ln(n/y_*)}
\approx\frac1k\cdot\ln\left(\frac{n}{y_*}\right).
\end{align*}
More precisely, $1-e^{-x}\ge x-x^2/2$ for $x\ge0$. Since
$y_*\le n\cdot\ln(n)/k=o(n)$, we have $\ln(n/y_*)\ge1$ for large $n$. Thus
\begin{align*}
i&\ge\frac nk\cdot\left[\left(1-\frac{\ln(n)}{2k}\right)\cdot
   \ln\left(\frac{n}{y_*}\right)-\frac{C_\gamma}{\sqrt k}\right]
\ge\frac nk\cdot\left(1-\frac{1}{\ln(\ln(n))}\right)\cdot\ln\left(\frac{n}{y_*}\right),
\end{align*}
where the last step uses $\ln(n)/k+1/\sqrt k=o(1/\ln(\ln(n)))$
for every fixed $\varepsilon>0$.
For $y>k^2$, we have $y_*=y$, proving the first case.
For $1\le y\le k^2$, we have $\ln(n/y_*)=\ln(n)-2\cdot\ln(k)$.
Since $\ln(k)=o(\ln(n))$, the last bound is at least
$n\cdot\ln(n)/(2k)$ for large $n$.
\end{proof}

We now iterate the growth bound of \cref{lem:lower-growth}.
Recall from \cref{sec:lower-transport-proof} that $\Lcal_h(j)$ consists
of the states $z\in\Lcal$ with $\widehat P^h(z,j\mid\Lcal)>0$.

\begin{lemma}[Growth along a path through the lower region]\label{lem:lower-path-growth}
Let $j\in\Ccal$, let $h\ge1$ be an integer and suppose that
$z\in\Lcal_h(j)$. Then $h\le 2\cdot\log_k(n)$ and
\begin{align*}
z\cdot(k/2)^h&\le j\le 9zk^h.
\end{align*}
If $z>k^2$, then the sharper upper bound $j\le z\cdot(k+1)^h$ holds.
On every contributing path $x_0=z,\ldots,x_h=j$ and for each
integer $0\le r\le h$, we have
\begin{align*}
z\cdot(k/2)^r&\le x_r\le j\cdot(2/k)^{h-r}.
\end{align*}
\end{lemma}

\begin{proof}
Every step starts in $\Lcal$ and avoids $\dagger$.
By \cref{lem:lower-growth}, the state grows by a factor of at least
$k/2$ at each step. Applying this bound to the first $r$ steps
and the last $h-r$ steps gives the bounds on $x_r$ in \cref{lem:lower-path-growth}.
Taking $r=h$ yields $j\ge z\cdot(k/2)^h$. Since $z\ge1$ and $j<n$,
we obtain $h\le\ln(n)/\ln(k/2)\le2\cdot\log_k(n)$.

If $z>k^2$, every step starts above $k^2$, so \cref{lem:lower-growth}
gives $j\le z\cdot(k+1)^h$. For any $z\ge1$, at most the first three steps
can start at or below $k^2$. Indeed, if $h\ge3$, then
$x_3\ge z\cdot(k/2)^3>k^2$ for $k>8$. Using the upper growth factor
$2k\le2\cdot(k+1)$ for at most three steps and $k+1$ thereafter gives
\begin{align*}
j&=z\cdot\prod_{r=1}^h\frac{x_r}{x_{r-1}}
\le 8z\cdot(k+1)^h\le9zk^h.
\end{align*}
The last inequality holds for sufficiently large $n$ since
$(1+1/k)^h\le e^{h/k}\le e^{(2\cdot\log_k(n))/k}=1+o(1)$.
\end{proof}
\end{document}